\documentclass[11pt,a4paper]{article}
\pdfoutput=1
\usepackage{jheppub}
\usepackage{amsmath,amscd}
\usepackage{amsfonts}
\usepackage{amssymb}
\usepackage{graphicx}
\usepackage{color}
\usepackage[normalem]{ulem}
\usepackage{hyperref}
\usepackage{enumerate}
\usepackage{mathtools}
\usepackage{slashed}
\usepackage[symbol]{footmisc}
\usepackage{tikz}
\usepackage{graphicx}
\usepackage{subcaption}
\usepackage{csquotes}
﻿

﻿

﻿

﻿
﻿

﻿
\newcommand{\RR}{\mathbb{R}} 
\newcommand{\ZZ}{\mathbb{Z}} 
\newcommand{\NN}{\mathbb{N}} 

\newcommand{\G}{\mathcal{G}}

﻿
﻿
﻿
﻿

﻿
\def\tr         {{\rm  tr}}

\def\calg         {{\cal G}}

\def\calh         {{\cal H}}
\def\cali         {{\cal I}}
\def\calj         {{\cal J}}

\def\call         {{\cal L}}
\def\calm         {{\cal M}}
\def\caln         {{\cal N}}
\def\calo         {{\cal O}}

\def\calq         {{\cal Q}}
\def\calr         {{\cal R}}

﻿
﻿
\def\be{\begin{equation}}
	\def\ee{\end{equation}}
\def\bea{\begin{eqnarray}}
	\def\eea{\end{eqnarray}}
﻿
﻿
﻿

\def\a{\alpha}
\def\b{\beta}
\def\h{\eta}
\def\g{\gamma}
\def\G{\Gamma}
\def\d{\delta}
\def\e{\epsilon}

\def\l{\lambda}
\def\L{\Lambda}
\def\k{\kappa}
\def\f{\phi}

\def\m{\mu}
\def\x{\xi}
\def\n{\nu}
\def\o{\omega}
\def\O{\Omega}
\def\p{\pi}

\def\r{\rho}
\def\z{\zeta}
\def\s{\sigma}

\def\t{\tau}

﻿
﻿
﻿
﻿
﻿
﻿

\def\sF{{{ F}\!\!\!\!\hskip.8pt\hbox{\raise1pt\hbox{/}}\,}}
\def\som{{{ \omega}\!\!\!\!\hskip.8pt\hbox{\raise1pt\hbox{/}}\,}}
\def\sJ{{{\rm J}\!\!\!\!\hskip.8pt\hbox{\raise1pt\hbox{/}}\,}}

﻿
﻿

﻿
\def\F{\Phi}
\def\pa{\partial}

\def\to{\rightarrow}
\def\nonu{\nonumber \\{}}
\def\half{{1 \over 2}}

﻿
﻿

﻿
﻿
﻿
\usepackage{longtable}

\usepackage{multirow}
\usepackage{makecell}

\newcommand{\quotes}[1]{\hyphenquote{UKenglish}{#1}}
\newcommand{\ket}[1]{|#1\rangle}
\newcommand{\kket}[1]{|#1\rangle\!\rangle}

\newcommand{\braket}[2]{\langle#1|#2\rangle}
\usepackage{dsfont}
\usepackage{cancel}
\def\id{\mathds{1}}
\newcommand{\mr}[1]{\mathring{#1}}
\def\tj{\tilde{j}}
\def\ta{\tilde{\alpha}}
﻿
﻿
﻿
﻿
\title{Superconformal index in $D(2,1;\a)$-invariant quantum mechanics}
\author[a]{Andrea De Marco,}
\author[b]{Mustafa Mullahasano\u{g}lu,}
\author[a]{Joris Raeymaekers,}
\author[c]{Paolo Rossi}
\author[b]{and Gizem Seng\"or}
﻿
﻿
﻿
\affiliation[a]{CEICO, Institute of Physics of the Czech Academy of Sciences,\\  Na Slovance 2, 182 21 Prague 8, Czech Republic.}
\affiliation[b]{Physics Department, Boğaziçi University\\
	34342 Bebek / Istanbul, T\"urkiye.}
\affiliation[c]{Department of Theoretical Physics and Astrophysics, \\ Masaryk University, Kotlářská 2, 611 37 Brno}
\emailAdd{marco@fzu.cz, mustafa.mullahasanoglu@std.bogazici.edu.tr, joris@fzu.cz, paolorossi@mail.muni.cz,  gizem.sengor@bogazici.edu.tr}
﻿
﻿
﻿
\abstract{We study quantum mechanical models which possess $D(2,1;\a)$ superconformal symmetry and can be formulated as nonlinear sigma models on weakly hyperK\"ahler with torsion target spaces. By allowing  an abelian group of isometries to be gauged, this setup permits a unified  description of models formulated  a priori in terms of different multiplets, such as conformal limits of quiver quantum mechanics. Our main result is an explicit fixed-point formula for the superconformal index, which is tested against various known examples and  on  a new class of models where the short multiplet spectrum can be computed explicitly. These examples  contain a novel type of extra-short multiplet whose representation theory we work out. We also study an ambiguity in the index which can arise  in singular target spaces,  where it can depend sensitively  on the choice of self-adjoint boundary conditions for the relevant supercharge.}
\arxivnumber{}
\begin{document}
\maketitle

\section{Introduction and summary}
Conformally invariant quantum mechanical models, originally studied in \cite{deAlfaro:1976vlx}, generically capture the  dynamics of systems which become  scale-invariant at low energies. Applications have appeared across a wide range of subjects such as many-body systems \cite{Werner_2006}, the quantum Hall effect \cite{Polychronakos:2001mi} and instanton physics \cite{Aharony:1997th}.  Supersymmetric extensions of conformal mechanics have applications to black hole physics \cite{Claus:1998ts,Gibbons:1998fa}, their symmetries naturally arising in the AdS$_2$ throat region near the horizon of supersymmetric black holes. 

For black holes preserving four supercharges, the relevant superconformal algebras fall in the  one-parameter family of
$D(2;1;\a )$ algebras\footnote{The algebra $psu(1,1|2)$ which appears in some contexts is closely related to $D(2,1;0)$.}. In particular, the algebra $D(2,1;0)$ governs the moduli space dynamics of  multi-centered Reissner-Nordstr\"om black holes \cite{Maloney:1999dv}, as well as the Coulomb branch mechanics \cite{Denef:2002ru} of scaling D-brane systems admitting an AdS$_2$ throat limit \cite{Anninos:2013nra, Mirfendereski:2020rrk, DeMarco:2026jje}. A well-known class of $D(2,1;0)$-invariant quantum mechanical theories arises from supersymmetric sigma models\footnote{We refer to \cite{Smilga:2020nte} for a review on supersymmetric sigma models and to the reviews \cite{BrittoPacumio:1999ax,Fedoruk:2011aa} for the formulation and applications of superconformal mechanics.} on weakly hyperK\"ahler with torsion (wHKT) target spaces \cite{Michelson:1999zf,Papadopoulos:2000ka}. 
By allowing  an abelian group of isometries to be gauged, this setup can be generalized to give a unified  description of models formulated  a priori in terms of different multiplets, such as  the aforementioned applications to black hole   and D-brane physics  \cite{Delduc:2006yp, Mirfendereski:2022omg}. 

Motivated by these considerations, we study in this work  general  quantum mechanical models with $D (2,1;\a )$ symmetry which can be formulated as gauged sigma models on wHKT target spaces\footnote{The models under consideration are formulated in terms of `type B' multiplets containing as many fermions as bosons. Applications of a different class of superconformal sigma models   formulated in terms of different `type A' multiplets, containing twice as many fermions as bosons, were  studied in \cite{Barns-Graham:2018xdd,Dorey:2018klg,Dorey:2019kaf,Dorey:2022cfn,Dorey:2022ics,Dorey:2023jfw}.}. We start with an overview of  $D (2,1;\a )$ representation theory \cite{VanDerJeugt:1985hq,deBoer:1999gea,Gaiotto:2004pc,Gukov:2004ym, Eberhardt:2017fsi, Eloy:2024lwn}  in Section \ref{SecD21a}. We emphasize several subtleties which arise in the range of negative $\a$, which is not usually considered in the literature,  
such as the appearance of novel extra-short multiplets. We also introduce our main object of study, the superconformal index, and its representation-theoretic meaning.  

In Section \ref{Secsigma}, we review the gauged wHKT sigma models with $D (2,1;\a )$ symmetry \cite{Mirfendereski:2022omg}, restricting to abelian gauge groups for simplicity. 
Section \ref{SecindexII} studies  the superconformal index in such models. As a first result, we show how the index of the gauged model can in principle be obtained from the Dirac index on the wHKT space. Subsequently, we derive a fixed point formula for the index from path integral localization, leading to eqs. (\ref{Ifixedformula1},\ref{Ifixedformula2},\ref{Ifixedformula3})  which comprise one of the main results of this work. In Section \ref{Sec341} we specialize to the  class of models which are equivalent to the ones  involving the type of multiplet  used in the original   black hole moduli space  \cite{Maloney:1999dv} and D-brane quiver \cite{Denef:2002ru}  mechanics applications. This allows us to perform checks of our general expression by comparing to our recently derived  index formula \cite{DeMarco:2026jje} for superconformal  quiver quantum mechanics, and by a slight generalization of the localization argument, to the Manschot-Pioline-Sen formula \cite{Manschot:2010qz,Manschot:2011xc,Manschot:2012rx}  for the Witten index in non-conformal quiver theories.  

It is also important to check our fixed-point formula in situations where  the (extra-) short multiplet spectrum is exactly computable. This is especially so   since $D(2,1;\a )$-invariant models are generically defined on target spaces which have conical singularities and  
where the definition of the index is potentially subtle and can sensitively depend on the chosen boundary conditions at the singularity. As observed previously in \cite{Raeymaekers:2024ics} (see also \cite{Chou1985Dirac}), in models where the relevant supercharge allows for several inequivalent self-adjoint extensions, the index can be ambiguous and depend on the chosen extension. 
We show in Section \ref{Secsimpleex} that these issues indeed play a role    in a simple class of models inspired by 2-center quiver mechanics. Our fixed-point formula for the index can still be applied directly when, as is often the case, all fixed points are located away from the singularity. When the fixed points coincide with the singularity, we find a suitable  supersymmetry preserving deformation in which the fixed points are  regular.  
In either case we find that the localization formula correctly captures the index for some choice of boundary conditions at the singularity, though other choices are often possible. As one would expect, in families    of models where the parameter $\a$ can be continuously varied,    the fixed-point formula picks out the boundary conditions  under which the index is independent of $\a$. 
We conclude by discussing  some open issues and directions for future work in Section \ref{Secoutlook}. 




\section{$D(2,1;\a)$ symmetry}\label{SecD21a}
In this Section we will review    the structure and representation theory of the superconformal algebra $D(2,1;\a)$. While  studied from the  mathematics   \cite{VanDerJeugt:1985hq} and physics perspective \cite{deBoer:1999gea,Gaiotto:2004pc,Gukov:2004ym, Eberhardt:2017fsi, Eloy:2024lwn}  we will
also discuss  some properties  occurring for negative values of $\a$, which  are  not usually considered. 
In particular we will uncover peculiarities in the structure of   short multiplets and, relatedly, the existence of `extra-short' multiplets.
These considerations are relevant for our   subsequent discussion  of the  superconformal index which can be defined in any theory with $D(2,1;\a)$ symmetry  \cite{Gaiotto:2004pc} and which receives contributions from both short and extra-short multiplets. Computing this quantity in quantum mechanical models  will be the main goal of this work, and we will encounter explicit examples where extra-short multiplets contribute.

\subsection{The  $D(2,1;\a)$  algebra}
The $D(2,1;\a)$ family of superconformal algebras depends on a real parameter $\a$. These algebras have 9 bosonic and 8 fermionic generators, and the  bosonic subalgebra is $sl(2,\RR) \oplus su(2) \oplus \widetilde{su(2)}$,  where the tilde in the last term is a bookkeeping device to distinguish the generators.
Instead of the traditional parameter $\a$, it will be convenient to label the algebras by  a different parameter $\g$ defined as\footnote{ {We note that $D(2,1;\a)$ emerges as the global subalgebra of the chiral algebra of Type II strings compactified on $AdS_3 \times S^3 \times S^3 \times S^1$ \cite{Gukov:2004ym, Eberhardt:2017fsi}. In this context, the algebra parameter is related to the levels of the two $su(2)$ factors by $\a=k_+/k_-$. Exchanging the two spheres realizes the automorphism $\a\mapsto \a^{-1}$ or equivalently $\g\mapsto 1-\g$. Unitarity of the infinite dimensional chiral algebra then restricts $0\leq \g\leq 1$. In 1D this additional constraint is not present.}}
\be 
\g= \frac{\alpha}{1+\alpha},\qquad  \a = {\g \over 1- \g}.
\ee
The  commutation relations of the bosonic generators\footnote{The generators $L_m, m =-1,0,1$ are related to the traditional Hamiltonian, dilation and special conformal generators $H,D,K$ with commutation relations
\be
[ D, H ] =i H ,\qquad 
[ D, K] = -iK , \qquad
[ H,K ] =- 2iD,
\ee
as
\be
L_0 = \half ( H+K) , \qquad L_{\pm 1} =  \half ( H-K) \pm i D .
\ee
} are
\be 
[L_m,L_n] = (m-n)L_{m+n},\qquad [J_i, J_j] = i \e_{ijk} J_k,\qquad  [\tilde J_i,\tilde J_j] = i \e_{ijk} \tilde J_k,
\ee
where $ m =-1,0,1, \ i = 1,2,3$. The fermionic generators are labelled as $G_{A}^{\a \tilde \a}$, where $A = \pm \half$ and $\a, \tilde \a = +, -$ are doublet indices for $sl(2,\RR)$, $su(2)$ and $\widetilde{su(2)}$ respectively. 
The boson-fermion commutators are accordingly
\bea
\, [L_m, G_{A}^{\a \tilde \a}] &=& \half (m - 2  A)  G_{m+ A}^{\a \tilde \a}, \label{L0G}\\
\, [J_i, G_{A}^{\a \tilde \a}] &=&\half  \s_{i \g}^{\ \ \a} G_{A}^{\g \tilde \a},\qquad  [\tilde J_i, G_{A}^{\a \tilde \a}] =\half \s_{i  \tilde \g}^{\ \ \tilde \a} G_{A}^{\a \tilde \g}, \label{JG}
\eea 
where $(\s_i)_\a^{\  \ \b}$ are the standard Pauli matrices.
The fermionic anticommutators are
\begin{eqnarray}
\{G^{\alpha \tilde \alpha}_{\pm 1/2},G^{\beta \tilde \beta}_{\pm 1/2}\} &=& \epsilon^{\alpha \beta} \epsilon^{ \tilde \alpha  \tilde \beta}L_{\pm 1},   \label{d21aalg1} \\
\{G^{\alpha  \tilde \alpha}_{1/2},G^{\beta  \tilde \beta}_{-1/2}\} &=& \epsilon^{\alpha \beta} \epsilon^{ \tilde \alpha  \tilde \beta} L_0 + (1-\g) \epsilon^{ \tilde \alpha  \tilde \beta} T^{\alpha \beta} + \g \epsilon^{\alpha \beta}  \tilde T^{ \tilde \alpha  \tilde \beta },   \label{d21aalg4} 
\label{d21aalg}
\end{eqnarray}
where 
$\e^{+-} = \e_{ + -} :=1$ 
and the $su(2)$ symmetric tensor $T^{\alpha \beta}$ is defined\footnote{We follow the `northeast-southwest' spinor raising/lowering conventions, i.e.
$$ \l^\a = \l_\b \e^{\b\a}, \qquad \l_\a = \e_{\a\b}\l^\b,$$ and similarly for the tilded indices.
}
as
\be 
T^{\alpha \beta} = J^i (\s_i)_\g^{\ \,  \ \b} \e^{\g\a} = \left( \begin{array}{cc}- J_+ & J_3\\ J_3 &  J_-\end{array} \right),
\ee
with $J_\pm = J_1 \pm i J_2$, and similarly for $\tilde T^{ \tilde \alpha  \tilde \beta }$. 

We will  {use an} inner product under which the  generators obey  the Hermiticity properties
\bea
L_m^\dagger &=& L_{-m}, \qquad J_i ^\dagger = J_i, \qquad \tilde J_i ^\dagger =\tilde J_i , \\
\left( G_{A}^{\a\tilde \a} \right)^\dagger &=& \e_{\a\b}\e_{\tilde\a\tilde \b}  G_{-A}^{\b\tilde \b}  = \a \tilde \a  G_{-A}^{-\a\, - \tilde \a} .\label{HermGs}
\eea

It follows from (\ref{d21aalg4}) that  $D(2,1;\a)$ and  $D(2,1;\a^{-1})$  are isomorphic as real superalgebras, since 
\be 
\g \leftrightarrow 1-\g\ee 
just permutes the two $su(2)$'s\footnote{As a complex algebra, there is a further equivalence relation which permutes the complexified $sl(2,\RR)$ factor with one of the complexified $su(2)$'s. Note that conventions in the literature differ as to which isomorphism is unbroken in the real form.}. 
The case $\g=0$ is special, since the $\widetilde{su(2)}$ generators do not appear on the right-hand side of the superalgebra (\ref{d21aalg}): the algebra is in this case a semidirect sum of $psu(1,1|2)$ and $\widetilde{su(2)}$. A similar remark applies to the case $\g =1$.

The $D(2,1;\a )$ algebra can be viewed as a conformal extension of the $\caln  =4$ supersymmetry algebra with $su(2) \oplus \widetilde{su(2)}$ R-symmetry. 
The $\caln =4$ supercharges can also be labelled by a pair of doublet indices as $Q^{ \a \tilde \b}$ and satisfy anticommutation relations
\be 
\{ Q^{ \a \tilde \a} ,  Q^{ \b \tilde \b} \} = \e^{\a\b} \e^{\tilde \a \tilde \b} H, \qquad  (Q^{\a \tilde \a})^\dagger = \a \tilde \a Q^{-\a,-\tilde \a}.\label{Nis4subalg}
\ee 
with  R-symmetry transformation and Hermiticity properties similar to (\ref{JG},\ref{HermGs}). 
A useful property is that the supersymmetry  and superconformal charges are related by similarity transformations involving the special conformal generator $K$ in the following way:
\be 
G_{\pm \half}^{\a \tilde \a} = {1 \over \sqrt{2}} e^{ \mp K}  Q^{\a\tilde \a}  e^{ \pm K}.\label{GitoQ}
\ee

\subsection{Long representations}\label{sec:D21aRepresentations}
We now discuss  the unitary  representations of $D(2,1;\a)$ which  appear in physics 
and their decomposition into representations of the bosonic subalgebra $sl(2, \RR )\oplus su(2) \oplus \widetilde{su(2)}$. In physical models the Hamiltonian $H$ is  self-adjoint and bounded below, and if we assume that the Hilbert space decomposes in unitary irreducible $sl(2, \RR )$ representations, 
it follows from  $sl(2, \RR )$ representation theory that we can restrict attention to `primary' representations in which also $L_0$  is bounded  below. Such  bosonic representations are built on a spin-$(j, \tilde j)$ multiplet (under $su(2) \oplus \widetilde{su(2)}$) of states which are primary (under $sl(2,\RR)$), 
i.e. annihilated by $L_1$. 
We will label such   bosonic representations as  $(j, \tilde j)_{h_0}$, where $h_0$ denotes the $L_0$-weight of the primary states.


Let us now discuss the structure of a generic long multiplet of $D(2,1;\a)$, which we denote as $(h_0;j;\tilde j)$. It is built on a   
spin-$(j, \tilde j)$  multiplet of primary states which are in addition annihilated by the four $L_0$-lowering fermionic generators $G_{1/2}^{\a \tilde \b}, \a, \tilde \b = \pm$. 
We will label these states by their $L_0, J_3, \tilde J_3$ weights as
\be 
| h_0,j_3, \tilde j_3 \rangle, \qquad  - j \leq  j_3 \leq  j , -\tilde j \leq \tilde j_3 \leq \tilde j, \qquad L_1 | h_0,j_3, \tilde j_3 \rangle= G^{\a\tilde \b}_{1/2}| h_0,j_3, \tilde j_3 \rangle=0.\label{primstates}
\ee
Acting with the algebra generators on these states fills out the   multiplet  which generically  contains
states up to $L_0$-level 2 and  decomposes into 16 bosonic irreps   as follows:
\be
\begin{array}{|l|c|}\hline
{\rm level} & (h_0;j;\tilde j){\rm\ bosonic\  irreps\ (for} \ j,\tilde j \geq 1 )\\ \hline 
0	 & (j , \tilde j)_{h_0}\\ 
\half & (j+ \half , \tilde j + \half)_{	h_0 + \half}\oplus(j+ \half , \tilde j - \half)_{	h_0 + \half}\oplus(j- \half , \tilde j + \half)_{	h_0 + \half}\oplus(j- \half , \tilde j - \half)_{	h_0 + \half}\\
1 & (j+ 1 , \tilde j  )_{	h_0 + 1}\oplus(j  , \tilde j+ 1)_{	h_0 + 1}\oplus2 (j  , \tilde j )_{	h_0 + 1}\oplus(j-1 , \tilde j )_{	h_0 + 1}\oplus(j , \tilde j-1 )_{	h_0 + 1}\\
{3 \over 2} & (j+ \half , \tilde j + \half)_{	h_0 +{3 \over 2}}\oplus(j+ \half , \tilde j - \half)_{	h_0 +{3 \over 2}}\oplus(j- \half , \tilde j + \half)_{	h_0 +{3 \over 2}}\oplus(j- \half , \tilde j - \half)_{	h_0 +{3 \over 2}}\\
2 & (j , \tilde j)_{	h_0 +2}\\ \hline
\end{array}\label{longmult}
\ee

When written in terms of the states (\ref{primstates}) and the algebra generators, the highest weight primaries of the bosonic representations appearing in this table   
are typically nontrivial linear combinations of all states carrying the appropriate weights. For example, the  highest weight primaries of the four representations appearing at level $1/2$ in the above table are given by
$$ 
\begin{array}{ll}
(j+ \half , \tilde j + \half)_{	h_0 + \half}: & G^{++}_{- 1/2}| h_0, j, \tilde j \rangle\\
(j+ \half , \tilde j - \half)_{	h_0 + \half}: &( G^{+-}_{- 1/2} - {1 \over 2\tilde j + 1}\tilde J_- G^{++}_{- 1/2}) | h_0, j, \tilde j \rangle    \\
(j- \half , \tilde j + \half)_{	h_0 + \half}:& ( G^{-+}_{- 1/2} - {1 \over 2j + 1}J_- G^{++}_{- 1/2}) | h_0, j, \tilde j \rangle \\
(j- \half , \tilde j - \half)_{	h_0 + \half}: & ( G^{--}_{- 1/2} - {1 \over 2j + 1}J_- G^{+-}_{- 1/2} - {1 \over 2\tilde j + 1}\tilde J_- G^{-+}_{- 1/2} + 
{1 \over (2j+1) (2\tilde j + 1)}J_-\tilde J_- G^{++}_{- 1/2}) | h_0, j, \tilde j \rangle
\end{array}$$
In Appendix \ref{Apprep} we list the primary highest weight combinations for all the representations appearing in (\ref{longmult}).

From (\ref{longmult}) we see that, for small $j$ or $\tilde j \leq 1/2$,    unitarity requires that the multiplet should truncate such that bosonic representations in which one of the spins would become negative are absent.  A closer analysis, performed in Appendix \ref{Apprep}, shows that for $j=0$ or $\tilde j =0$ an additional bosonic representation   disappears as well, namely one of the two $(j, \tilde j)$ representations at level one.  For example, when $\tilde j=0$ the truncated multiplet contains only 10 bosonic subrepresentations: 
\be
\begin{array}{|l|c|}\hline
{\rm level} & (h_0;j;0) {\rm bosonic\  irreps\ (for\  } j \geq 1)\\ \hline 
0	 & (j , 0)_{h_0}\\ 
\half & (j+ \half ,  \half)_{	h_0 + \half} \oplus(j- \half ,  \half)_{	h_0 + \half} \\
1 & (j+ 1 , 0  )_{	h_0 + 1}\oplus(j  ,   1)_{	h_0 + 1}\oplus  (j  , 0)_{	h_0 + 1}\oplus(j-1 , 0 )_{	h_0 + 1} \\
{3 \over 2} & (j+ \half ,  \half)_{	h_0 +{3 \over 2}} \oplus(j- \half ,   \half)_{	h_0 +{3 \over 2}} \\
2 & (j ,0)_{	h_0 +2}\\ \hline
\end{array}\label{longmulttildejt0}
\ee
This observation will be relevant when discussing multiplet recombination and the existence of extra-short multiplets below.

\subsection{Short multiplets}\label{subsec:shortmult}
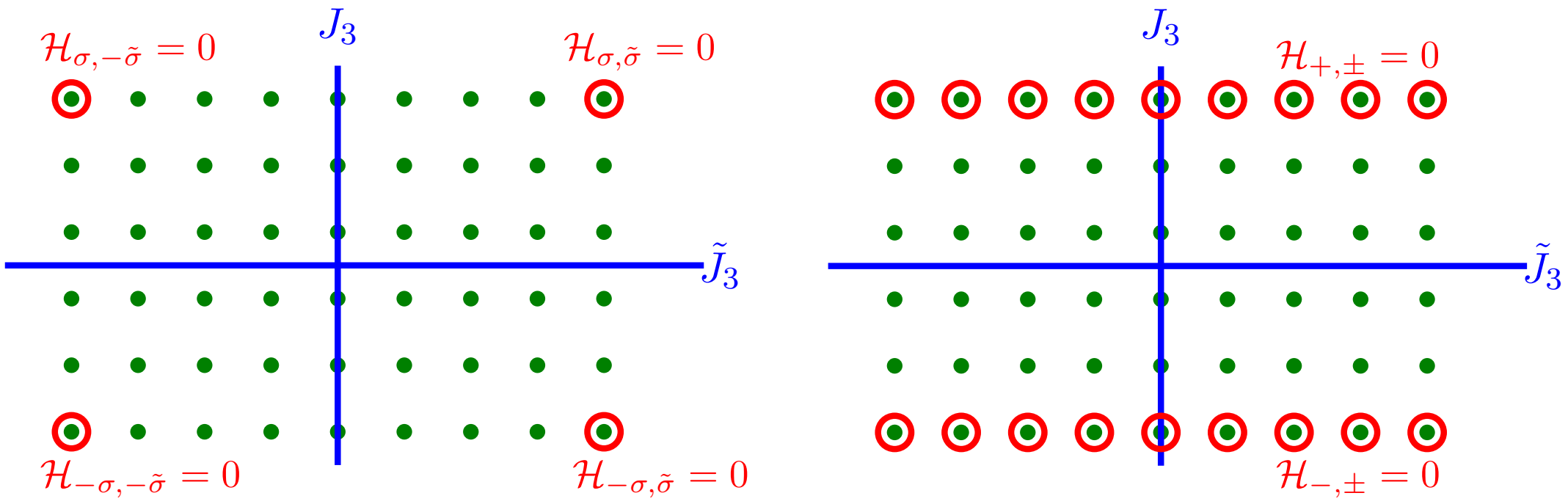
\begin{figure}[htbp]
\centering
\begin{subfigure}[b]{0.48\textwidth}
	\centering
	\begin{tikzpicture}[scale=0.6]
		\foreach \x in {-4,-3,-2,-1,0,1,2,3,4} {
			\foreach \y in {-2,-1,0,1,2,3} {
				\filldraw[green!50!black] (\x,\y) circle (3pt);
			}
		}
		
		\draw[blue, ultra thick] (-5,0.5) -- (5.5,0.5);
		\draw[blue, ultra thick] (0,-2.5) -- (0,3.5);
		
		\draw[red, ultra thick] (-4,3) circle (0.25);
		\draw[red, ultra thick] (4,3) circle (0.25);
		\draw[red, ultra thick] (-4,-2) circle (0.25);
		\draw[red, ultra thick] (4,-2) circle (0.25);
		
		\node[blue, above] at (0,3.6) { \(J_3\)};
		\node[blue, right] at (5.2,0.5) { \(\tilde{J}_3\)};
		
		\node[red, above right] at (-4.7,3.2) {\small $\mathcal{H}_{\sigma, -\tilde{\sigma}} = 0$};
		\node[red, above left] at (5.9,3.2) {\small \(\mathcal{H}_{\sigma, \tilde{\sigma}} = 0\)};
		
		\node[red, below right] at (-4.7,-2.2) { \small \(\mathcal{H}_{-\sigma, -\tilde{\sigma}} = 0\)};
		\node[red, below left] at (6.4,-2.2) {\small \(\mathcal{H}_{-\sigma, \tilde{\sigma}} = 0\)};
		
		
	\end{tikzpicture}
	\caption{$\gamma \neq 0,1$}
\end{subfigure}
\begin{subfigure}[b]{0.48\textwidth}
	\centering
	\begin{tikzpicture}[scale=0.6]
		\foreach \x in {-4,-3,-2,-1,0,1,2,3,4} {
			\foreach \y in {-2,-1,0,1,2,3} {
				\filldraw[green!50!black] (\x,\y) circle (3pt);
			}
		}
		
		\draw[blue, ultra thick] (-5,0.5) -- (5.5,0.5);
		\draw[blue, ultra thick] (0,-2.5) -- (0,3.5);
		
		\foreach \x in {-4,-3,-2,-1,0,1,2,3,4} {
			\draw[red, ultra thick] (\x,3) circle (0.25);
		}
		\foreach \x in {-4,-3,-2,-1,0,1,2,3,4} {
			\draw[red, ultra thick] (\x,-2) circle (0.25);
		}
		
		\node[blue, above] at (0,3.6) { \(J_3\)};
		\node[blue, right] at (5.2,0.5) { \(\tilde{J}_3\)};
		
		\node[red, right] at (1.5,3.6) {\small \(\mathcal{H}_{+, \pm} = 0\)};
		\node[red, right] at (1.5,-2.7) {\small \(\mathcal{H}_{-, \pm} = 0\)};
	\end{tikzpicture}
	\caption{$\gamma = 0$}
\end{subfigure}
\caption{Illustration of BPS states (encircled in red) occurring in short multiplets and the Hamiltonian $\calh_{\a \tilde \b}$ they are ground states of. In a),  we have defined $\s = {\rm sgn} (1-\g), \tilde \s := {\rm sgn} \g $. b) For $\g=0$ the BPS states form $\widetilde{su(2)}$ multiplets (the case $\g =1$ is similar). For $0\leq \g \leq 1$, the states displayed live at level 0, while for $\g<0$ and $\g >1$ they reside at level $1/2$. }\label{Figshort}
\end{figure}

Unitarity restricts the range  of allowed $h_0$ for given $j,\tilde j$ in the multiplet  $(h_0;j;\tilde j)$. 
Consider the anticommutators
\be 
\left\{ G_{-\half}^{\a \tilde \b} , \left(G_{-\half}^{\a \tilde \b}\right)^\dagger \right\} =  {\calh_{\a \tilde \b}\over 2},\label{anticommunit}
\ee
where
\be \boxed{{\calh_{\a \tilde \b}\over 2}:=  L_0 - (1-\g) \a J_3 - \g \tilde \b \tilde J_3}\label{calhs}\ee
for $\a, \tilde \b \in \{ +,-\}$.
Unitarity requires all four `Hamiltonians' $\calh_{\a \tilde \b}$ to be positive operators, leading to bounds on the weights in a unitary representation:
\be 
h \geq (1- \g)\a j_3 + \g \tilde \b \tilde j_3 .\label{unitbound}
\ee
This needs to hold for all states in the multiplet (\ref{longmult}). Imposing this leads to a bound on   $h_0$ in terms of the R-symmetry spins $j$ and $\tilde j$.
One subtlety  of the $D(2,1; \a )$ algebra is that, outside of the range $0\leq \g \leq 1$, the strongest bound doesn't come from imposing (\ref{unitbound}) on the states at $L_0$-level zero,  but rather from considering the states at $L_0$-level $1/2$.  The strongest bound one finds in this way can, for arbitrary  $\g$,  be written as
\be 
h_0 \geq |1- \g| j+ |\g|\tilde  j+  \half \left(|1-\g| + |\g| -1\right) \equiv h_S (j,\tilde j).\label{BPSboundh0}
\ee
Note that the  term in brackets vanishes for $0\leq \g \leq 1$.
When the bound is saturated,  the multiplet $(h_S (j, \tilde j); j; \tilde j )$ contains a zero-energy ground state of one of the Hamiltonians $\calh_{\a \tilde \b}$ for $\a, \tilde \b \in \{ +,-\}$, which is therefore  a BPS state annihilated by $G_{-1/2}^{\a \tilde \b}$ and $\left(G_{-1/2}^{\a\tilde \b}\right)^\dagger$. 
Since the bound (\ref{BPSboundh0}) is independent of the choice of signs $\a, \tilde \b$, each short multiplet contains at least one $ \calh_{\a \tilde \b}=0 $ BPS state 
for each $\a, \tilde \b \in \{ +,-\}$.
In the following table we list the explicit  $ \calh_{\a \tilde \b}=0 $ BPS state(s) 
in a short multiplet for various ranges of $\g$: 
\be 
\begin{array}{|c|c|c|}\hline 
{\rm range} & { h_S (j, \tilde j)}&\calh_{\a \tilde \b}=0\ {\rm BPS\ state(s)}\\\hline
\g > 1 &   |1-\g| (j +1)+ | \g| \tilde j & G_{-1/2}^{- \a ,  \tilde \b} | h_S  ,- \a j , \tilde \b \tilde  j  \rangle \\
\g = 1 &   \tilde j &| h_S  , m,\tilde \b \tilde j \rangle,\ -j \leq m \leq j \\
0 < \g < 1 &   |1-\g| j + | \g| \tilde j &| h_S , \a j , \tilde \b \tilde  j  \rangle\\
\g = 0  &    j &| h_S  ,\a j, \tilde m \rangle,\ -\tilde j \leq\tilde  m \leq\tilde j \\
\g <0 &   |1-\g| j + | \g|( \tilde j+1)& G_{-1/2}^{\a , - \tilde \b} | h_S  , \a j ,- \tilde \b \tilde  j  \rangle \\ \hline
\end{array} \label{BPScondstableab}
\ee 
We note that varying $\a, \tilde \b \in \{ +,-\}$ leads to BPS states which are related by Weyl reflections in $su(2)$ and $\widetilde{su(2)}$. For $\g=0$ (resp. $\g=1$), due to the semidirect sum structure of the algebra, the BPS states come in a spin-$\tilde j$ multiplet under $\widetilde{su(2)}$ (resp.  a spin-$j$ multiplet under $su(2)$). See Figure \ref{Figshort} for an illustration of the BPS states contained in short multiplets.

We now discuss the bosonic content of the short multiplets 
in various ranges of $\g$.  
For $0<	\g < 1$ it is straightforward to see that  the short multiplet decomposes as follows:
\be
0<\g<1: 
\begin{array}{|l|c|}\hline 	{\rm level} & (h_S; j; \tilde j) \ {\rm bosonic\  irreps \ (for } j,\tilde j \geq 1)\\ \hline 
0& (j , \tilde j)_{	h_S }\\ 
\half & (j+ \half , \tilde j - \half)_{h_S + \half }\oplus(j- \half , \tilde j + \half)_{h_S + \half }\oplus(j- \half , \tilde j - \half)_{h_S + \half }\\
1 & (j  , \tilde j )_{h_S + 1 }\oplus(j-1 , \tilde j )_{h_S + 1 }\oplus(j , \tilde j-1 )_{h_S + 1 }\\
{3 \over 2} & (j- \half , \tilde j - \half)_{h_S + {3 \over 2} }\\
\hline
\multicolumn{2}{|c|} {	
	(h_0; j;\tilde j)\sim (h_S; j; \tilde j) \oplus (h_S; j+ \half; \tilde j+ \half)}\\ \hline
	\end{array}\label{short0g1}
	\ee
	In the last line we have indicated that a long multiplet splits into two short ones if we take $h_0 \to h_S$.
	
	For $\g=0$  the BPS states in the multiplet are annihilated by two superconformal charges $G_{-1/2}^{\a\pm}$, leading to a shorter multiplet. A long multiplet splits here into four short ones. The structure  is  
	\be
	\g =0: 
	\begin{array}{|l|c|}\hline 	{\rm level} & (h_S; j; \tilde j) \ {\rm bosonic\  irreps \ (for } j,\tilde j \geq 1)\\ \hline 
0& (j , \tilde j)_j\\ 
\half	& (j- \half , \tilde j - \half)_{j + \half }\oplus(j- \half , \tilde j + \half)_{j + \half }\\\
1 & (j -1 , \tilde j )_{j + 1 }\\ 
\hline
\multicolumn{2}{|c|} {	
	{ (h_0; j;\tilde j)\sim (h_S; j, \tilde j) \oplus \left(h_S; j+ \half, \tilde j- \half\right)\oplus \left(h_S; j+ \half, \tilde j+ \half\right)  \oplus \left(h_S; j +1, \tilde j\right)}}\\ \hline
	\end{array}\label{shortg0}
	\ee 
	For $\g<0$ the derivation of the bosonic content of the  short multiplet  is more involved. As we saw above, the BPS state appears at level $1/2$ and therefore leads to  some representations at  level 1  in  (\ref{longmult}) to be absent in the short multiplet. In addition, an analysis  
	of the norms of the highest weight primaries in Appendix \ref{Apprep} shows that states with vanishing norm appear  already  at level $1/2$. Indeed, one finds that the states in the $(j+1/2, \tilde j-1/2)_{h_S + \half}$ representation in  (\ref{longmult})  drop out. This truncation is consistent with the splitting of a long multiplet into two short ones:
	\be
	\g <0:
	\begin{array}{|l|c|}\hline     	{\rm level} & (h_S; j; \tilde j) \ {\rm bosonic\  irreps \ (for } j,\tilde j \geq 1)\\ \hline         
0 & (j , \tilde j)_{h_S}\\ 
\half & (j+ \half , \tilde j + \half)_{	h_S + \half}\oplus(j- \half , \tilde j + \half)_{	h_S + \half}\oplus(j- \half , \tilde j - \half)_{	h_S + \half}\\
1 & (j  , \tilde j+1 )_{	h_S + 1}\oplus(j , \tilde j )_{	h_S + 1}\oplus(j -1 , \tilde j )_{	h_S + 1}\\
{3 \over 2} & (j- \half , \tilde j + \half)_{h_S + {3 \over 2}}\\
\hline
\multicolumn{2}{|c|} {		  (h_0; j;\tilde j)\sim  (h_S; j, \tilde j) \oplus \left(h_S; j+ \half, \tilde j- \half\right)}\\ \hline
\end{array}\label{shortgl0}
\ee

The structure of the short multiplets for $\g>1$ and $\g=1$ can be obtained from (\ref{shortgl0}) and (\ref{shortg0}) by switching the roles of $su(2)$ and $\widetilde{su(2)}$, e.g.
\be
\g>1:
\begin{array}{|l|c|}\hline    	{\rm level} & (h_S; j; \tilde j) \ {\rm bosonic\  irreps \ (for } j,\tilde j \geq 1)\\ \hline    
0 & (j , \tilde j)_{	h_S}\\ 
\half & (j+ \half , \tilde j + \half)_{	h_S + \half}\oplus(j+ \half , \tilde j - \half)_{	h_S + \half}\oplus(j- \half , \tilde j - \half)_{	h_S + \half}\\
1 & (j+1  , \tilde j )_{	h_S + 1}\oplus(j , \tilde j )_{	h_S + 1}\oplus(j  , \tilde j-1 )_{	h_S + 1}\\
{3 \over 2} & (j+ \half , \tilde j - \half)_{h_S + {3 \over 2}}\\
\hline
\multicolumn{2}{|c|} {	(h_0; j;\tilde j)\sim  (h_S; j, \tilde j) \oplus \left(h_S; j- \half, \tilde j+ \half\right)}\\ \hline
\end{array}\label{shortgg1}
\ee
For small $j,\tilde j\leq 1/2$, these short multiplets  truncate in a straightforward manner so that no negative spin representations appear. Similarly, for $0\leq \g \leq 1$, the splitting rules for the long multiplets get modified so that no  short multiplets of negative spin appear. However for $\g<0,\tilde j=0$ and $\g>1, j=0$,  we see from (\ref{shortgl0}, \ref{shortgg1}) that this naive rule would not lead to a consistent splitting of the long multiplet;  instead we shall
presently see that in these cases a new type of multiplet appears in the splitting rule.
\subsection{Extra-short multiplets}\label{subsec:extrashortmult}
The  short multiplets we found so far were obtained by lowering  the lowest $L_0$-weight $h_0$ in  a long multiplet $(h_0; j;\tilde j)$ until we hit the unitarity bound $h_S (j, \tilde j)$.  However 
there exist additional short multiplets whose  primary weight lies below the corresponding $h_S$; these contain even fewer bosonic representations and we will refer to them as `extra-short'.   Their existence is related to the peculiar structure of the short multiplets outside of the range $0\leq \g \leq 1$ and has, to our knowledge, not been discussed  in the literature.   As we will see below, they do appear in explicit models and contribute to the superconformal index.  

Extra-short multiplets exist in the range  $\g<0$ for $\tilde j =0$ and in the range  $\g>1$ for $ j =0$. One way to derive their existence 
is to consider the splitting of  long multiplets at $j=0$ or $\tilde j=0$ when we lower $h_0$ down to $h_S$. Let us consider $\g <0$ and $\tilde j =0$. From (\ref{longmulttildejt0})   we see that the long multiplet contains 10 bosonic representations, while the short multiplet (\ref{shortgl0}) contains only 7 bosonic irreps. From this we infer the 
existence of an extra-short multiplet containing 3 bosonic irreps at primary weight 
\be h_{ES} (j,0) = (1-\g) j .\ee
Hence for $\g <0, \tilde j =0 $, the types of multiplet appearing as a function of primary weight look like:
\begin{center}
\includegraphics[height=1.5cm]{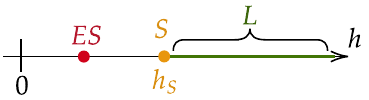}
\end{center}
The bosonic content is
\be
\g <0:  
\begin{array}{|l|c|}\hline    	{\rm level} & (h_{ES},j,0) \  {\rm bosonic\  irreps\ (for} j\geq 1)\\ \hline  
0 & (j , 0)_{h_{ES}}\\ 
\half & (j- \half , \half)_{	h_{ES} + \half}\\
1 & (j-1 , 0 )_{h_{ES} + 1}\\
\hline
\multicolumn{2}{|c|} {	(h_0; j;0)\sim (h_{S}; j; 0) \oplus (h_{ES}; j+ 1; 0)}\\ \hline
\end{array}\label{extrashortg0}
\ee
Similarly, one finds extra-short multiplets for $\g >1$ and $j=0$  with
\be h_{ES} (0, \tilde j) = \g \tilde j .\ee
The extra-short  representations contain  BPS states at level 0, more specifically 
\be 
\begin{array}{|c|c|c|}\hline 
{\rm range} &  h_{ES}&G_{-1/2}^{\a \tilde \b}\ {\rm BPS\ state}\\\hline
\g > 1 &   \g \tilde j  &| h_{ES}  ,0 , \tilde \b \tilde  j  \rangle \\
\g <0 &   (1-\g)  j&  | h_{ES}  , \a j ,0 \rangle\\ \hline
\end{array} \label{eBPScondstableab}
\ee

\subsection{Superconformal index}\label{Secindex}

We will presently see how, in theories with $D(2,1;\a )$-symmetry, we can define a unique superconformal index which captures information about their short and extra-short multiplet content.   
To begin with however, it will be useful to review the Witten-type indices which are defined  in non-conformal theories possessing only the  $\caln =4$ subalgebra (\ref{Nis4subalg}) 
with supercharges transforming as doublets under the $su(2) \oplus \widetilde {su(2)}$ R-symmetry. 
In such theories one can define  refined Witten indices by picking any real supercharge and introducing a chemical potential for a combination of $J_3$ and $\tilde J_3$ which commutes with it. 
A special role is played by   the real combination of supercharges
\be 
\calq := Q^{-+} - Q^{+-}
\ee
which is a singlet under the diagonal $su(2)_{\rm diag} \subset  su(2) \oplus \widetilde {su(2)} $ part of the $R$-symmetry. Therefore we can define  refined Witten indices\footnote{In theories such as  quiver mechanics which have a (3+1)-dimensional origin and where, say,  $su(2)$ can be interpreted as spatial angular momentum,  $\O[q]$ is called the {\em protected spin character}.}   
\be 
\O[q] = \tr (-1)^{2 J_3} e^{ - \b H} q^{- 2(J_3 + \widetilde J_3)}, \qquad 
I[q] = \tr (-1)^{2 \widetilde J_3} e^{ - \b H} q^{- 2(J_3 + \tilde J_3)} \label{OmBPS}
\ee 
which  decompose into characters of the diagonal $su(2)_{\rm diag}$. 
The two indices differ only in the choice of $\ZZ_2$ grading  and are related by
\be 
\O[ q]= I [ -q].
\ee

In theories which are in addition conformally invariant, dilatation symmetry implies that the Hamiltonian generically has a continuous spectrum extending down to zero. The indices (\ref{OmBPS}) are in this case  highly subtle objects which count normalizable states at the bottom of a continuum.  In this case there exists  a better behaved   superconformal index, which  is just a standard Witten-type index with respect to $\caln =2$ quantum mechanical subalgebra constructed from some complex superconformal generator and its conjugate, such that their anticommutator is  a `Hamiltonian' with discrete spectrum. 
﻿
For systems with  $D(2,1;\a)$ symmetry, there  are four natural choices for this $\caln =2$ subalgebra, namely  $(G_{-1/2}^{\a \tilde\b },(G_{-1/2}^{\a \tilde\b })^\dagger, \calh_{\a \tilde \b})$ for $\a, \tilde \b \in \{ +,-\}$. The corresponding `Hamiltonians'  $\calh_{\a\tilde\b}$ were given in (\ref{calhs}) and are expected to have discrete spectrum in physical theories. 
Since the commutant of this $\caln =2$ subalgebra in $D(2,1;\a)$ has rank one, we can, in any $D(2,1;\a )$ symmetric theory,   define refined superconformal  indices depending on a single fugacity parameter $q$ as follows
\be 
\tilde \O [q ] = \tr (-1)^{2 J_3} e^{ -\b \calh_{\a\tilde \b } } q^{ 2\calj_{\a\tilde \b}},\qquad  \tilde I [q ] = \tr (-1)^{2 \tilde J_3}e^{ -\b \calh_{\a\tilde \b} } q^{ 2\calj_{\a\tilde \b}},
\label{Idef}
\ee
where 
$\calj_{\a\tilde \b}$ is a Hermitean $u(1)$ generator which commutes with $G_{-1/2}^{\a \tilde\b }$ which we take to be
\be 
\calj_{\a \tilde \b}=  \a J_3- \tilde \b \tilde J_3.\label{caljdef}
\ee
As in the $\caln =4$ case the indices  in  (\ref{Idef}) differ in the choice of $\ZZ_2$ grading and are related by 
\be 
\tilde \O [q ] = \tilde I [- q ].
\ee
We note that, in contrast with the BPS indices (\ref{OmBPS}), the $u(1)$ generator $\calj_{\a \tilde \b}$ in (\ref{Idef}) is not  part of an $su(2)$ commuting with $\calh_{\a \tilde \b}$ and therefore the indices will generically not be  combinations of $su(2)$ characters. 

Either index in (\ref{Idef})  receives contributions from BPS states annihilated by $\calh_{\a \tilde \b}$. 
From our discussion of the BPS states present in short and extra-short representations in the previous section (see   (\ref{BPScondstableab}, \ref{eBPScondstableab})), 
the indices defined for different values of $\a, \tilde \b$ receive contributions from different states in each short multiplet. It is straightforward to see that they  capture the same representation content and are thus equivalent.
In fact, our choice of overall sign in (\ref{caljdef}) is such that the index is independent of  $\a $ and $\tilde \b$. Indeed,  reading off  
the quantum numbers of the BPS states listed in (\ref{BPScondstableab},\ref{eBPScondstableab}) one checks that the contribution of a short multiplet $(h_S;j;\tilde j)$ to the index is independent of the choice of $\a$ and $\tilde \b$ and is, in the various ranges of $\g$, given by:
\begin{align}
\tilde I_{(h_S;j;\tilde j)} [q] &= \left\{ \begin{array}{l} 
	- (-1)^{2 \tilde j} q^{- 2(  j + \tilde j  {+ 1})}\\
	(-1)^{2 \tilde j} \chi_j (q) q^{ -2 \tilde j} \\
	(-1)^{2 \tilde j} q^{ 2(  j - \tilde j )}\\
	(-1)^{2 \tilde j} \chi_{\tilde j} (q) q^{ -2 j} \\
	- (-1)^{2 \tilde j} q^{ 2(  j + \tilde j  {+ 1})}
\end{array} \right. &  \begin{array}{l}  {\rm for\ } \g>1\\
	{\rm for\ } \g=1\\
	{\rm for\ } 0< \g < 1\\
	{\rm for\ } \g=0\\
	{\rm for\ } \g<0
\end{array}\nonu
\tilde I_{(h_{ES};0;\tilde j)} [q] &=    (-1)^{2 \tilde j}  q^{-2 \tilde  j } & {\rm for\ }  \g >1 \nonu 
\tilde I_{(h_{ES};j;0)} [q] &=     q^{2  j } & {\rm for\ }  \g <0  \label{shortcontrs}
\end{align}
where 
$\chi_j (q)$ stands for the spin-$j$ $su(2)$ character
\be 
\chi_j (q) =q^{ - 2j} +q^{ - 2 (j-1)} + \ldots + q^{2j}=   { q^{2  j+1} -  q^{- 2  j- 1} \over q - q^{-1}} .
\ee
As a consistency check one verifies  that the result (\ref{shortcontrs}) is also obtained from  evaluating the weighted sum of  characters of the R-symmetry representations listed in tables (\ref{short0g1},\ref{shortg0},\ref{shortgl0}). 

To summarize, in a theory containing $N_S (j, \tilde j)$ short multiplets and $N_{ES} (j, \tilde j)$ extra-short multiplets  with R-charge $(j, \tilde j)$ the index evaluates to
\be  {\begin{array}{lrcl}
	\g >1: &		\tilde I [q] &= &-  \sum_{j, \tilde j} (-1)^{2 \tilde j} N_{S} (j,\tilde j )  q^{- 2(  j+ \tilde j  {+1})} + \sum_{\tilde j}  (-1)^{2 \tilde j} N_{ES}(0,\tilde j)   q^{- 2 \tilde j } \vspace{0.2cm}\\
	\g = 1: &		\tilde I[q] &=&  \sum_{j, \tilde j} (-1)^{2 \tilde j} N_{S} (j,\tilde j)   q^{- 2 \tilde j} \chi_{ j} (q)\vspace{0.2cm} \\
	0<\g<1: & 		\tilde I [q] &= &  \sum_{j, \tilde j} (-1)^{2 \tilde j} N_{S} (j,\tilde j)  q^{ 2(  j- \tilde j )}  \vspace{0.2cm}\\
	\g = 0: &		\tilde I [q] &=&  \sum_{j, \tilde j} (-1)^{2 \tilde j} N_{S} (j,\tilde j)   q^{ 2 j} \chi_{\tilde j} (q)\\
	\g <0: &		\tilde I [q] &= &-  \sum_{j, \tilde j} (-1)^{2 \tilde j} N_{S} (j,\tilde j)  q^{ 2(  j+ \tilde j  {+1})} + \sum_{ j} N_{ES}( j,0)   q^{ 2  j } 
	\end{array}}
	\label{inddegs}
	\ee

	For definiteness, when computing the superconformal index in concrete models in the rest of this paper, we will pick the signs  $\a = -, \tilde \b =+$ in (\ref{Idef}), i.e. we will compute the index
	\be 
	\boxed{\tilde I [q]= \tr (-1)^{2 \tilde J_3}e^{ -\b \calh_{-+} } q^{ - 2( J_3 + \tilde J_3)}, \qquad \calh_{-+} := 2( L_0 + (1-\g)  J_3 - \g  \tilde J_3 ) ,\label{Itildedef} }
	\ee
	which receives contributions from superconformal BPS states satisfying 
	\be 
	G_{-1/2}^{-+}|BPS \rangle = (G_{-1/2}^{-+})^\dagger |BPS \rangle=0.
	\ee
	For later reference, we list from (\ref{BPScondstableab}) the  type of $su(2) \oplus \widetilde{su(2)}$  weights  these BPS states carry for the various ranges of $\g$:
	\renewcommand{\arraystretch}{1.4}
	\be
	\begin{array} {|c||c|c|c|c|c|}\hline
& \g >1& \g =1 &0<	\g <1& \g =0 &\g <0\\ \hline 
su(2) \oplus \widetilde{su(2)} \ {\rm weight}	& ({\rm hw, hw})&  ({\rm  anything, hw }) &  ({\rm lw, hw}) &  ({\rm lw, anything}) &  ({\rm lw, lw}) \\
\hline
\end{array}\label{RchargeBPS}
\ee
\renewcommand{\arraystretch}{1}

Let us now comment on some properties of the superconformal index and on its relation to other indices which have appeared  in the literature:
\begin{itemize}
\item From the expressions in (\ref{shortcontrs}) for the contributions of short multiplets to the index, we see that $\tilde I[q]$ has special analytic properties for certain ranges of $\g$. In particular, for $\g<0$ only positive powers of $q$ can appear, i.e. $\tilde I [q]$  is an entire function of $q$.
For $\g>1$ only negative powers can appear and  $\tilde I [q^{-1}]$ is an entire function  of $q$. For $0\leq \g \leq 1$ both positive and negative powers of $q$ can in principle appear. 
\item Our index $\tilde \O[q]$ agrees with the superconformal index defined in \cite{Gaiotto:2004pc}. Indeed, 
defining
\be 
y = e^{-2 \b (1-\g)} q^{-2}, \qquad z = e^{-2 \b \g} q^{2},
\ee
we can rewrite (\ref{Idef}) as
\be
\tilde \O[q] =\tr (-1)^{2 J_3} y^{L_0 - \a J_3} z^{L_0 - \tilde \b \tilde J_3}\label{Istrom}
\ee
which  agrees with (A.3) in \cite{Gaiotto:2004pc}. 

\item  We can also relate our superconformal index to an index for $\caln=2$ superconformal systems which was studied in  \cite{Raeymaekers:2024ics}.  The algebra $D(2,1;\a)$ has a subalgebra $su(1,1|1) \oplus u(1)_J$ whose  generators are labelled as $(L_m, \calg_{\pm \half}, \calg_{\pm \half}^\dagger, R)$ and $J$ respectively. They can be  embedded in $D(2,1;\a)$ as follows: 
\be
\calg_{\pm \half} =  - i \sqrt{2} G_{\pm \half}^{-+}, \qquad
R =2 \left( \g \tilde J_3 - (1-\g) J_3 \right), \qquad
J =  {2 (1-\g) }(J_3 + \tilde J_3). 
\ee
The phases of the supercharges and the normalization of $J$ were chosen to agree with the choices in \cite{Raeymaekers:2024ics}, so that the (anti-)commutation relations  are given by (2.22-2.24) in that work.
	In \cite{Raeymaekers:2024ics}    refined superconformal indices $	\cali_\pm [q] $ for the  $su(1,1|1) \oplus u(1)$  algebra were defined as
	\be 
	\cali_\pm [q] = \tr (-1)^F e^{-\b \left( L_0 \pm {R\over 2}\right)}q^{ J},\label{Nis2index} 
	\ee 
	Here, $F$ is a fermion number operator which  in the $D$-dimensional sigma models (with $D$ a multiple of 4) of interest, as we will see,  is related to $\tilde J_3$ as
	\be 
	F = 2 \tilde J_3 + {D\over 4}.
	\ee
	Using these relations we see that the $D(2,1;\a)$ index $\tilde I [q]$  
	is related to  the refined
	$su(1,1|1) \oplus u(1)$  indices as follows, 
	\be 
	\tilde I [q] = (-1)^{D \over 4} \cali_\pm [q^{\pm{1\over 1-\g}}].\label{N4N2indices}
	\ee
	In particular, it is a useful consistency check that in models with enhanced  $D(2,1;\a)$ symmetry the two quantities corresponding to the sign choices on the RHS must be equal.
	\item   In theories which possess additional symmetries $S_a$ which commute among themselves and with the $D(2,1; \a )$ generators, one can define a  further refined  superconformal index which keeps track  	of the $S_a$ quantum numbers of the (extra-) short multiplets as follows:
	\be 
	\boxed{\tilde I [q, \{ z_a\}]= \tr (-1)^{2 \tilde J_3}e^{ -\b \calh_{-+} } q^{ - 2( J_3 + \tilde J_3)} \prod_a z_a^{S_a}, \qquad \calh_{-+} := 2( L_0 + (1-\g)  J_3 - \g  \tilde J_3 ) .\label{Itildedefgen} }
	\ee
\end{itemize}

\section{Gauged sigma models with $D(2,1;\a)$ symmetry}\label{Secsigma}
In this section we describe a   class of $D(2,1;\a)$-symmetric theories which take the form of quantum mechanical  gauged sigma models. These have a  target space which is weakly hyperK\"ahler  with torsion (wHKT)  and possesses a group of symmetries which we gauge in the sigma model. In addition, the target space needs to possess a conformal Killing vector and satisfy additional   geometric requirements which we  review, referring to \cite{Mirfendereski:2022omg} for the technical details. We restrict our attention to models in which the gauged  isometry group is abelian.
This subclass of models  contains important physical examples, such as D-brane quiver quantum mechanics in an AdS$_2$ scaling limit \cite{Anninos:2013nra,Mirfendereski:2020rrk}.   We  give the explicit expressions for the $D(2,1;\a)$ charges, referring to   \cite{Mirfendereski:2022omg} for      derivations,  and discuss how to deal with the constraints arising from gauging in order to construct the physical Hilbert space.

\subsection{$D(2,1;\a)$ symmetric sigma models and target space geometry}
We consider a gauged  sigma model describing a worldline embedded in a target space with 
bosonic coordinates  $x^A (t)$ and fermionic coordinates $\chi^A (t)$, $A = 1 , \ldots ,D$. The Lagrangian takes the form
\bea 
L &=& L^{(1)} +  L^{(2)}\label{L}\\
L^{(1)} &=&  A_A \dot x^A + a^I \m (k_I) - {i \over 2} F_{AB} \chi^A \chi^B\label{L1}\\
L^{(2)} &=&   \half G_{AB} D_t x^A D_t x^B + {i \over 2}  G_{AB}\chi^A \check D_t \chi^B -  {1 \over 12} \pa_{[A} C_{BCD]}  \chi^A  \chi^B  \chi^C  \chi^D,
\eea
where the various covariant derivatives are defined as
\bea 
D_t x^A &:=& \dot x^A -  a^I k_I ^A\\
\check D_t \chi^A &:=& \check \nabla_t \chi^A +  a^I \check \nabla^A k_{IB}  \chi^B \\
\check \nabla_t \chi^A &:=& \dot \chi^A + \check \G^A_{\ BC}  \dot x^B \chi^C, \qquad \check \G^A_{\ BC}:= \G^A_{\ BC} + \half  C^A_{\ BC} 
\eea
Here, the coefficient functions $A_A (x), G_{AB}(x)$ and $C_{ABC}(x)$ can be interpreted as the components of a  gauge potential, metric and torsion tensor on the target manifold respectively. The $\check \G^A_{\ BC}$ are connection coefficients for a torsionful covariant derivative denoted as $\check \nabla$.
The   $k_I, I = 1 \ldots N$ are Killing vectors of the target space. These correspond a priori to   global symmetries of the sigma model which have been gauged by the introduction of  worldline gauge fields $a_I (t)$. The gauge transformations are
\be
\d_\l x^A = \l^I k_I^A,\qquad  \d a_I = \dot \l^I,\qquad  	\d_\l \chi^A = \l^I \pa_B k^A_I \chi^B.\label{deltagauge}
\ee
In what follows we will make the simplifying assumption that the Killing vectors $k_I$ (and the associated gauge transformations) commute\footnote{We could simplify the action by partially fixing the coordinate freedom so that the components of $k_I$ are constant,  $\pa_A k_I^B =0$. The fermions are then gauge invariant and their covariant derivative simplifies to
	$\check D_t \chi^A = \dot \chi^A + \left( \G^A_{\ BC} + \half  C^A_{\ BC} \right) D_t x^B \chi^C$.
	If it's possible to choose the target space gauge potential to globally satisfy $\call_{k_I} A =0$, the first two terms in (\ref{L1}) also take a `minimally coupled' form  $A_A \dot x^A + a^I \mu(k_I) = A_A D_t x^A$.}, 
\be
[k_I, k_J] =0,
\ee 
referring to \cite{Mirfendereski:2022omg} for the generalization to the nonabelian case. We will also assume that the abelian isometry generated by the $k_I$ acts freely, i.e. without fixed points\footnote{As we will see below, the target spaces for conformal sigma models typically have a conical singularity. In this case we assume that the action is free away from the singularity at the tip of the cone.}. 
The full set of geometric constraints on the target space  tensors ensuring gauge invariance under (\ref{deltagauge}) is then 
\be
i_{k_I} F = d \m (k_I), \qquad   \call_{k_I} \m(k_J) =0, \qquad  \call_{k_I} G =  \call_{k_I} C = 0, \label{Killconds}
\ee
where $i_k$ denotes the interior derivative and $\call_k$ the Lie derivative with respect to $k$. The first condition serves to define the global functions $\m (k_I)$ appearing in (\ref{L1}). From the mathematical point of view the  $\m (k_I)$ are moment maps  of the $k_I$-action on the $U(1)$ bundle with gauge connection $A$. The first and second conditions in (\ref{Killconds}) imply that the infinitesimal $u(1)^N$ action on the target manifold  lifts  equivariantly to the gauge  bundle.    
Note that the  $\m (k_I)$ are only  defined up to additive constants.

For the Lagrangian to be $\caln=4$ supersymmetric,  the target space needs   to  be a weakly hyperK\"ahler  with torsion (wHKT) manifold. This means that it admits three integrable complex structures $\calj^i$ which obey a quaternionic algebra and with respect to each of which the metric is Hermitean.  
In addition, the target space field strength needs to be Hermitean with respect to all complex structures.  These conditions can be written as:
\begin{align}
	(\calj^i)^A{}_C (\calj^j)^C{}_B& =-\delta^{ij}\delta^A_B+\epsilon_{ijk}(\calj^k)^A{}_B, & \caln(\calj^i,\calj^j)^A_{BC} &=0 , \nonu
	F_{AC}(\calj^i)^C{}_B+F_{CB}(\calj^i)^C{}_A &=0, & 
	G_{AC}(\calj^i)^C{}_B+G_{CB}(\calj^i)^C{}_A &=0 ,\label{Nis4conds1}
\end{align}
where $\caln$ is the Nijenhuis concomitant. Furthermore, the complex structures need to be covariantly constant with respect to the same torsionful connection $\check \nabla$: 
\be 
\check \nabla_A (\calj^i)_{BC} = 0  .
\ee
For each complex structure, this equation determines the torsion tensor uniquely to be the so-called Bismut torsion
\be 
C_{ABC} = - 3 J^D{}_A \calj^E{}_B \calj^F{}_C \nabla_{[D} \calj_{EF]} .\label{CJbism} 
\ee
The statement is therefore that   the three complex structures $\calj^i$ share the same Bismut torsion.
Compatibility of supersymmetry and  gauge invariance requires the $k_I$ to be tri-holomorphic Killing vectors:
\be 
\call_{k_I} \calj^i = 0.\label{Nis4conds4}
\ee
For the explicit supersymmetry transformations of the fields we refer to \cite{Mirfendereski:2022omg}.	 The first-order and second-order Lagrangians $L^{(1)}$ and $L^{(2)}$ are separately invariant (up to total derivatives).

We should remark at this point that, despite the absence of an explicit potential term in the Lagrangian,   the gauged models do in effect possess a potential which appears upon integrating out the gauge fields $a_I$ :
\be
V = \frac{1}{2} G^{IJ} \m (k_I) \m (k_J).\label{potgauged}
\ee
The actual moduli space is therefore  the vanishing locus of the moment maps $\m (k_I)$ (modulo gauge directions), which will naturally appear   in our localization formulas below.

We will study models in which the $\caln = 4$ supersymmetry is extended to $D(2,1;\a)$ superconformal symmetry. For this to happen the target space needs to possess a tri-holomorphic conformal Killing vector $\x$:
\be 
\call_{\x} G_{AB} = -G_{AB}, \qquad   \call_\xi (\calj^i)^A{}_B =0,\label{D21aconds1}
\ee
which has to satisfy a number of additional conditions.  To spell these out we  first define a number of derived quantities:
\be
h^I := G^{IJ} \x_A k_J^A , \qquad 	\omega_\m^A:= (\bar \calj_\m)^A_{\ B} \xi_\perp^B, \qquad  V_A^{\m I}= ( \calj^\m)^B_{\ A} \partial_B h^I, \qquad \tilde\gamma^I{}_J= \call_{k_J} h^I, \label{defaux}
\ee
where
\be 
G_{IJ} := k_{IA} k_J^A,  \qquad  \calj^\m := (\calj^i, {\bf 1}),   \qquad 	\bar \calj^\m := (- \calj^i, {\bf 1}) , \qquad \m = 1, \ldots, 4.
\ee
An important role is played by the vector $\x_\perp$, the projection of $\x$ orthogonal to the isometry directions:
\be 
\x_{\perp A} := \x_A - h^I k_{IA}.
\ee
Conformal invariance requires that the one-form $\x_\perp^\flat$ is exact:
\be 
\x_{\perp A} =  - \half \pa_A K, \qquad K =  2 \x_{\perp A} \x_\perp^A,
\ee
where the function $K$ will turn out to be the generator of special conformal transformations.

The remaining conditions for $D(2,1;\a)$ invariance read
\begin{align}
	\call_{\xi} k_I^A&=-\tilde\gamma^J{}_I k_J^A ,  &  
	\partial_{[A}V^{iI}_{B]}&=0 , &
	\call_\xi h^I &=\tilde\gamma^I{}_J h^J ,\label{D21aconds2}\\
	i_{\x} F &= d ( h^I \m(k_I) ) , &
	{\call_\x \m(k_I)} &=-{\tilde\g^J_{\ I}\m(k_I)}, &    C_{ABC}\x_{\perp}^C &= 2  k_{I [A} \pa_{B]} h^I,
	\label{D21alphaconds}
\end{align}
and 
\be
\call_{\omega^i} (\calj^j)^A{}_B=(1-\g)\epsilon_{ijk}(\calj^k)^A{}_B+k_I^A V^{i I}_C (\calj^j)^C{}_B-(\calj^j)^A{}_C k^C_I V^{i I}_B.\label{D21aconds4}
\ee
The latter identity determines the value of $\a$ in $D(2,1;\a)$ (recall that $\g := {\a /(1+\a)}$).
The value of $\g$ can also be inferred from the following identity, which is a consequence of the above:
\be
[\omega_i,\omega_j] =\epsilon_{ijk}\left((1-\g)\o_k+(\mathcal{L}_{\o_k}h^I) k_I\right).
\ee
Further identities satisfied by these tensors are listed in Appendix A of \cite{Mirfendereski:2022omg}. We remark that while the definition (\ref{Killconds}) determines the $\m(k_I)$ only up to a constant, the second superconformal invariance condition in (\ref{D21alphaconds})  does not in general allow this freedom. The constant term in $\m(k_I)$ should be thought of as a  part of the definition of the model, different choices generically being inequivalent. For example, in non-conformal quiver sigma models, the Fayet-Iliopoulos terms enter as constant terms in the $\m(k_I)$.

For the full  superconformal transformation rules we once again refer to
\cite{Mirfendereski:2022omg}.
The transformations of the fields under  the $su(2)$ R-symmetry can be derived from the anticommutators of the superconformal generators (see (\ref{d21aalg})). Denoting the $su(2)$ transformation parameters by  $r^i$ the fields transform as
\begin{eqnarray}
	\delta_r x^A&=&-{( 1- \g)^{-1}}\,r^i\omega_{i}^A\label{def omega} ,\nonu
	\delta_r a^I&=&( 1- \g)^{-1}\,r^i V_A ^{i\, I}D_t x^A\label{ar1} ,\nonu
	\delta_r \chi^A&=&-( 1- \g)^{-1}\,r^i\left(\partial_B\omega_i^{A}+V_B^{i I}k_I^A\right)\chi^B-  \half  r_i (\calj^i)^A_{\ B} \chi^B.\label{rferm}
\end{eqnarray}
The  $\widetilde{su(2)}$ R-symmetry acts only on the fermions as follows:
\be 
\d_{\tilde r} x^A= \d_{\tilde r} a^I =0, \qquad \d_{\tilde r} \chi^A = \half \tilde r_i (\calj^i)^A_{\ B} \chi^B.\label{rtildegauged}
\ee

To gain some insight into the	target space geometry we note  that special adapted coordinates can be chosen  such that
\be 
\x_\perp  = - \half R \pa_R, \qquad k_I = \partial_{x^I}, \qquad K ={R^2 \over 2},
\ee 
in terms of which  the metric takes the form:
\be 
ds^2 = d R^2 + R^2 d\tilde s^2_{D- N-1} + G_{IJ} (dx^I + B^I)(dx^J + B^J).\label{concoordgen}
\ee
The isometry directions are fibered over a conical base space, which means that generically the target space will be singular at the tip $R=0$ of the cone. 

In this subsection we reviewed the condition for gauged sigma models to be $D(2,1;\a )$ invariant. One can of course also  consider ungauged sigma models with wHKT target spaces; the conditions for  $D(2,1;\a )$ invariance  arise in this case from letting $k_I \to 0$ in the above and simplify to the conditions derived in \cite{Michelson:1999zf}.

\subsection{Quantum theory}
We now discuss the quantization of the sigma models introduced in the previous subsection  and the Hilbert space realization of the $D(2,1;\a )$ generators. Since we are dealing with gauged sigma models, the phase space will be subject to   first class constraints. It's straightforward to see that the canonical Hamiltonian derived from (\ref{L}) takes the form
\be H = H_{|a^I \to 0} + a^I M_I,
\ee
with $M_I$ the generators  of the gauge transformations (\ref{deltagauge}).
The worldline gauge fields $a_I$ therefore  enter as Lagrange multipliers imposing the set of commuting first-class constraints
\be 
M_I \approx 0. \label{Mconstr}
\ee
We will start by constructing a `large' Hilbert space $\calh$ without imposing
the constraints (\ref{Mconstr}). On this Hilbert space, it is possible to construct operators which satisfy the $D(2,1;\a )$ (anti-)commutation  relations weakly, i.e. up to combinations of the gauge generators $M_I$.  
Subsequently we address how to impose the  constraints to obtain the reduced physical Hilbert space $\calh_{\rm phys}$ on which the generators satisfy the  $D(2,1;\a )$ algebra. 

In going to the canonical formalism  it is useful to work with 
bosonic momenta $\tilde p_A$ which arise from varying the Lagrangian while  keeping fixed  the flat-space-index fermions $\chi^{\underline{A}} = e_A^{\underline{A}} \chi^A$ (underlined indices are flat indices and $ e_A^{\underline{A}}$ denote vielbein components),
\be 
\tilde p_A := \left. {\pa L \over \pa \dot x^A}\right|_{\{ \chi^{\underline{B}}\}}.
\ee
To quantize the model  we have to represent the canonical (anti-) commutators\footnote{We will make no notational distinction between classical phase-space functions and quantum operators, hoping that it is clear from the context which is meant.}
\be 
[ x^A, \tilde p_B] = i \d^A_B, \qquad \{\chi^A, \chi^B\} = G^{AB}, \qquad [\tilde p_A, \chi^{\underline B}] =0.
\ee
We accomplish this by taking our large	 Hilbert space $\calh$ to be that of  Dirac spinors on the target manifold and by representing the  canonical variables as 
\be 
\tilde p_A = - i \pa_A, \qquad \chi^A = {\G^A \over \sqrt{2}},\label{quant}
\ee
where $\G^A$ are Dirac matrices. 
The inner product on  $\calh$ is the standard coordinate invariant one\footnote{We should  note that $\tilde p_A$ are not Hermitean with respect to (\ref{innprod large}) but satisfy 
	\be\tilde  p_A^\dagger = {1 \over \sqrt{G}} \tilde p_A \sqrt{G}= \tilde p_A - i \G_{AB}^B.
	\ee}
\be 
( \Psi_1 |  \Psi_2)  = \int d^D x \sqrt{G}  \Psi_1^\dagger  \Psi_2,\label{innprod large}
\ee
where the wavefunctions are assumed to transform as scalars. 

Now let us discuss the first class constraints $M_I \approx 0$. The gauge generators act on the Hilbert space as \cite{Mirfendereski:2022omg}
\be
M_I=
-i L^{(A)}_{k_I} \label{MI}
\ee
where we introduced the notation $L^{(A)}_v$ for the spinorial Lie derivative with respect to a Killing vector $v$, covariantized with respect to the background gauge field $A$:  
\be L_v^{(A)} = L_v - i( i_v A + \m ( v )), \qquad  L_v = v^A\left( \pa_A +{1 \over 4} \o_{ABC}\G^B \G^C \right)  +{1\over 4 } \nabla_A v_B \G^A \G^B.\label{spinLiedef}
\ee
To reduce the Hilbert space under the commuting first-class constraints (\ref{Mconstr}), we can  apply Dirac's simple quantization method  and impose the constraints as operator equations (BRST quantization would give equivalent results \cite{Henneaux:1992ig}). That is, we take the physical Hilbert space $\calh_{\rm phys}$ to be the subspace of states $ \Psi_{\rm phys} $ annihilated by the gauge charges,
\be
M_I \Psi_{\rm phys}  =0.\label{Diracconstr}
\ee
The inner product on the physical Hilbert space is taken to be \cite{Henneaux:1992ig}
\be 
\langle \Psi_1 |  \Psi_2 \rangle = \int d^D x \sqrt{G} \prod_I \d (F_I) {\det} \left( \{ F_J, M_K \}_{PB} \right) \Psi_1^\dagger  \Psi_2,\label{innprod small}
\ee
where $F_I (x^A)$ are bosonic gauge-fixing functions, each allowing to eliminate one of the variables $x^A$ in terms of the others. We note that the construction naturally yields the invariant  $\sqrt{G}$ measure on the full wHKT space; one could work with the standard measure on the quotient space  by the gauged symmetries (involving the quotient metric $\tilde G$) upon making a similarity transformation $ \Psi = (\tilde G /  G)^{1/4} \Psi_{\rm quotient}$.

Now let us give expressions for the $D(2,1;\a)$ generators, starting with the fermionic charges. The  generators  $Q^{\a \tilde \b}$  of ordinary $\caln = 4$ supersymmetry (see (\ref{Nis4subalg})) take the most manageable form in complex coordinates  adapted  to one of the complex structures. 
Choosing complex coordinates adapted to $\calj^3$, in which
\be 
(\calj^3)^m_{\ \ n} = i \d^m_n, \qquad   (\calj^3)^{\bar m}_{\ \ \bar n} =  -i \d^{\bar m}_{\bar n}, \qquad  m = 1, \ldots, {D\over 2}, \label{adaptcoords}
\ee   
the supercharges $	Q^{-+}$ and $Q^{+-}$ take the form \cite{Smilga:2020nte,Mirfendereski:2022omg,Raeymaekers:2024ics}\footnote{Here we are assuming that we have chosen a vielbein such that $\det e^{\underline n}_m$ is real. Otherwise an extra term proportional to the phase appears in the supercharges.}
\bea 
Q^{-+}  &=&  {i\over \sqrt{2}} \G^{ m} \left(\pa_{ m} -i A_{ m}  + \half \o_{ m  n \bar p} \G^{ n} \G^{\bar p} 
+ {1\over 4} \pa_{ m} \ln{\sqrt{ G} } \right) ,\nonu
Q^{+-}  &=&  -{i\over \sqrt{2}} \G^{\bar m} \left(\pa_{\bar m} -i A_{\bar m}  + \half \o_{\bar m \bar n p} \G^{\bar n} \G^p 
+ {1\over 4} \pa_{\bar m} \ln{\sqrt{ G} } \right) .
\label{Qexpl}
\eea
Explicit expressions for the remaining charges $Q^{++}$ and $Q^{--}$ can be found in \cite{Smilga:2020nte}. 

As we remarked in Section \ref{Secindex}, the Hermitean operator $\calq = Q^{-+}- Q^{+-}$ is a singlet under the diagonal $su(2)_{\rm diag}$. 
This operator is in fact realized as a Dirac operator with respect to a torsionful connection  in the presence of a gauge field \cite{Raeymaekers:2024ics}:
\be
\calq   =  {1 \over \sqrt{2}} \slashed{D}^{\rm tors}_{A} = {i \over \sqrt{2}}  \G^A \left(  \nabla_A    - {1 \over 24} C_{ABC} \G^B \G^C  - i   A_A \right).
\ee

As we saw in (\ref{GitoQ}), the superconformal generators\footnote{The relation between our generators and the ones in the 4-vector basis of \cite{Mirfendereski:2022omg} is as follows: \bea 
	G_{\pm \half}^{\a \tilde \a} &=& {i \over 2 \sqrt{2}}\left(  Q^\m \mp i   S^\m\right) (\s_\m)^{\a \tilde \a},\label{suchargeconv}
	\eea
} are related to the  $\caln = 4$ supercharges by  similarity transformations involving the special conformal generator $K$.
These can also be viewed as the result of  shifting the background gauge field, using (\ref{Qexpl}). For example, the operators  $G_{- 1/2}^{-+}$ and $(G_{- 1/2}^{-+})^\dagger$ are related to $\calq$ and $\calq^\dagger$ by shifting the gauge field
\be 
A \to \tilde A := A - i (\pa - \bar \pa ) K = A + 2 \o_3^\flat .\label{Atdef}
\ee
It follows that the Hermitean operator $ \calg := G_{-1/2}^{-+} -  G_{1/2}^{+-}$  
is realized as a Dirac operator with respect to the shifted gauge field $\tilde A$:
\be\label{eq:superch-as-Dirac}
\calg = {1 \over 2}  \slashed{D}^{\rm tors}_{\widetilde{A}}.
\ee

Now let us discuss the R-symmetry generators. The $\widetilde{su(2)}$ generators are given by
\be
\tilde J^i  =  {i \over 8} J^i_{AB} \G^A \G^B\label{Jti}
\ee
which, in a complex basis  (\ref{adaptcoords}) reduce to:
\be
\tilde J_3 = { 1\over 8} \G^{\underline{m}} \G^{\underline{\bar m}} - {D \over 8}, \qquad
\tilde J_+ = - {1 \over 4} \sum_{i=1}^{D/4} \G^{\underline{2i-1}} \G^{\underline{2 i}} , \qquad
\tilde J_- =  {1 \over 4} \sum_{i=1}^{D/4} \G^{\underline{\overline{2i-1}}} \G^{\underline{\overline{2 i}}}.
\ee
One shows\footnote{	In what follows we will use  the explicit representation for the Dirac matrices of  \cite{VanProeyen:1999ni}, namely 
	\be 
	\G^{\underline m} = 2  \s^3\otimes \ldots \otimes \s^3 \otimes \s^+ \otimes 1 \ldots \otimes 1, \qquad \G^{\underline{\bar  m}} = 2  \s^3\otimes \ldots \otimes  \s^3 \otimes \s^- \otimes 1 \ldots \otimes 1,\label{Gsexpl}
	\ee
	where the $\s^\pm $ entry is in the $m$-th position. The generator $\tilde J_3$ is realized as
	\be
	\tilde J_3 = {1\over 4} \left(   \s_3 \otimes 1 \otimes \ldots \otimes 1 +\ldots+    1 \otimes \ldots \otimes 1  \otimes  \s_3 \right).\label{tildeJ3expl}
	\ee}
that  the fermion parity $(-1)^{2 \tilde J_3} $ coincides with the chirality operator $\G^{\underline{D+1}}$:
\be 
(-1)^{2 \tilde J_3} = ( i)^{D \over 2} \G^{\underline 1} \ldots \G^{\underline D} \equiv   \G^{\underline{D+1}}.\label{Fpar}
\ee

The $su(2)$ generators were derived in \cite{Mirfendereski:2022omg} and  generically take the form
\bea 
J^i &=& i ( 1- \g)^{-1} \left[\o^{iA} \left( \pa_A  - i A_A+ {1 \over 4}  \o_{ABC}   \G^B \G^C\right)+{1\over 2}\nabla_A \o^{iA}\right. \nonu
& 	&\left. +{1\over 4}\left( \nabla_{[A}\o^i_{B]}-k_{I[A} V^{i I}_{B]}\right) \G^A \G^B  \right] - \tilde J^i 
\label{Ji}
\eea
This cumbersome expression  is not obviously related to standard geometric operations on spinors, due to the fact that the vectors $\o_i$ are generically neither   Killing nor generators of an $su(2)$ action on target space. However, the models we will consider satisfy some additional properties which allow to simplify $J_i$  significantly by subtracting a combination of the gauge generators (which anyway act trivially on the physical Hilbert space). 
If the closed one-forms $V_i^I$ are in fact exact, we  can introduce functions $\tilde h_i^I$ as
\be 
V_i^I =d \tilde h_i^I.\label{simplJ1}
\ee
We can then construct vector fields $\r_i$ as
\be 
\r_i := (1- \g)^{-1}( \o_i + \tilde h^I_i k_I) .
\ee
These can be shown to be    Killing vectors which preserve the Bismut
torsion and background gauge field and satisfy
\begin{equation}
	{\cal L}_{\r_i}G={\cal L}_{\r_i}C={\cal L}_{\r_i}F=0, \qquad  {{\cal L}_{\r_i}\calj^j = \e_{ijk} \calj^k}.
\end{equation}
Furthermore, one finds that if the following properties hold:
\be 
\call_{k_I} \tilde h^I_i=0, \qquad  \call_{\x_{\perp}} \tilde h^I_i= (1-\g) h^I_i, \label{simplJ2}
\ee
the $\r_i$ commute with $k_I$ and form a closed $su(2)$ algebra:
\be 
[\r_i, k_I]=0, \qquad [\r_i, \r_j] = \e_{ijk} \r_k.
\ee
If the conditions (\ref{simplJ1}, \ref{simplJ2}) are satisfied, we can define new $su(2)$ generators $J_i'$ by subtracting a combination of the gauge generators as follows:
\be 
J_i'= J_i -  (1- \g)^{-1}\tilde h^I_i M_I.
\ee
These operators have a simple geometric action on spinors:
\be 
J_i' = i L_{\r_i} + i_{\r_i} A + \m (\r_i)   - \tilde J_i = i L_{\r_i}^{(A)} - \tilde J_i,\label{Jip}
\ee
where $ \m (\r_i)$ is a moment map for the $\r_i$-action given by
\be 
\m (\r_i)=\tilde h^I_i \m (k_I).
\ee
This relation fixes the additive constant in $\m (\r_i )$ so that the $J_i'$  obey the $su(2)$ commutation relations.  

Similarly, if the target space possesses further triholomorphic Killing vectors $s_a$ which commute with $k_I$ and $ \r_i$, the corresponding symmetries are realized on the Hilbert space as   
\be 
S_a = i L_{s_a}^{(A)}
\ee
Such operators can be used to define further refinements to the index as in (\ref{Itildedefgen}).

\section{Superconformal index and localization}\label{SecindexII}
In this Section we study the superconformal index defined in Section \ref{SecD21a} in the  gauged nonlinear sigma models introduced in the previous Section. Firstly, we will connect the index to a certain integral of a standard refined  index for the  Dirac operator on the wHKT target space. Then we will   proceed by applying supersymmetric localization to the path integral expression for the index, resulting in the fixed-point formula (\ref{Ifixedformula1},\ref{Ifixedformula2},\ref{Ifixedformula3}). This is one of the main results of the   paper, which will be applied to, and explicitly checked in, various  examples in the subsequent Sections.

\subsection{Expression in terms of a Dirac index}
We can rewrite   the expression (\ref{Itildedefgen}) for the superconformal index, possibly with further refinements, as
\be 
\tilde I [q, \{ z_a \}] = \tr_{\calh_{\rm phys}} (-1)^{2 \tilde J_3} e^{ - 2 \b \calg^2 } q^{- 2 (J_3' + \tilde J_3)} \prod_a z_a^{S_a} 
,\label{Itilderefresh}
\ee
where we assumed, as we shall do in the remainder of the paper, that the conditions (\ref{simplJ1},\ref{simplJ2}) are obeyed so that we can replace $J_3$ with $J_3'$.
Taking the fugacities to be pure phases and using the expressions for the generators derived in the previous Section the index can  be rewritten as an integral of a refined Dirac index as follows
\bea 
\tilde I [e^{ i \theta}, \{ e^{i \n^a} \}] &=& \int {\prod da_0^I \over {\rm vol}_{U(1)^N}} \tr \G^{\underline {D+1}} e^{ {\b \over 2} (\slashed{D}^{\rm tors}_{\widetilde{A}} )^2}  e^{  - a_0^I  L_{k_I}^{\tilde A}} e^{  2  \theta  L_{\r_3}^{\tilde A} - \n^a L_{s_a}^{\tilde A} }
\label{indDir}\\
&:=& \int {\prod da_0^I \over  {\rm vol}_{U(1)^N}} {\rm Ind}_{U(1)^N_{k_I} \times U(1)_{\r_ 3 }\times \prod_a U(1)_{s_a}} (\slashed{D}^{\rm tors}_{\widetilde{A}} ,\calm; a_0^I, \theta, \{ \n^a \})\label{indDir2}
\eea
In writing (\ref{indDir}) we have  used that we can  replace $A$ by $\tilde A$ in the Lie derivatives. This is because $\tilde A$ differs from $A$ by a global one-form, $\tilde A - A = 2 \o_3^\flat $, which  is preserved by $k_I, \r_3$ and $s_a$ 
\be 
\call_{k_I} \o_3^{\flat} = \call_{\r_3} \o_3^{\flat}=\call_{s_a} \o_3^{\flat} =0.\label{Lom30}
\ee 
The integrals over the  constant  modes $a_0^I$ of the gauge fields implement a projection on gauge-invariant states in $\calh_{\rm phys}$ by averaging over the gauge group. One way to derive (\ref{indDir}) is to start from the expression for the index as a path-integral in periodic time. The gauge-invariance $\d a^I = \dot \l^I$ can be used to set to zero all but the constant modes  $a^I_0$ of the gauge fields, since the latter cannot be eliminated by a periodic gauge parameter $\l^I$. Reconverting to the Hilbert space expression for this partially gauge-fixed path integral yields 
(\ref{indDir}). 

Though the above formula gives a neat expression for the superconformal index in terms of a well-studied mathematical object,  its evaluation is highly subtle in many models of interest. The Dirac index in the integrand localizes on the fixed points of the Killing vectors $k_I, \r_3$. However, we are interested in the situation where the isometries generated by $k_I$ act without fixed points, meaning that the integrand vanishes for nonzero $a^I$, while for  $a^I=0$ it does not vanish as $\r_3$ typically does have fixed points. This necessitates a subtle distributional treatment of the integrand in (\ref{indDir2}) and,  
while it  would be interesting to connect the expression (\ref{indDir2}) to available techniques in the math literature, we choose here a different approach by directly localizing the path integral expression for (\ref{Itilderefresh}). This subtlety is of course absent in $D(2,1; \a)$ models which do not require gauging, where the superconformal index is  directly given by the appropriate Dirac index. 

\subsection{Fixed-point formula for the superconformal index}

We now discuss an alternative approach to computing the index by using supersymmetric localization in its path integral representation. We write the index (\ref{Itilderefresh}) as
\be 
\tilde I[e^{i \theta}, \{ e^{ i \n^a }\}] = \tr_{\calh_{phys}} (-1)^{ 2 \tilde J_3} e^{ - \b  H (\theta, \{ \n^a\}) }
\ee
where $H(\theta, \{ \n^a\})$ is a deformed Hamiltonian depending on the chemical potentials:
\be
H(\theta, \{ \n_a \}) = \calh_{-+} + {2 i \theta \over \b} ( J_3' + \tilde J_3) -{ i \n^a \over \b} S_a.
\ee
To write a path-integral expression for the index, we need the Legendre transform $L(\theta , \{ \n_a \})$ of the classical  Hamiltonian $H(\theta , \{ \n_a \})$. 
From the results in the previous section the latter can be written as
\be  H(\theta,  \{ \n_a \}) = \left.\calh_{-+}\right|_{a^I \to 0} - a^I Q^{(A)}( k_I) + {2 i \theta \over \b} Q^{(A)}(\r_3) -{i \n^a \over \b} Q^{(A)} (s_a) \label{Htheta1}
\ee
where $Q^{(A)}(v)$ denotes the classical 
Noether charge for the symmetry generated by a 
Killing vector  $v$ on the target space, i.e. the classical version of the operator $i L_v^A$ introduced in (\ref{spinLiedef}):
\be
Q^{(A)} (v)  =- v^A (\tilde p_A - A_A - {i \over 2} \o_{ABC} \chi^B \chi^C) + \m (v) +  {i \over 2}  \nabla_A v_B  \chi^A \chi^B.
\ee 
It follows from  the algebra and the remarks below that
\bea 
\left.  \calh_{-+}\right|_{a^I \to 0} &=& i \{ G_{-\half}^{-+}, ( G_{-\half}^{-+})^* \}_{PB} - \l^I  Q^{(A)} (k_I)  \\
&=& \left.H\right|_{a^I \to 0, A \to \tilde A} -  \l^I Q^{(A)} (k_I)
\eea
for some $\l^I$, reflecting that the $D(2,1; \a )$ algebra is obeyed weakly in gauged models. Substituting in (\ref{Htheta1}) we obtain
\be 
H(\theta,  \{ \n^a \}) =  \left.H\right|_{a^I \to 0, A \to \tilde A} - (a^I + \l^I) Q^{(\tilde A)}( k_I) + {2 i \theta \over \b} Q^{(\tilde A)}(\r_3)
-{i \n^a \over \b} Q^{(\tilde A)} (s_a).\label{Htheta}
\ee
In what follows we will absorb the $\l^I$ in a shift of $a^I $. 
We once again used that we can replace $A$ by $\tilde A$ in the Noether charges (see (\ref{Lom30})). 

From the form of $H(\theta,  \{ \n^a \})$  in (\ref{Htheta}) it is clear that the corresponding Lagrangian $L(\theta,  \{ \n^a \}) $  is related to the original one by replacing $A$ with $\tilde A$ and by treating the additional Killing directions $\r_3$ and $s_a$ as further background gauge directions albeit with constant gauge potentials $a^{\r_3} = -2 i \theta/\b, a^{s_a} =  i \n^a / \b$. Furthermore,  in the path-integral formula for the index we need the Euclidean action upon Wick rotating to   imaginary time,
\be 
t = - i \t.
\ee
We will also rotate the integration contour of the $a^I$, setting\footnote{The corresponding $\z$-regulated phase from the Jacobian in the path integral measure is one.}  
\be 
a^I = i a^I_ E.\label{atoaE}
\ee
One  then finds for the  Euclidean Lagrangian $L_E (\theta,  \{ \n^a \})$  
\bea 
L_E (\theta,  \{ \n^a \}) &=&  L_E^{(1)} (\theta ,  \{ \n_a \})+ L_E^{(2)} (\theta,  \{ \n_a \})\\
L_E^{(1)} (\theta,  \{ \n^a \})  &=&  - i \tilde A_A \dot x^A - i a^I_E \tilde \m (k_I)  +	{2 i \theta \over \b} \tilde \m ( {\r_ 3 })- {i \n_a \over \b} \tilde \m (s_a)+ {i \over 2} \tilde F_{AB} \chi^A \chi^B  \label{L1eucl}\\
L_E^{(2)} (\theta,  \{ \n^a \})&=&   {1 \over 2} G_{AB} \tilde D_\t x^A \tilde D_\t x^B - {1 \over 2}  G_{AB}\chi^A \check{\tilde  D}_\t \chi^B +  {1 \over 12} \pa_{[A} C_{BCD]}  \chi^A  \chi^B  \chi^C  \chi^D \label{L2eucl}\\
\tilde D_\t x^A &:=& \dot x^A - a_E^I k_I^A+ {2  \theta\over \b } \r_3^A  - {\n_a \over \b} s_a^A\\
\check{\tilde  D}_\t \chi^A &:=& \check \nabla_\t \chi^A + \left( a_E^I \check  \nabla^A k_{IB}  -  {2  \theta  \over \b}
\check \nabla^A \r_3^B + {\n^a \over \b} \check \nabla^A s_a^B \right) \chi^B  
\eea
where now $ \dot\ = {d \over d \t}$ and where, from (\ref{Lom30}), the moment maps $ \tilde \m (k_I),  \tilde \m (\r_3), \tilde \m (s_a)$ with respect to $\tilde A$ can be taken to be
\be 
\tilde \m (k_I) =   \m (k_I) - 2 i_{k_I}\o_3^{\flat}, \qquad  \tilde \m (\r_3) =   \m (\r_3) - 2 i_{\r_3}\o_3^{\flat}, \qquad   \tilde \m (s_a) =   \m (s_a) - 2 i_{s_a}\o_3^{\flat}.
\ee
We should note at this point that both $\calg-$supersymmetry and gauge invariance are preserved if we add  constants $\tilde \theta_I$ to the gauge moment maps  and replace the above with
\be 
\tilde \m (k_I) =   \m (k_I) - 2 i_{k_I}\o_3^{\flat} + \tilde \theta_I.\label{FItilde}
\ee
Such a  continuous deformation  should not change the index, at least in the absence of  wall-crossing phenomena, and turning on $\tilde \theta_I$ can help satisfy some conditions which we need for the localization scheme that we will propose below to work. 

We then have the path-integral representation of the index
\be 
\tilde I [e^{i \theta}, \{ e^{ i \n^a }\}] =  \int {[Dx^A D \chi^A D a_E^I]_\b \over {\rm Vol}_{\rm gauge}} e^{- \int_0^\b L_E (\theta ,  \{ \n_a \}) }.\label{indexPI}
\ee
Here, 
the subscript $_\b$ means that we integrate over periodic fields with period $\b$; for the fermions this is a consequence of  having
$(-1)^{2 \tilde J_3}$ in the index, which acts as a worldline fermion number operator. 


The action is invariant under superconformal transformations generated by $\calg = G^{-+}_{-1/2} - G^{+-}_{1/2} $ which act as
\bea 
\d_\calg x^A &=&  - i \chi^A,\\
\d_\calg \chi^A &=&  \dot x^A - a_E^I k_I^A+ {2  \theta\over \b } \r_3^A  - {\n_a \over \b} s_a^A\label{fermvar},\\
\d_\calg a^I_E &=&0.
\eea
As could be expected, these transformations take the form of a standard Poincar\'e supersymmetry in the auxiliary sigma model with shifted background gauge field. In particular, the worldline gauge fields $a^I_E$ are invariant.    This requires some clarification, since the original  worldline gauge fields were not invariant under the conformal supercharge $\calg$ \cite{Mirfendereski:2022omg}. We should keep in mind however that we redefined the gauge fields $a^I$ by a shift transformation below (\ref{Htheta}), and it is this redefined field which is invariant. To see this in more detail, we note that the general transformation rule for Lagrange multipliers in the extended first-order Lagrangian\footnote{For a general extended Lagrangian in first-order form
\be
L = p_i \dot q^i - H_0 - a^I Q_I,
\ee	
a variation generated by $\calg$ takes the form
\be 
\d_\calg L 	= {d \over d t} (p_i \d_\calg q^i - \calg ) + \left [\partial_t\mathcal G+\{\mathcal G,H_0\}_{PB} +a^I \{\mathcal G,Q_J\}- Q_I \delta a^I\right].
\ee
For it to be a symmetry, the transformation of the Lagrange multipliers needs to satisfy
\begin{equation}
Q_I \delta a^I=\partial_t\mathcal G+\{\mathcal G,H_0\}_{PB}+a^I\{\mathcal G,Q_I\}_{PB}.
\label{eq:rule}
\end{equation}}
implies that
 \begin{equation}
Q^{(\tilde A)}( k_I) 	\delta_\calg (a^I + \l^I) =\partial_t\calg+\{\calg,\left.H\right|_{a^I \to 0, A \to \tilde A}\}_{PB}+(a^I + \l^I) \{\calg,  Q^{(\tilde A)}( k_I)\}_{PB} . \label{lagvar2}
\end{equation}
Using
  \begin{equation}
	\partial_t\calg=0,\quad\{\calg,\left.H\right|_{a^I \to 0, A \to \tilde A}\}_{PB}=\frac{1}{2}\{\calg,\{\calg,\calg\}_{PB}\}_{PB}=0,\quad \{\calg, Q^{(\tilde A)}( k_I) \}_{PB}=0,
\end{equation}
all three terms on the RHS of (\ref{lagvar2}) vanish and the combination $a^I + \l^I$ is indeed invariant.

To simplify the path integral, we follow the usual procedure of adding a $\calg$-exact part multiplied by a large parameter. It turns out
that the first order part is almost susy-exact\footnote{One can show that the second-order part in (\ref{L2eucl}) is in fact also $\calg$-exact.}, since
\be 
\d_\calg (- \tilde A_A \chi^A )  =-  \tilde A_A \left(\dot x^A - a_E^I k_I^A+ {2  \theta\over \b } \r_3^A  - {\n_a \over \b} s_a^A \right) 
+ {i \over 2} \tilde F_{AB} \chi^A \chi^B.
\ee
We can therefore replace $ L_E^{(1)}$ in the path integral by
\bea 
L_{E,\L}^{(1)} (\theta ,  \{ \n_a \})  &=& -i \L\left[  \tilde A_A\left(\dot x^A - a_E^I k_I^A+ {2  \theta\over \b } \r_3^A  - {\n_a \over \b} s_a^A \right)  + {i \over 2} \tilde F_{AB} \chi^A \chi^B   \right]\\
&& -i a_E^I  \left(\tilde \m (k_I) + \tilde A_A k_I^A \right)
+	{2 i \theta \over \b} \left( \tilde \m ( {\r_ 3 })+  \tilde A_A \r_3^A \right)
- {i \n^a\over \b} \left( \tilde \mu (s_a) + \tilde A_A s_a^A\right).\nonu
\eea
For $\L =1$ we recover the original Lagrangian, $L_{E,1}^{(1)} = L_E^{(1)}$, and since  the result cannot depend on   $\L$  we will simplify the path integral by taking  the $\L \to \infty$ limit.

By construction, the path integral localizes on periodic configurations for which the fermionic variation vanishes, namely
\be 
x^A (\t) = x^A_0, \qquad \r_3 (x_0) = s_a (x_0 ) =0, \qquad a_I (\t) =0.\label{susylocus}
\ee
That is, the integral localizes on the fixed locus of the actions generated by $\r_3$ and $s_a$  (we have used that, as per our assumptions, the $k_I$ act without fixed points).  In order to proceed, we will make some further assumptions which will guarantee that the path integral receives contributions from isolated points; if these are not satisfied we need to generalize the current setup. A first assumption concerns the fixed locus of the  $\r_3, s_a$  action. We know that it is at least $N$-dimensional, with $k_I$ providing tangential directions. We will assume  that {\em the  fixed locus is precisely $2N$-dimensional}. In other words if the fixed locus of $\r_3$ is less than $2N$-dimensional, we assume that there exist enough further symmetries  $s_a$ to enhance the dimension of the joint fixed locus to $2N$\footnote{If we assume that the $\r_3$ and $s_a$ symmetries are gaugeable, see (\ref{Killconds}), we automatically have $\call_{\r_3} \tilde \m (k_I) = \call_{s_a} \tilde \m (k_I) =0$, so if they are  independent the $\tilde \m (k_I)$
	can play the role of additional $N$ tangential coordinates.}. Near the fixed locus we can then choose coordinates $ y^\a, z_I, u^I$ where $y^\a$ are such that $\r_3, s_a$ fixed locus is at $y^\a =0$,  the $u^I$ are adapted coordinates to $k_I = \pa_{u_I}$, and $z^I$ parametrize the remaining $N$ tangential directions. It follows from (\ref{Killconds}) that the field strength $\tilde F$ takes the local form
\be 
\tilde F = \half\tilde  F_{\a\b} dy^\a \wedge dy^\b - d  \tilde \m (k_I) (y, z) \wedge d u^I.
\ee
So that the gauge potential can be locally chosen as
\be 
\tilde A =  \tilde A _\a dy^\a  -   \tilde \m (k_I) (y, z) d u^I,
\ee
in particular we can identify $ \tilde \m (k_I)= - i_{k_I} \tilde A$.   Similarly, we label the fermions with respect to this coordinate system as  $\chi^\a, \chi^{z_I}, \chi^{u^I}$. 

The next step is to expand the fields around the susy locus (\ref{susylocus}); it will simplify matters if we   treat the constant modes of the longitudinal  directions on a separate footing as follows:
\begin{align}
	y^\a (\t ) &= 0 + {1 \over \sqrt{\L}} \d y^\a (\t ), & \chi^\a (\t) &=  0 + {1 \over \sqrt{\L}} \d \chi^\a (\t ) , &&\nonu
	z_I  (\t ) &= z_{I0} + {1 \over \sqrt{\L}} \d \tilde z_I (\t ), & \chi^{z_I} (\t) &=  0 +\d\chi^{z_I}_0 +  {1 \over \sqrt{\L}} \d \tilde \chi^{z_I} (\t)   , &&\nonu
	u^I  (\t ) &= u^I_0 + {1 \over \sqrt{\L}} \d \tilde u^I (\t ), & \chi^{u^I} (\t) &=  0 +{1 \over \L}\d \chi^{u^I}_0 +  {1 \over \sqrt{\L}} \d \tilde \chi^{u^I} (\t)   , & a_E^I (\t) &= 0  +{1 \over \L} \d a^I_{E0} +  {1 \over \sqrt{\L}} \d \tilde a^I (\t) \label{flucts}
\end{align} 
where a tilde on a field means that it does not contain a constant mode. We note that the constant modes $z_{I0}$ and $u^I_0$ are not fixed by susy and should therefore be treated nonperturbatively.   The latter does not appear in the action and cancels with the constant part of the gauge volume in the denominator in (\ref{indexPI}). Expanding the action and taking $\L\to \infty$ we obtain
\bea 
L_{E, \infty} (\theta,  \{ \n^a \})  &=& \left[ - i \d a^I_{E0}  \tilde \m (k_I) (z_0) + i \pa_{z_I} \tilde \m (k_J)  (z_0) \d\chi^{z_I}_0
\d \chi^{u^J}_0\right. \label{LEexp1}\\
&& - {i \over 2} \d X^T \cdot \tilde F  (z_0) \cdot \calo_{\theta, \{ \n^a \}} (z_0) \cdot \d X  - {i \over 2} \d \Psi^T \cdot \tilde F  (z_0) \cdot \d \Psi \label{LEexp2}\\
&& \left. +	{2 i \theta \over \b}   \tilde \m ( {\r_ 3 })  (z_0)
- {i \n_a\over \b} \tilde \mu (s_a) (z_0) \right]_{| y^\a=0},\label{LEexp3}
\eea
where we have defined
\begin{align}
	\d X &= ( \d y^\a , \d \tilde z_I , \d \tilde a^I_E )^T , &  \d \Psi &= ( \d \chi^\a,  \d \tilde \chi^{z_I}, \d \tilde \chi^{u^I} )^T\nonu
	\tilde F (z_0)   &= \left( \begin{array}{ccc}\tilde F_{\a \b } (z_0)& 0 & \pa_{y^\a  }\tilde \m (k_I ) (z_0)\nonu
		0 & 0& \pa_{z_J} \tilde \m (k_I)(z_0) \\ - \pa_{x^\a  }\tilde \m (k_I ) (z_0) & -  \pa_{z_J} \tilde \m (k_I)(z_0) & 0  \end{array} \right), 
	&  \calo_{\theta ,  \{ \n_a \}} & =  \left( \begin{array}{ccc} \pa_\t \d_\a^\b + (M_{\theta ,  \{ \n_a \}})_\a^\b &0&0\\0 &\d^I_J &0 \\
		0&0&-\d_I^J
	\end{array} \right),
\end{align}
where $M_{\theta ,  \{ \n_a \}}$  is an antisymmetric matrix capturing the action on tangent space of the combination $  {2 \theta}\r_3 /\b- \n_a s_a /\b$  at the fixed locus:
\be 
(M_{\theta ,  \{ \n_a \}})_\a^\b = \left(  {2 \theta \over \b}\pa_\a \r_3^\b - {\n_a \over \b }\pa_ \a s_a^\b\right)_{|y^\a=0} .
\ee
In writing (\ref{LEexp1}) we have performed a shift $\d \tilde a^I_E  \to \d \tilde a^I_E  + \d \dot{ \tilde u}^I $ so that $\d  { \tilde u}^I$ drops out of the action; its integral cancels with the nonconstant part of the gauge volume in (\ref{indexPI}). We also used that the expansion (\ref{flucts}) of the second order Lagrangian $L_E^{(2)}$ vanishes in the $\L \to \infty $ limit.

Before continuing we wish to spell out the assumptions under which we will be able to derive a simple fixed-point formula for the index: 
\begin{enumerate} 
	\item \label{cond1} We will  assume that  the equations $\tilde \m (k_I ) (z_0) = 0$ have an isolated set of solutions $ \{z_* \}$.
	This assumption could be relaxed, leading to a more involved expression for the index as an integral, but we will not do so in this work. 
	\item \label{cond2} In order to avoid a vanishing integral over   $ \d\chi^{z_I}_0, 
	\d \chi^{u^I}_0$  due to zero modes (see (\ref{LEexp1})), we  will assume
	\be 
	\det \pa_{z_I} \tilde \m (k_J)  (z_*) \neq0.
	\ee
	\item \label{cond3} In order to avoid a vanishing integral over $\Psi$ due to zero modes  (see (\ref{LEexp2}))  we  will assume
	\be 
	\det \tilde F  (z_*) \neq 0.
	\ee
\end{enumerate} 
If the last two conditions are not satisfied, we  need to use a different localization scheme. We should note that the freedom to turn on the continuous parameters in (\ref{FItilde}) can help in meeting the above conditions, as we shall illustrate in an explicit example in Section \ref{Secsimpleex}. 

Let us now evaluate the   path integral under these assumptions, starting with the finite-dimensional integral over the constant modes  $ \d a^I_{E0} ,  \d\chi^{z_I}_0, 
\d \chi^{u^I}_0$, yielding 
\be 
\prod_I \d (\tilde \m (k_I ) (z_0)) \det i \pa_{z_J} \tilde \m (k_K )(z_0) = i^N \sum_{ z_* }  \d( z_0-z^* ) {\rm sgn} 
\det  \pa_{z_J} \tilde \m (k_K )(z_*).\label{0modeint}
\ee
Next we move to the Gaussian integration over the fluctuations in  (\ref{LEexp2}).
We observe the   cancellations between bosonic and fermionic determinants characteristic of index computations, leading to 
\be 
( \det \calo_{\theta, \{ \n^a \}} (z_*))^{-\half} = (-i)^N \det \left( \pa_\t \d_\a^\b + (M_{\theta ,  \{ \n_a \}})_\a^\b  \right)^{-\half}.
\ee
The operator $M_{\theta, \{ \n^a \}} $ can be brought to canonical block-diagonal form, leading to products of 2$\times$2 determinants of the form
\be 
\det \left(\begin{array}{cc} \pa_\t &- {\h \over \b} n\\ {\h \over \b} n & \pa_\t \end{array} \right)^{-\half} 
= \left( e^{i \h n\over 2} -  e^{-{i \h n\over 2}}\right)^{-1}.
\ee 
Putting everything together we obtain our fixed-point  formula for the superconformal index:
\be 
\boxed{  \tilde I [q, \{z_a \} ] =   \sum_{x_*} s(x_*) { q^{-2 \tilde \m (\r_3 )( x_* )} \prod_a  z_a^{ \tilde \m (s_a ) (x_*)} \over  \prod_{\{ n_{\r_3}^*\}}   \left( q^{n_{\r_3}^*}-  q^{-n_{\r_3} ^*}\right)\prod_{\{ n_{s_a}^*\}}   \left( (z_a)^{-{n_{s_a}^* \over 2}}-  (z_a)^{{n_{s_a }^*\over 2 }}\right)}}\label{Ifixedformula1}
\ee
where the fixed points $x_*$ are solutions to the equations
\be 
\boxed{\r_3 (x_*) = s_a(x_*)=   \tilde \m (k_I) (x_* ) = 0}, \label{Ifixedformula2}
\ee
Recalling (\ref{potgauged}) these equations pick out fixed points located on the classical moduli space of the model.
The factor $s(x_*)$ is the sign   from   (\ref{0modeint}),
\be 
\boxed{  s(x_*) := {\rm sgn} \left( \det \left({\pa \tilde \m (k_J) \over\pa z_I}\right)(x_*)\right)}\label{Ifixedformula3}
\ee
Finally, the integers   $n_{\r_3}^*$ and  $n_{s_a}^*$ in (\ref{Ifixedformula1}) are the charges (or \quotes{exponents}) of the action of $\r_3$ and $s_a$ on the tangent space at the fixed locus. The number of factors in the denominator of (\ref{Ifixedformula1}) equals $ D/2 - N$. We note that the exponents $- \tilde \m (\r_3 )( x_* )$ and $\tilde \m (s_a )( x_* )$ appearing   in the numerator of (\ref{Ifixedformula1})  can be interpreted as the values of the Noether charges $J_3' $ and
$S_a$ of the contributing  solution $x_*$. 

Equations (\ref{Ifixedformula1},\ref{Ifixedformula2},\ref{Ifixedformula3}) form one of the main results of this work.  In the following sections we will extensively check these expressions and apply them to physically relevant models.

Before doing so we would like to remark that the same localization scheme can be used to compute the protected spin character $\O [q,\{z_a \}  ]$ in theories with $\caln=4$ (but not conformal) symmetry. Indeed, due to (\ref{Atdef}) the two differ formally only by a shift in the background gauge field. Therefore $  \O [q, \{z_a \} ]$ takes the  form of (\ref{Ifixedformula1},\ref{Ifixedformula2},\ref{Ifixedformula3}) with the
$\tilde A$ moment maps  $\tilde \m (k_I), \tilde \m (\r_3) $ replaced by the moment maps  $\m (k_I),  \m (\r_3) $ for $A$. As we will see below (see also \cite{DeMarco:2026jje}), this observation can be used to reproduce known formulae for the  protected spin character in quiver quantum mechanics, giving an extra check on our localization computation.

\section{Models with (3,4,1) origin}\label{Sec341}
Of special interest is the subclass of theories originating from {\bf (3,4,1)} sigma models, which as the notation indicates are formulated in terms of multiplets containing 3 bosons, 4 fermions and 1 auxiliary field.  Such theories arise for example in the Coulomb  branch description of quiver D-brane  mechanics \cite{Denef:2002ru} and the models we will study explicitly in the rest of this paper are of this type. Their reformulation   as gauged sigma models in the   {\bf (4,4,0)} language we have been using so far is sometimes called automorphic duality \cite{Delduc:2006yp}. We summarize  here how this equivalence works, referring  to \cite{Mirfendereski:2020rrk,Mirfendereski:2022omg} for more details. We will then specialize our fixed-point formulas  for the index to this class of models, allowing us to perform checks against  known index formulas for quiver D-brane mechanics.

\subsection{Structure of the models}
In sigma models arising from a {\bf (3,4,1)} description, the target space coordinates $x^A$ are grouped into quadruples $x^{ \m a}$, where $\m = 1, \ldots 4$ and $a = 1, \ldots, N$.  The coordinates $x^{i a}, i = 1,2,3$  come from the dynamical bosons in the $\textbf{(3,4,1)}$ language, and the $x^{4 a}$ originate from the auxiliary fields.
The target space possesses $N = D/4$ commuting Killing vectors generating shifts of the $x^{4 a}$,
\be 
k_a = \pa_{4a}, \qquad a = 1, \ldots , N.
\ee
The noncompact $U(1)^N$ action  generated by these Killing vectors is the symmetry that is gauged  in the nonlinear sigma model. 
The
target space gauge field $A_{\m a}$, metric $G_{\m a\, \n b}$, torsion tensor $C_{\m a\, \n b\, \r c}$ and complex structures $(\calj^i)^{\m a}{}_{\n b}$ are  independent of the $x^{4a}$-coordinates  and are of the form 
\begin{align}
	G_{\m a\, \n b}&=\delta_{\m\n}G_{ab} , &
	\partial_{ia}G_{bc}&=\partial_{i(a}G_{bc)} , \label{341conds2}\\
	C_{\m a\, \n b\, \r c}&=\partial_{\l a}G_{bc}\,\epsilon_{\l\m\n\r} , &
	(\calj^i)^{\m a}{}_{\n b}&= (j^i_+)_{\m\n}\delta^a_b\label{j+} ,
\end{align}
where  $j_+^i$ and $j_-^i$ are  the selfdual and anti-selfdual 't Hooft symbols, respectively, with components 
\be 
(j_\pm^i)_{\m\n} = \mp (\d_{\m i}\d_{\n 4} - \d_{\m 4}\d_{\n i} )- \e_{i\m\n{4}}.\label{jsdef}
\ee
Furthermore $\caln =4$ supersymmetry  requires that the background gauge field strength is (in our conventions) anti-selfdual and that the metric $G_{ab}$ is determined by an $x^{4a}$-independent potential function $\calh$:
\bea
F_{\m a\, \n b}&=&	-\frac{1}{2}\epsilon_{\m\n\r\s}F_{\r a\, \s b},\label{FSD}\\
G_{ab} &=&\half\pa_{ia}\pa_{ib}  \calh.\label{GitoH}
\eea
Using these relations one can  show that the requirements for $\caln = 4$ supersymmetry (\ref{Nis4conds1}-\ref{Nis4conds4}) are satisfied. 
Due to the $x^{4a}$-independence of the gauge potential the moment maps $\m (k_a )$ defined through (\ref{Killconds}) can  be taken to be
\be 
\m (k_a ) = - A_{4a}.\label{mu341}
\ee
The {\bf (3,4,1)} formulation of the model is then obtained by fixing the gauge symmetry to set $x^{4a}$ to constant values. The worldline gauge fields $a^I$ enter without derivatives in the action and can be identified with the auxiliary D-fields in the {\bf (3,4,1)} multiplets. 

In models of this kind where the supersymmetry is enhanced to  $D(2,1;\a)$ superconformal  symmetry  
there is a conformal Killing vector $\x$  of the form 
\be 
\x = (1-\g) x^{  \m a} \pa_{\m a},\label{xi341}
\ee
The derived objects $h^a,\tilde \g^a_{\ b}, \x_\perp, \o_i, V^i$ defined in   (\ref{defaux}) are given by
\begin{align}
	h^a &= (1-\g) x^{4 a}, & \x_\perp &= (1-\g) x^{ia} \pa_{i a}, &\tilde \g^a_{\ b} &= (1-\g) \d^a_b , \label{derquants1} \\
	\omega_i&=-(1-\g)( \epsilon^{ijk}x^{ja}\partial_{ka}+ x^{ia}\partial_{4a})\ , & V^{ia}&=(1-\g) dx^{ia}. &&
\end{align}

The conditions (\ref{D21aconds1}-\ref{D21aconds4})  for the action to be $D(2,1;\a)$-invariant reduce to
\begin{align}
	x^{jb}\partial_{jb}A_{4a}&=-A_{4a}, &
	x^{jb}\partial_{jb}A_{ia}&=x^{jb}\partial_{ia}A_{jb} ,  &&\label{exAcond}\\
	x^{ic} \pa_{ic} G_{ab} &= \frac{2\g -3 }{1-\g} G_{ab}, & G_{ab}x^{ib}&=-(1-\g)\partial_{ia}(G_{bc}x^{jb}x^{jc}), &
	\epsilon_{ijk}x^{ja}\partial_{ka}G_{bc}&=0 . \label{exmetrcond}
\end{align}
The last requirement, which originates from the condition on the torsion tensor in  (\ref{D21alphaconds}), imposes a rotational invariance condition on the metric. The latter can be brought in canonical form of a fibration over a $3D/4$-dimensional cone by choosing a coordinate system where
\be 
\x_\perp= -\half R \pa_R .
\ee
One shows that the metric can be  brought into the  form
\be
ds^2=   dR^2 + R^2 d \O_{\rm base}^2 +  R^{6 - 4 \g } M_{ab}(\Omega) dx^{4 a} dx^{4 b},\label{canmetr}
\ee
where $M_{ab}(\Omega)$ are components depending only on the angle-coordinates on the base of the cone.
In other words the metric on the quotient manifold by the $U(1)^N$ isometry group is a cone, with  generically  a singularity at $R=0$.
In this coordinate system the special conformal generator takes the form
\be 
K = {R^2 \over 2}.\label{Kcan}
\ee

One checks that the models in  this class satisfy the additional properties (\ref{simplJ1}, \ref{simplJ2}) 
with \be \tilde h^{ia} = (1-\g) x^{ia}.\ee These allow us to use the simplified $su(2)$ generators (\ref{Jip}), where the $su(2)$-generating Killing vectors $\r_i$ are the standard $\RR^3$ rotation generators
\be 
\r_i = -  \epsilon_{ijk}x^{ja}\partial_{ka}.
\ee
The shifted gauge field (\ref{Atdef}) is
\be 
\tilde A   =A + \pa_{1 a} K dx^{2 a}- \pa_{2 a} K dx^{1 a}+  \pa_{3 a} K dx^{4 a}
\ee
and therefore the moment maps $\tilde \m (k_a)$  and  $\tilde \m (\r_3)$ are
\be 
\tilde \m (k_a) = \m (k_a) - \pa_{3 a} K, \qquad \tilde \m (\r_3) = \m (\r_3) + \left( x^{1a} \pa_{x^{1a}} +  x^{2a} \pa_{x^{2a}} \right)K.\label{mus341}
\ee

\subsection{Index localization formula}
Let us now specialize  our fixed-point formula (\ref{Ifixedformula1},\ref{Ifixedformula2},\ref{Ifixedformula3}) to the   class of models with {\bf (3,4,1)} origin.
We saw that the path integral localizes to the 
locus where $\tilde \m (k_a )=0$, which  corresponds to   the classical moduli space of the model in the {\bf (3,4,1)} language, carved out by vanishing of the $D$-fields, as one would expect.  
Within this moduli space, the index localizes on the fixed points of the Killing vector $\r_3$ 
which simply generates simultaneous rotations around the $x^{3a}$-axes. The   fixed locus therefore corresponds to the classical supersymmetric solutions where each \quotes{particle} with coordinates  ${\bf x}^{a}$ lies on the $z$-axis:
\be 
\boxed{ \tilde \m (k_a) (z_*)_{| x^{1b}_* = x^{2b}_* =0 }=0 . }\label{Ifixedformula3411}
\ee
The localization formula (\ref{Ifixedformula1}) becomes 
\be 
\boxed{  \tilde I [q] =   \sum_{z_*} s(z_*) { q^{-2 \tilde \m (\r_3 )(z_*)_{| x^{1b}_* = x^{2b}_* =0 }} \over   ( q -  q^{-1})^N },} \label{Ifixedformula3412}
\ee
where the sign factor $s(z_*)$ is given by
\be 
\boxed{  s(z_*) = {\rm sgn} \det \left({\pa \tilde \m (k_a)   \over\pa x^{3b}}\right)_{| x^{1b}_* = x^{2b}_* =0 , x^{3b} = z_*^b}.}\label{Ifixedformula3413}
\ee

As a  consistency check on our derivation, we can compare this  with known results in the case  of quiver quantum mechanics \cite{Denef:2002ru} describing the low-energy dynamics of D-branes wrapped on Calabi-Yau cycles in Type II string theory. In the Coulomb branch, these models take the form of $\caln=4$ supersymmetric  quantum mechanics in a ${\bf (3,4,1)}$ description. Translated into the current ${\bf (4,4,0)}$ language \cite{Mirfendereski:2020rrk}, these become gauged wHKT sigma models of the type described above, where in particular the gauge moment map $\m (k_a)$ is identified with the electrostatic potential felt by the $a$-th D-brane center due to the other branes, i.e.
\be 
\m (k_a) = \theta_a + \sum_{b \neq a} {\k_{ab} \over 2 r_{ab} },\label{muquiver}
\ee
where $\theta_a$ are compactification-moduli dependent constants, $\k_{ab}$ are Dirac-Schwinger-Zwanziger inner products of the D-brane charges and $r_{ab} = ((x^i_a - x^i_b)(x^i_a - x^i_b))^{1/2}$ the inter-brane distances. Using the remark below
(\ref{Ifixedformula3}) we find that the refined  Witten index $I[q]$ localizes  on collinear solutions of $\m (k_a)=0$ with all centers lying on the $z$-axis and is given by (\ref{Ifixedformula3411},\ref{Ifixedformula3412},\ref{Ifixedformula3413}) with $\tilde \m (k_a)$ replaced by $\m (k_a )$ given in (\ref{muquiver}). The expression for the protected spin character $\O [q] = I[-q]$ is then easily seen to agree with the expression originally found by Manschot, Pioline and Sen  using other methods in \cite{Manschot:2010qz,Manschot:2011xc,Manschot:2012rx}.  See  \cite{Ohta:2015fpe}  for a  related derivation of the  Manschot-Pioline-Sen formula from Coulomb branch localization  in a different localization scheme.

A certain subclass of quiver quantum mechanical theories, the so-called scaling quivers, display an emergent $D(2,1;0)$ superconformal symmetry in a certain limit. The  superconformal index in this regime was computed
in \cite{DeMarco:2026jje} in the ${\bf (3,4,1)}$ formalism and agrees with (\ref{Ifixedformula3411},\ref{Ifixedformula3412},\ref{Ifixedformula3413}).

\subsection{Holomorphic BPS wavefunctions}\label{Secholsols}
One advantage of the reformulation of {\bf (3,4,1)} models as gauged sigma models with wHKT target space is that it is straightforward to write down a class of explicit holomorphic candidate BPS wavefunctions annihilated by the charges $G_{-1/2}^{-+}$ and $ G_{1/2}^{+-} $. These exist generically as solutions to the  relevant differential equations, independently of the details of the model. Of course, the normalizability of these candidate wavefunctions needs to be checked in the specific model under study.

If it is possible to write the background gauge field in the form
\be
A = i (\pa - \bar \pa ) \ln g, \label{Aitog}
\ee 
for some function $g$, the superconformal charges (\ref{GitoQ},\ref{Qexpl}) can be rewritten as
\bea
G_{-1/2}^{-+} &=& {i \over 2} e^K G^{-{1 \over 8}} g^{-1} \G^m \left(\pa_m + \half \o_{mn\bar p} \G^n \G^{\bar p} \right)g   G^{{1 \over 8}}e^{-K} ,\\
G_{1/2}^{+-} &=& - {i \over 2} e^{-K} G^{-{1 \over 8}} g \G^{\bar m} \left(\pa_{\bar m} + \half \o_{\bar m \bar n p} \G^{\bar n} \G^{ p} \right)g^{-1}   G^{{1 \over 8}}e^{K}.\label{Gs341}
\eea

It is then straightforward to see that, for a holomorphic function $f(z^m)$, a state of the form
\be 
| f(z^m) \rangle = f(z^m)  G^{-{1\over 8}} g e^{ - K} |\uparrow \uparrow \ldots \uparrow \rangle \label{holBPS}
\ee
satisfies the BPS equations $G_{-1/2}^{-+} | f(z^m) \rangle = (G_{-1/2}^{-+})^\dagger | f(z^m) \rangle=0$ and, for reasonable functions $g$, is expected to be  normalizable for large $R$ in the coordinate system (\ref{canmetr}) 
due to the $e^{-K} = e^{- R^2/2} $ damping factor.  We have used the fact that, in our explicit representation (\ref{Gsexpl}), the state $ | \uparrow \uparrow \ldots \uparrow \rangle$ is annihilated by all holomorphic Dirac matrices $\G^m$. 

As discussed in Section \ref{Secsigma}, we employ Dirac's quantization method which means that we should  impose  the wavefunctions to be  annihilated by the gauge charges $M_a$, see (\ref{Diracconstr}). From (\ref{MI}) these act simply as
\be 
M_a =   - i {\pa \over \pa x^{4a}}.
\ee
It's convenient to  split up the complex coordinates into pairs:
\be 
Z^a := x^{1a} + i x^{2a}, \qquad W^a := x^{3a} + i x^{4a}.
\ee
Gauge-invariance of states (\ref{holBPS}) then requires that the holomorphic function $f = f (Z^a)$ does not depend on the $W^a$.
Taking a polynomial basis of functions $f$ we obtain a set of $J_3$-eigenstates  labelled by $N$ integers: 
\be 
|m_1, \ldots , m_N \rangle = | Z_1^{m_1} \dots Z_N^{m_N} \rangle .
\ee
The $su(2)$ generator $J_3'$ acts as
\bea
J_3' &=& Z^a \pa_{Z^a} -  \bar Z^a \pa_{\bar Z^a} + {1 \over 4}\left( \G^{Z^a}  \G_{Z^a} -  \G^{\bar Z^a} \G_{\bar Z^a} \right)
+ i_{\r_3} A + \m (\r_3 ) - \tilde J_3 . \label{su2341}
\eea
Using this expression and (\ref{tildeJ3expl}) one finds that $|m_1, \ldots , m_N \rangle $ are highest weights under both $su(2)$ and   $\widetilde{su(2)}$ with eigenvalues
\be 
J_3 |m_1, \ldots , m_N \rangle = \left( {m_1 + \ldots + m_N } + {\G \over 2 } \right) |m_1, \ldots , m_N \rangle ,\qquad \tilde J_3 |m_1, \ldots , m_N \rangle =  {N \over 2}   |m_1, \ldots , m_N \rangle ,
\ee
where we defined
\be 
\G  := 2( i_{\r_3}  A +  \m (\r_3)  ).
\ee

\section{Explicit examples: generalized 2-center systems}\label{Secsimpleex}
In this Section we will study in detail explicit examples of gauged sigma models possessing $D(2,1;\a )$ symmetry. 
These are  simple enough that  the (extra-) short multiplet spectrum can be computed explicitly,  and the resulting expression for the index can be compared to  our localization formula, providing a further check on the latter. This analysis will also allow us to point out a subtlety  already observed in a previous work \cite{Raeymaekers:2024ics}.  In certain singular target spaces,  the index can become ambiguous and depend sensitively on the chosen boundary conditions. This happens in the case where the relevant superconformal generator allows for multiple self-adjoint extensions which  lead to different BPS  spectra  and  expressions for  the index.   In this case, the fixed-point formula needs to be evaluated on a suitably regularized  background and is found to agree  with a particular choice of self-adjoint extension.


\subsection{2-center quiver mechanics} 
The examples we will consider are inspired by the quiver quantum mechanics model describing  a bound state of two D-brane centers \cite{Denef:2002ru}. Translated into our current language, these are special cases of the type of systems discussed in Section \ref{Sec341} with a 4-dimensional wHKT target space. The metric and background gauge field are given by
\bea 
ds^2 &=& \left( \m + {1\over r^3} \right) dx^\m dx^\m, \qquad \m= 1, \ldots, 4\\ 
A &=& - \G\left( A_i^D dx^i + \left( \theta + {1 \over 2 r}\right) dx^4\right), \qquad
A^D_i = {\e_{ijk} n^j x^k\over 2 r (x\cdot n - r)}.\label{2centerA}
\eea
Here $r^2 = x^i x^i$, $i = 1,2,3$, is interpreted as the distance between the centers in $\RR^3$. We note that $A^D_i $ is the potential for a Dirac monopole in $\RR^3$ , where $n^i$ is an arbitrary constant unit 3-vector indicating the gauge-dependent direction of the Dirac string. The integer constant $\G$ denotes the Dirac-Schwinger-Zwanziger inner product of the charges of the two D-brane centers.
The corresponding field strength is anti-selfdual and can be written as
\be 
F_{\m\n} = {\G \over 2 r^3} x^i (j_-^i)_{\m\n},
\ee
with $j_-$ defined in (\ref{jsdef}). 

For $\G $ nonzero and under the condition $\theta \G<0$, it was established in \cite{Denef:2002ru} that the system has supersymmetric ground states forming  a spin-$(|\G|-1)/2$ multiplet under $su(2)$ and a singlet under $\widetilde{su(2)}$, which are to be interpreted as bound states of the two D-branes. As we will see below, in the  small $r$ limit, where the constant $\theta$ and $\mu $ terms are negligible, the system (\ref{2centerA}) possesses $D(2,1;0)$ superconformal invariance. This limit should not be seen as  a reliable approximation to the D-brane physics, since the sigma model metric (\ref{2centerA}) is only   valid for large $r$ and would receive further corrections which are not suppressed.
Nevertheless this limit of  (\ref{2centerA}) yields a useful simple toy model in which we can explicitly check our  general results. 
For $\G=0$, the system describes a marginally bound  2-center system which arises, for example, in the description of $D0-D4$ branes compactified  on a 6-torus, known to form a bound state at threshold  \cite{Sethi:2000ba}.  In this case,   the conformal  small-$r$ regime of (\ref{2centerA}) may be reliable, as the moduli space  metric was argued to not receive any corrections, at least in the uncompactified 10D setting.
In the supergravity description the $\G =0$ system corresponds to a 2-center extremal Reissner-Nordstr\"{o}m solution, where in the small $r$ limit the centers are brought close enough together to disappear in a joint AdS$_2$ throat. 


\subsection{Generalized 2-center systems}\label{sec:generalized2center}
We will generalize the small-$r$ conformal limit of (\ref{2centerA}) by introducing a continuous parameter $b$ which varies the power of $r$ in the conformal factor of the metric. That is, we will consider a family of 4D wHKT target spaces with metrics
\bea 
ds^2 &=& r^{2(b-1)} dx^\m dx^\m, \qquad r^2 = x^i x^i, \qquad  \m = 1, \ldots, 4, i = 1,2,3\label{2centerconfmetr}\\
A &=& - \G\left( A_i^D dx^i +  {1 \over 2 r} dx^4\right), \qquad
A^D_i = {\e_{ijk} n^j x^k\over 2 r (x\cdot n - r)}.\label{2centerconfA}
\eea
We will see that varying the parameter $b$ leads to  $D(2,1;\a )$ symmetric models with  varying  parameter $\a$. 
The small-$r$ limit of the  2-center systems  (\ref{2centerA})   corresponds to the value $b = -1/2$.

The Killing vector
\be 
k = {\pa \over \pa x^4}
\ee
generates translations of the $x^4$ coordinate and the resulting symmetry  of  the sigma model is gauged. From (\ref{mu341},\ref{2centerA}) we read off the corresponding moment map
\be 
\m (k) =  {\G \over 2 r}.
\ee
The Lagrangian for this  model simplifies to
\bea
L &=& A_\m D_t x^\m -{i\over 2} F_{\m\n} \chi^\m \chi^\n + \half G_{\m\n} D_t x^\m D_t x^\n + {i \over 2} G_{\m\n} \chi^\m  \check D_t \chi^\n,\\
\check D_t \chi^\m &:=& \dot  \chi^\m  + \left( \G^\m_{\n \r} + \half C^\m_{\ \n\r}\right)D_t x^\r \chi^\n, \qquad D_t x^\m := \dot x^\m - a k^\m,
\eea
i.e. the dependence on the gauge field $a$ enters simply  through minimal coupling. In Appendix \ref{Appungauged}, we discuss an even simpler toy model without gauged isometry directions. The results, which can be successfully compared with those obtained using
a different localization scheme in \cite{Raeymaekers:2024ics}, are quite similar to what we will find in this section. 

﻿

It is straightforward to  check that the conditions (\ref{FSD}, \ref{GitoH}) for $\caln = 4$ supersymmetry and (\ref{exAcond},\ref{exmetrcond}) for superconformal invariance are satisfied. In particular, the conformal Killing vector and special conformal charge $K$ are given by
\be 
\x = -{1 \over 2 b} x^{  \m } \pa_{\m }, \qquad  K = {r^{2b}\over 2 b^2}.
\ee
Comparing with (\ref{xi341}) we see that the parameter $\g$ labelling the superconformal algebra is given by
\be 
\g =1 + {1 \over 2 b}.
\ee
We note that  for $b=0$ the conformal generators are not well-defined and we will exclude this case, where the target space after the gauge quotient is the product $\RR^+ \times S^3$, in what follows. 

Before computing the BPS spectrum let us  discuss the target space geometry.
The coordinate transformation to the canonical conical form of the metric (\ref{canmetr}) is achieved by expressing $x^i$ in spherical coordinates $(r, \O_2)$  and defining
\be r= (|b|R)^{1/b} .\ee
The target space metric and $\x_{\perp}$ then take the form
\be \label{eq:examples-metric-radial}
ds^2 = dR^2 + b^2 R^2 d \O_2^2 +(| b|  R)^{{2(b-1)\over b}}  (dx^4)^2, \qquad \x_{\perp} = - \half R \pa_R.
\ee
The Ricci scalar is
\be 
\calr = 6 \left(b^{-1} -1 \right) R^{-2}
\ee
Except for the case $b=1$, which  corresponds to a flat target space, there is a curvature singularity at finite distance at the origin $R=0$ in the new radial coordinate (which corresponds  to $r=0$ for $b>0$ and $r=\infty$ for $b<0$).

Let us now construct the explicit  BPS spectrum in these models.  
There is in this case a single first class constraint
\be \label{eq:gaugeconst-examples}
M =   - i {\pa \over \pa x^4} \thickapprox 0,
\ee
which we  impose as in (\ref{Diracconstr}) by requiring that physical wavefunctions are independent of $x^4$.
The inner product on the physical  Hilbert  space (\ref{innprod small}) reduces to
\be 
\langle \Psi_1 | \Psi_2 \rangle = \int d^4 x \sqrt{G} \d (\chi) \{ \chi, p_4 \}_{PB} \Psi_1^\dagger \Psi_2,
\ee 
where $\chi (x)$ is such that the gauge-fixing condition
\be 
\chi (x)=0
\ee
allows to solve for $x^4$ in terms of the $x^i$. In practice we will take  $\chi (x) = x^4$ so that
\be 
\langle \Psi_1 | \Psi_2 \rangle  = \int d^3 x \sqrt{G}  \  \Psi_1^\dagger \Psi_2.\label{innprodex}
\ee

To work out the   conformal supercharges in this model  we work in complex coordinates $z^1 = x^1 + i x^2, z^2 = x^3 + i x^4$  adapted to $\calj^3$ and  choose the vierbein
\be\label{eq:complex-frame-examples}
e^{\underline m} = f dz^m,\qquad e^{\underline{\bar m}} = f d\bar z^{\bar m},
\ee
where we defined
\be  f(r) := r^{b-1}. \ee
We find the corresponding spin connection coefficients 
\be 
\o_{m \underline{n}\underline{\bar p}} = - \half \d_{mp}\pa_n \ln f .
\ee
We also note that   we can write the background gauge field as in (\ref{Aitog})  (choosing $n^i = (0,0,-1)$ in (\ref{2centerA})): 
\be 
A = i (\pa - \bar \pa) \ln g \qquad  {\rm with\ } g= (r + x_3)^{\G \over 2}.
\ee
Working out the expressions (\ref{Gs341}) we can write the relevant conformal supercharges as
\bea
G^{-+}_{-\half} &=& {i\over 2} e^K g^{-1} f^{-2 \tilde J_3-1} \G^m\pa_m f^{2 (1+\tilde J_3)} g e^{-K} , \nonu
\left(G^{-+}_{-\half}\right)^\dagger &=& {i\over 2} e^{-K} g f^{2 \tilde J_3-1} \G^{\bar m}\pa_{\bar m} f^{2 (1-\tilde J_3)} g^{-1} e^{K} .\label{Gsgauged}
\eea
The $\widetilde{su(2)}$ generators are simply realized as (see (\ref{Gsexpl}))
\be 
\tilde J_3 = {1 \over 4} ( \s_3 \otimes 1 + 1 \otimes \s_3 ),\qquad \tilde J_\pm = \s_\pm \otimes \s_\pm ,
\ee
and for the $su(2)$ generators one finds, with the help of (\ref{Jip}),
\bea 
J_3' &=& z^1 \pa_{z^1} -  \bar z^1 \pa_{\bar z^1}  + {\G\over 2} + {1\over 4}(  \s_3 \otimes 1 - 1 \otimes \s_3) ,\label{J3simplegaugedA}\\
J_+' &=& 2  x^3 \pa_{\bar z^1} - z^1 \pa_{x^3}+ {\G z_1 \over 2 (x^3 + r)} + \s_+ \otimes \s_- ,\\
J_-' &=& - 2 x^3 \pa_{z^1} + \bar z^1 \pa_{x^3}+ {\G \bar z_1 \over 2 (x^3 + r)}  + \s_- \otimes \s_+ .
\eea
These generators can be checked to satisfy the correct  $D(2,1; \a)$ (anti-) commutation relations and Hermiticity properties with respect to the   inner product (\ref{innprodex}). They also manifestly commute with the gauge generator $M$.

With these expressions in hand we can construct the explicit 
wavefunctions of superconformal primaries contributing to the index (\ref{Itildedef}). We recall that these should solve the BPS equations 
$ G^{-+}_{-1/2}  \Psi = (G^{-+}_{-1/2})^\dagger\Psi=0$.
We  parametrize a general state $\Psi$  as 
\be 
\Psi = F   f^{-1} e^{-K} |\uparrow \uparrow\rangle +\Phi_1 f^{-2}  |\uparrow \downarrow\rangle +  \Phi_2 f^{-2}  |\downarrow \uparrow\rangle  +  \tilde F   f^{-1} e^{K} |\downarrow \downarrow\rangle
\ee
where  the functions $F, \tilde F, \Phi_{1,2}$ are independent of $x^4$.
From the general $D(2,1;\a )$ representation theory  established in Section \ref{SecD21a}  we will look for BPS solutions which  are also highest or lowest weight states with respect to the R-symmetries depending on the value of $\g$ (or $b$),  according to the table (\ref{BPScondstableab}) which we reproduce here:
\be
\begin{array} {|c|c|c|c|}\hline
	\multicolumn{2}{|c|}{{\rm regime} } & su(2) & \widetilde{su(2)}\\ \hline
	\g >1 & b >0 & J_+ \Psi =0  & \tilde J_+\Psi =0\\ \hline
	0<	\g <1 & b <-\half & J_-\Psi =0  & \tilde J_+\Psi =0\\\hline
	\g =0 & b =-\half& J_- \Psi=0  & {\rm no\ restriction} \\\hline
	\g <0& -\half<b <0 & J_-\Psi =0  & \tilde J_- \Psi=0\\
	\hline
\end{array}\label{Rconstrex}
\ee

The solution of the BPS equations proceeds in a  similar manner as in the ungauged examples spelled out in Appendix \ref{Appungauged}. Setting  to zero  components  proportional to $e^K$ which are not normalizable due to the exponential  blowup   at large $R$, we end up with two classes of solutions  which are  highest and lowest $su(2)$ weights respectively:
\begin{align} 
	\Psi_1 &= F_1(z_1) f^{-1} e^{-K} g |\uparrow \uparrow\rangle, &J_+ \Psi& = \tilde J_+ \Psi=0,\\
	\Psi_2&= F_2\left({\bar z_1\over r^2}\right) r^{\G -3} {f^{-2} e^{-K} g^{-1} } (\bar z_1 |\uparrow \downarrow\rangle - x^3  |\downarrow \uparrow\rangle ) ,& J_- \Psi &= \tilde J_i \Psi=0 .
\end{align}
We note that the first class of solutions is of the general holomorphic form discussed in Section \ref{Secholsols}.
To obtain a basis of   states which diagonalizes $J_3$, we take $F_1(x) = x^m , F_2 (x) =x^{m + \G}   $ for integer $m$ and  end up with the following candidate chiral primaries
\bea 
|m\rangle &=&  (z_1)^m  f^{-1} e^{-K}g |\uparrow \uparrow \rangle ,\\
|m \rangle\!\rangle &=& (\bar z_1)^{m+\G}  r^{-\G-2 m -3}  f^{-2} e^{-K} g^{-1}\left( \bar z_1   |\uparrow \downarrow\rangle -  x^3 |\downarrow \uparrow\rangle , \right)
\label{BPSg}
\eea
which satisfy
\begin{align}
	J_+ |m\rangle &=0, & J_3 |m\rangle &=\left( m+ {\G\over 2}\right) |m\rangle, & \tilde J_+ |m\rangle &=0, & \tilde J_3 |m\rangle &=\half  |m\rangle ,\nonu
	J_- |m\rangle\!\rangle &=0, & J_3 |m\rangle\!\rangle &=- \left( m+ {\G+1\over 2} \right) |m\rangle\!\rangle, & \tilde J_i |m\rangle\!\rangle &=0 . &   & 
\end{align}

While the large-$R$ behavior of the integral computing the  $L^2$-norm  (\ref{innprodex}) of these states   is damped,  divergent contributions   could still arise from other parts of the integral.  
To analyze this we
introduce the  variables
\be 
z_1 = (b^2 y)^{1\over 2 b} \sqrt{1-x^2}  e^{i \f_1}, \qquad x^3 = (b^2 y)^{1\over 2 b} x ,
\ee 
with $0\leq y <\infty$, $-1 \leq x \leq 1$, $0 \leq \f_{1} <2 \p$. The $L^2$-norms become
\bea 
|| |m \rangle ||^2  &\sim & \int_{-1}^1 d x (1-x)^m (1+x)^{m+\G} \int_0^\infty d y e^{-y} y^{ {2 m+ \G+1\over2 b} } , \\
|| |m \rangle\!\rangle ||^2  &\sim &  \int_{-1}^1 d x (1+x)^m (1- x)^{m+\G} \int_0^\infty d y e^{-y} y^{- {2 m+ \G+1\over 2 b} - 1} . \label{normsex}
\eea
For both classes of states $ |m \rangle$ and $|m \rangle\!\rangle $, the $x$-integral converges for 
\begin{equation}
	\begin{cases}
		m \in \mathbb{N}_{\geq0} &\text{if }\Gamma\geq 0 , \\
		m\in\mathbb{N}_{\geq |\Gamma|} &\text{if }\Gamma<0.
	\end{cases}\label{xintconstr}
\end{equation}
The $y$-integrals in (\ref{normsex}) sensitively depend on the sign of $b$.
Let us first consider the case $b>0$.  One finds that the $y$-integral converges for all $|m\rangle$ and diverges for all  $|m \rangle\!\rangle $ in the range (\ref{xintconstr}). The normalizable BPS states are therefore 
\be 
{\rm for \ } b>0: \qquad  \begin{cases}
	| 	m \geq 0 \rangle  &\text{for }\Gamma\geq 0 , \\
	|	m \geq |\G | \rangle  &\text{for }\Gamma<0.
\end{cases}
\ee
Happily, these states also satisfy the unitarity conditions on the R-symmetry weights in (\ref{Rconstrex}). 
One finds that the index in this case can be summarized as
\be 
{\rm for\ } b>0: \qquad \tilde I[q] = \left[ {q^{1- |\G|} \over 1- q^2}\right]_-,\label{indbpos}
\ee
where $[ \ldots ]_+$ and $[ \ldots ]_-$ means that we pick the Laurent expansion in terms of positive resp. negative powers of $q$. 

For $b<0$, the $y$-integral converges for all states $|m \rangle\!\rangle $ with $m$ in the range (\ref{xintconstr}), that is  
\be 
{\rm for \ } b<0: \qquad  \begin{cases}
	| 	m \geq 0 \rangle\!\rangle  &\text{for }\Gamma\geq 0 ,\\
	|	m \geq |\G | \rangle\!\rangle &\text{for }\Gamma<0.
\end{cases}
\ee
and these also satisfy the unitarity constraints on R-symmetry weights   in (\ref{Rconstrex}). These give the following contribution to the index:
\be 
{\rm for\ } b<0: \qquad \tilde I[q] = \left[ {q^{1+ |\G|} \over 1- q^2}\right]_+ .\label{indbneg}
\ee
This conclusion is somewhat premature however,  as  we haven't yet examined the possibility that the class of $|m\rangle$ states might also contribute to the index for $b<0$. Here the situation is somewhat subtle.  From convergence of the  $y$-integral one finds that the $|m\rangle$ states are normalizable if, in addition to   (\ref{xintconstr}), 
\be \label{eq:nonunitary-normalizable-bound}
m + {\G + 1 \over 2} < |b|.
\ee
However, 
most of  these states are not lowest $su(2)$ weights as required by unitarity (see (\ref{Rconstrex})), meaning that some states in the multiplet built on   $ |m \rangle $ would have negative eigenvalue under $\calh_{-+}$ in (\ref{Itildedef}) and violate a unitarity bound. We interpret this curious  phenomenon to signify that these states cannot belong to the self-adjoint domain of the supercharges and should be excluded from the Hilbert space.  { In the next subsection, we provide partial evidence for this interpretation   by showing that these states can be consistently removed from the self-adjoint domain of the superconformal charge $\calg$. That they indeed have to be removed from the  self-adjoint domain of the  generators of the full $ D(2,1;\a )$ algebra is an issue which merits further study. }

With this proviso one finds that the only such state which is normalizable and allowed by unitarity is 
$ |m =0\rangle $  for  $\G =0 $ and in the range $b<-1/2$. In the next subsection we will argue that whether this state is part of the spectrum sensitively depends on the chosen boundary conditions at $R=0$. The relevant supercharge is not essentially self-adjoint and allows for several self-adjoint extensions: one possibility is to impose a `regular' boundary condition where the state   $ |m =0\rangle $ is excluded  and which leads to (\ref{indbneg}). Another, more `singular' consistent boundary condition allows for the  $ |m =0\rangle $  state.   

To summarize, for `regular' boundary conditions the expression for the index is (\ref{indbneg}) which can be combined with (\ref{indbpos}) in a single formula valid for all $b$:
\be 
\tilde I [ q] = \left[{ q^{1- {\rm sgn} (b) |\G|} \over 1- q^2  } \right]_{- {\rm sgn} (b)} . \label{Itildegenb}
\ee
As might be expected, it is piecewise invariant under small changes of $b$; the dependence on the sign of $b$ is not inconsistent since the model  for $b=0$ is singular from the point of view of  conformal symmetry. Note also the symmetry
\be 
\tilde I [ q; -b]= \tilde I [ q^{-1}; b]
\ee  
In the following table we list the contributing BPS states with regular boundary conditions and their relation to short and extra-short multiplet primaries in the notation of Section \ref{SecD21a}:
$$
\begin{array}{|c|c|c|c|c|}\hline
	{\rm range} & {\rm BPS\ states} & J_3 & \tilde J_3 &  \tilde I [q] \\ \hline
	& \Gamma>0:\ |m \rangle= G^{++}_{-1/2}|h_S, m+\frac{\Gamma-1}{2},0\rangle , m \in \NN_{\geq 0} & & & \\ 
	b>0 & \Gamma=0:\ \begin{cases}|m \rangle = G^{++}_{-1/2}|h_S, m+\frac{\Gamma-1}{2},0\rangle, m \in \NN_{>0} \\
		|0\rangle = |h_{ES},0,\frac{1}{2}\rangle \end{cases} & m+ {\G \over 2} & \half  & \left[  {q^{1- |\G|} \over 1- q^{2}} \right]_- \\
	& \Gamma<0:\ |m \rangle= G^{++}_{-1/2}|h_S, m+\frac{\Gamma-1}{2},0\rangle , m \in \NN_{\geq |\Gamma|} & & &   \\ \hline
	b<0 & |m \rangle\!\rangle = |h_{\left\{{\substack{S\ b\leq-1/2 \\ ES\ b>-1/2}}\right.},-(m+\frac{\Gamma+1}{2}),0\rangle,
	\begin{cases}
		m \in \NN_{\geq 0} &\Gamma\geq 0\\
		m\in \NN_{\geq|\Gamma|} &\Gamma<0 \end{cases} & -(m+{\G + 1\over 2}) & 0 & \left[  {q^{1+|\G|} \over 1- q^{2}} \right] _+ \\ \hline
\end{array}
$$

For $\G=0$ and in the range $b< -1/2$ we can instead consider `singular' boundary conditions under which the additional state
\be 
|0\rangle = | h_S, 0 , 1/2 \rangle 
\ee
is part of the Hilbert space and the index has an extra term
\be \label{eq:examples-index_G=0}
\tilde I_{\rm sing} [ q] = \left[{ q \over 1- q^2  } \right]_{+} - q^{-1} ,\qquad {\rm for\ }\G =0,\ b< - \half .
\ee
The state $|0\rangle $ is normalizable only for $b<-1/2$. For $b = -1/2$ and $\G=0$, there is an interesting algebraic relation between  $|0\rangle $ (which is now no longer normalizable) and our tower of  normalizable states  $| m \geq 0  \rangle\!\rangle$, namely
\be 
| 0 \rangle\!\rangle \sim G_{-\half}^{--} |0\rangle .
\ee
Such a relation  can  hold only thanks to the non-normalizability of  $|0\rangle$, since otherwise it would necessarily be annihilated by $ G_{-1/2}^{--} $.

To conclude, we draw attention to the fact that these examples show the explicit appearance of extra-short multiplets contributing to the index.

\subsection{Details on boundary conditions and self-adjoint extensions}\label{sec:self-adjointntess}

Here we expand on the discussion introduced below \eqref{eq:nonunitary-normalizable-bound}. Namely, in the range $b<-\frac{|\G|+1}{2}$ we found some \quotes{suspicious} normalizable BPS states 
\begin{equation}\label{eq:nonunitary-normalizable}
	\ket{\max\{0,-\G\} \leq m< |b|-\frac{\G+1}{2}}.
\end{equation}
Most of these were discarded based on a unitarity requirement, with the exception of $\ket{m=0}$ for $\G=0$ which caused the extra term in the index \eqref{eq:examples-index_G=0}. We will see that all these states in fact naively obstruct self-adjointness of the supercharges in a precise sense, thus leading to ambiguities in the BPS spectrum. Imposing suitable boundary conditions, one can consistently discard any combination of them and recover self-adjointness. This issue was already noticed in similar contexts by some of the authors in \cite{Raeymaekers:2024ics} and in earlier mathematical literature in \cite{Chou1985Dirac, KayStuder1991, Falomir_2005}. It originates from the conical singularity at $R=0$ of the target space, which allows some of the wavefunctions to diverge there while still being normalizable. Roughly speaking, this happens when the cone starts being \quotes{too singular,} i.e. for large enough negative values of the parameter $b$.

We will analyze a suitable real combination of the supercharges, related to a twisted Dirac operator \eqref{eq:superch-as-Dirac} coupled to the torsion $C$ and the shifted gauge field $\tilde{A}$. To focus on the behavior near $R=0$, we can use the radial coordinates $(R,\theta,\phi,x^4)$ adapted to the cone structure and pick a corresponding radial coframe\footnote{
	The orthogonal transformation between the frames \eqref{eq:complex-frame-examples} and \eqref{eq:radframe-gauged-models} is $R$-independent. In the following we will only care about the $R$-dependence of the wavefunctions and therefore we will not keep track of the accompanying spinor transformation explicitly.} 
\begin{equation}\label{eq:radframe-gauged-models}
	u^R = dR,\ u^\theta = |b|R d\theta,\ u^\phi = |b|R\sin\theta d\phi,\ u^4 = (|b|R)^{\frac{b-1}{b}} dx^4.
\end{equation}
It will be furthermore convenient to absorb the radial part of the $L^2$ measure $\sqrt{G}d^3x=(|b|R)^{\frac{3b-1}{b}}dRd^2\Omega_{(2)}$ in the states via the isomorphism
\begin{equation}
	\Psi \mapsto  R^{\frac{3b-1}{2b}} \Psi.
\end{equation}
After this, the states are square-integrable in the normalized measure $dRd^2\Omega_{(2)}$.

As shown in Appendix \ref{app:radial-coords}, in this frame the twisted Dirac operator takes the standard form
\begin{equation}\label{eq:Dirac-radial}
	\cancel{D}^{\rm tors}_{\tilde A} = i\G^R \pa_R + \frac{1}{R} \hat{\cal B} + R \hat{\cal W} ,
\end{equation}
where $\hat{\cal B}$ and $\hat{\cal W}$ are two hermitian operators that anticommute with $\G^R$ and the chirality matrix $\G^5$. The singular term comes from the transverse components of the pure Dirac operator and the background fields $A,C$. The linear potential term is responsible for the harmonic potential $K= R^2/2$ in the Hamiltonian and originates from the shift \eqref{Atdef}.
There would be another derivative term proportional to $\pa_4$, but this drops when acting on physical wavefunctions due to the gauge constraint \eqref{eq:gaugeconst-examples}.
Notice that the linear potential term $R\hat{\cal W}$ is subleading and does not influence the behavior of the eigenmodes at the singularity. Instead, it bounds some of them at $R\to \infty$.

\paragraph{Pairing of BPS modes}
As a first technical result, we notice that formal\footnote{By \quotes{formal} we mean a local solution, without the requirement of being square-integrable.} solutions to the BPS equations always come in pairs of opposite chirality. 

In fact, all formal solutions to $\slashed{D}^{\rm tors}_{\tilde{A}}\zeta=0$ can be expressed as $\zeta(R,\theta,\phi)=R^c e^{\pm K} \Phi(\theta,\phi)$, where $\Phi$ is an $R$-independent spinor satisfying
\begin{equation}
	(\hat{\cal B} + ci\G^R)\Phi =0,\qquad (\hat{\cal W} \pm \g^R)\Phi = 0.
\end{equation}
Given a solution $\zeta$ with $c\neq 0$, it is easy to verify that an independent zero-mode can be found as $\tilde{\zeta}=R^{-c} e^{\mp K} (i\G^R\Phi)$. A bit more care should be taken for $c=0$, since one can have $\G^R\Phi \propto \Phi$. In this case, the appropriate map is provided by the chirality matrix, and $\tilde{\zeta}=e^{\mp K}(i\G^5\Phi)$ is the paired zero-mode. Notice that in the pair $(\zeta,\tilde{\zeta})$ one of the two solutions diverges while the other is normalizable for large $R$.

\paragraph{Negative states}
Consider the situation in which both the formal BPS solutions $\zeta \approx R^c \Phi$ and $\tilde{\zeta}\approx R^{-c} \tilde{\Phi}$ are locally $L^2$ near the tip of the cone, which means
\begin{equation}\label{eq:negstate-crit}
	-1/2 < c <1/2.
\end{equation}
In this case, following \cite{Chou1985Dirac} we call  them \quotes{negative} states. The claim is that the existence of such negative solutions obstructs self-adjointness of the operator $\slashed{D}^{\rm tors}_{\tilde{A}}$. 

\begin{figure}
	\centering
	\includegraphics[width=0.4\linewidth]{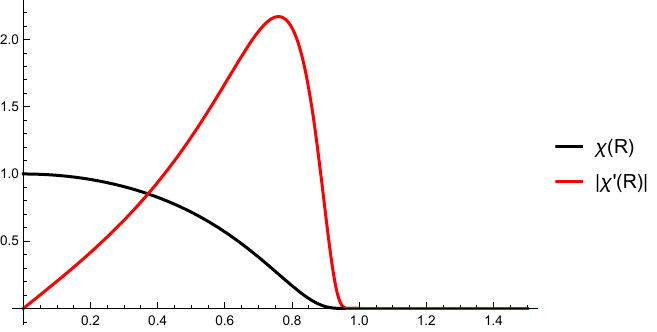}
	\caption{Smooth test function (in black) defined as $\chi (R< R_0)=\exp\left(-\frac{R^2}{R_0^2-R^2}\right)$ and $\chi(R\geq R_0)=0$ (here $R_0=1$). Its derivative (in red) has compact support and vanishes at $R=0$.}
	\label{fig:bumpfunction}
\end{figure}

It is instructive to see this explicitly. To this aim, pick any smooth test function $\chi(R)$ satisfying
$\chi(0)=1, \chi'(0)=0$ and $\chi(R>R_0)=0$
for some $R_0>0$ (e.g.~Figure \ref{fig:bumpfunction}).
Then the states $\Psi = \chi\zeta$, $\tilde{\Psi}=\chi\tilde{\zeta}$ are both globally square-integrable. Since also\begin{equation}
	\slashed{D}^{\rm tors}_{\tilde A}\Psi= \chi' (i\G^R \zeta),\qquad \slashed{D}^{\rm tors}_{\tilde A}\tilde{\Psi} = \chi' (i\G^R\tilde{\zeta})
\end{equation} are square-integrable, it means that $\Psi,\tilde{\Psi}$ are in the maximal domain of the supercharge -- they are not eigenmodes, but $\cancel{D}^{\rm tors}_{\tilde{A}}$ can safely act on them. One can easily see via partial integration in $dR$ that
\begin{equation}\label{eq:self-adj-obstruction}
	\langle \slashed{D}^{\rm tors}_{\tilde A}\Psi|\tilde{\Psi}\rangle - \langle \Psi| \slashed{D}^{\rm tors}_{\tilde A}\tilde{\Psi}\rangle =\lim_{R\to 0} \chi(R)^2 \langle\zeta(R)| i\G^R\tilde{\zeta}(R)\rangle_{S^2} = ||\Phi||^2_{S^2}>0,
\end{equation}
where the notation $\langle-|-\rangle_{S^2}$ stands for the $L^2$ product on the transverse 2-sphere of coordinates $\theta,\phi$. The non-zero boundary term \eqref{eq:self-adj-obstruction} restrains $\slashed{D}^{\rm tors}_{\tilde A}$ from being self-adjoint, at least when it acts on wavefunctions that behave like negative states close to the cone tip. 

One can, in general, recover a self-adjoint supercharge by imposing suitable boundary conditions for the wavefunctions at $R=0$. This roughly amounts to discarding either the zero-mode $\zeta$ or $\tilde{\zeta}$ (or a linear combination of them) from the local BPS spectrum close to the tip of the cone.
More precisely, one allows for wavefunctions of the form
\begin{equation}
 \chi(v  \zeta + \tilde{v} \tilde{\zeta}) + \cdots,
\end{equation}
for a specific choice of coefficients $v,\tilde{v}$,
where the dots are subleading near $R=0$ and $\chi$ is again a local test function.
In this way, the two global states $\Psi,\tilde{\Psi}$ cannot coexist in the domain at the same time, so no boundary term of the type \eqref{eq:self-adj-obstruction} can arise. 
	Say that $\tilde{\zeta}\sim e^K$ is the diverging state at $R\to\infty$, so it is not itself in the spectrum. Then every choice with $\tilde{v}\neq 0$ effectively removes the negative state $\zeta$ from the BPS spectrum, while the choice $\tilde{v}=0$ keeps it.
If there is more than one negative state, one needs to impose boundary conditions for every one of them.\footnote{More details can be found for example in \cite{Raeymaekers:2024ics, Falomir_2005, Chou1985Dirac, ReedSimon1975II}. We do not need them here.} Importantly, there are multiple choices of boundary conditions achieving this result, and each of them leads to a sensitive, inequivalent realization 
of the self-adjoint supercharge.
Thus the existence of negative states induces ambiguities in the Hilbert space of the model.\footnote{In our class of models, one can show a \quotes{completeness theorem} ensuring roughly that every wavefunction in the domain of the supercharges behaves near $R=0$ like a suitable combination of zero-modes. So negative BPS states are also the \emph{only} source of ambiguity. We will not need to care for this subtlety in this work, as we focus specifically on the BPS spectrum defining the superconformal index.}

\paragraph{BPS ambiguities and the index}
We argued that negative states 
lead to ambiguities in the quantum mechanical realization of the model. What is the impact of these ambiguities on the superconformal index?

The index \eqref{Itildedefgen} receives contributions from BPS states, i.e. \emph{globally} $L^2$ zero-modes of the supercharges. Notice that every negative state causes domain issues as described above, but only those which are globally square-integrable can enter themselves the BPS spectrum. Which of them contributes depends on the chosen self-adjoint realization of the supercharges. We conclude that \emph{an ambiguity in the index arises precisely in the presence of globally normalizable negative BPS states}. 


\paragraph{Generalized 2-center solutions}
In the class of models at hand, the number of global negative states depends on the values of the parameters $b$ and $\G$. After absorbing the radial measure, the candidate BPS states \eqref{BPSg} can be written as
\begin{equation}\begin{aligned}
		R^{\frac{3b-1}{2b}}\ket{m} &= R^{c} e^{-K} \ket{\Phi_m(\theta,\phi)}, \quad 
		R^{\frac{3b-1}{2b}} \kket{m} = R^{-c} e^{-K} \ket{\Upsilon_m(\theta,\phi)}, \\ \text{with } c &= \frac{2m+1+\G}{2b}+\frac{1}{2},  
\end{aligned}\end{equation}
for some $R$-independent spinors $\ket{\Phi_m},\ket{\Upsilon_m}$. 
Applying the criterion \eqref{eq:negstate-crit}, one sees that both $\ket{m},\kket{m}$ lie in the range of negative states if
\begin{equation}
	\begin{cases}
		-\frac{\G + 1}{2} -b < m < -\frac{\G + 1}{2} & \text{for } b>0, \\
		-\frac{\G + 1}{2} -b > m > -\frac{\G + 1}{2} & \text{for }b<0.
	\end{cases}
\end{equation}
Only when some of these states are also globally square-integrable, they cause ambiguities in the BPS spectrum. Comparing with the results of Section \ref{sec:generalized2center}, we obtain the following classification of normalizable negative BPS states in the various regimes of parameters:
\begin{center}
	\begin{tabular}{|c|c|c|c|c|} \hline
		\multicolumn{2}{|c|}{regime} & \begin{tabular}{c} normalizable \\  BPS states \end{tabular} & unitary & negative \\ \hline
		\multirow{2}{*}{$b>0$} & $\G\geq 0$ &  $\ket{m\geq 0}$ & yes & no \\ \cline{2-5}
		& $\G<0$     &  $\ket{m\geq |\G|}$ & yes & no \\ \hline
		\multirow{2}{*}{$-1/2\leq b<0$} & $\G\geq 0$ &  $\kket{m\geq 0}$ & yes & no \\ \cline{2-5}
		& $\G< 0$ &  $\kket{m\geq |\G|}$  & yes & no \\ \hline
		\multirow{5}{*}{$b<-1/2$} & \multirow{3}{*}{$\G\geq 0$}  &  $\kket{m\geq 0}$ & yes &  $0\leq m < |b| - \frac{\G + 1}{2}$ \\ 
		&  & $\ket{0\leq m < |b|-\frac{\G+1}{2}}$ & no & yes \\
		&  & $\ket{0}$ if $\G=0$ & yes & yes \\ \cline{2-5} 
		& \multirow{2}{*}{$\G <0$}    &  $\kket{m\geq |\G|}$ & yes & $|\G|\leq m < |b| + \frac{|\G|-1}{2}$ \\
		&  & $\ket{|\G|\leq m < |b|-\frac{|\G|+1}{2}}$ & no & yes \\ \hline
	\end{tabular}
\end{center}
We see that negative states start appearing in the normalizable BPS spectrum for $b<-1/2$. For example, the suspicious $\ket{m=0}$ causing the extra term in \eqref{eq:examples-index_G=0} for $\G=0$ and $b<-1/2$ indeed belongs to the negative spectrum. In fact, all the additional normalizable states \eqref{eq:nonunitary-normalizable} are negative. Therefore it is perfectly consistent to discard them from the BPS spectrum via a suitable choice of self-adjoint boundary condition.

What is a bit more surprising is that, when $b<-\frac{|\G|+1}{2}$ a few other states are also negative:
\begin{equation}\begin{aligned}
		&\kket{0},\ \kket{1},\ \cdots,\ \kket{\left\lfloor |b|-\frac{\G+1}{2} \right\rfloor} & \text{if }\G\geq 0, \\
		&\kket{|\G|},\ \kket{|\G|+1},\ \cdots,\ \kket{|\G| + \left\lfloor|b|-\frac{|\G|+1}{2} \right\rfloor} & \text{if }\G< 0.
\end{aligned}\end{equation}
In picking a self-adjoint realization of the supercharges, we are in principle also free to keep only a subset of these in the BPS spectrum. 

\subsection{Comparison with fixed-point formula}
After this elaborate explicit construction of the superconformal primaries, let us now compare with the much less painful evaluation of our  fixed-point formula  (\ref{Ifixedformula3411},\ref{Ifixedformula3412},\ref{Ifixedformula3413}), paying special attention to the conditions \ref{cond1},\ref{cond2},\ref{cond3} required for its validity. From the  modified field strength $\tilde F$   
\be 
\tilde F = F + 2 d \o_3^\flat, \qquad 
\o_3^\flat = {r^{2 (b-1)}\over 2 b} (x^1 dx^2 - x^2 dx^1+ x^3 dx^4),
\ee
one finds the relevant moment maps
\be 
\tilde \m (k) = - {r^{2(b-1)}\over b} x_3 + {\G\over 2 r},\qquad 
\tilde \m (\r_3) = {r^{2(b-1)}\over  b}(x_1^2 + x_2^2) + {\G \over 2} {x_3 \over r} .\label{tildemukex}
\ee

The solution to the localization equation  $ \tilde \m (k_a) (x_3^*)_{| x^{1b}_* = x^{2b}_* =0 }=0$ (see (\ref{Ifixedformula3411})) is:
\be 
x_3^* = {\rm sgn} (b \G) \left( {|b \G|\over 2}\right)^{1\over 2 b}.
\ee
For $\G \neq 0$, this is  a single point on the $x_3$-axis so that our condition \ref{cond1} is obeyed. The case $\G =0$ is more subtle since the fixed point lies on the singularity at $R=0$, and we will return to it shortly.
For $\G\neq 0$, one checks that   the remaining consistency requirements \ref{cond2},\ref{cond3} for our localization scheme   to be valid are also satisfied. Firstly,  $\tilde F_{\m\n}$ is  invertible at the fixed point: 
\be 
\det \tilde F_{|x_*} = \left| {b \G \over 2} \right|^{2-{4 \over b}} \G^2.
\ee
Secondly, the $x_3$ derivative of the gauge moment map at the fixed point is nonvanishing: 
\be 
{\pa \tilde \m (k)\over \pa x^3}_{|x_*} = - 2^{1 \over b} | b \G |^{1- {1\over b}}.
\ee 
This determines the sign   $s(x_*)$ associated to this fixed point (which is the overall sign in this example) to be
\be
s(x_*) = -1.
\ee 
Furthermore at the fixed  point we have, from (\ref{tildemukex}), 
\be 
\tilde \m (\r_3)_{|x_*} = {\rm sgn} (b) {|\G |\over 2}.
\ee
Substituting these values into (\ref{Ifixedformula3412})  we find for the index
\be \boxed{  \tilde I [q] =  {q^{1 - {\rm sgn} (b) |\G| } \over 1 - q^2}  \qquad {\rm for\ }\G\neq 0} \ee
in perfect agreement with the (resummed) index from the brute force calculations above. In the regions $ b >0 \, (\g >1)$ and $-1/2< b < 0 \,(\g <0)$, unitary representation theory considerations from Section \ref{SecD21a} (see (\ref{inddegs})) determine the correct Laurent series to be used, again in agreement with (\ref{Itildegenb}). In the region $b\leq - 1/2$ ($0 \leq \g < 1$) representation theory does not directly determine the appropriate Laurent series, though the fact that these models are continuously connected to the region $-1/2< b < 0 $,   assuming invariance of the index under small variations of $b$,  allows one to deduce the correct expansion also here.

Let us now return to the case $\G=0$, which as we argued above requires some regularization. We use the observation (\ref{FItilde}) that we can deform the  moment map for the gauge charge by adding a Fayet-Iliopoulos-like constant $\tilde \theta$, which  replaces (\ref{tildemukex}) by
\be 
\tilde \m (k) = - {r^{2(b-1)}\over b} x_3 + \tilde \theta .
\ee
The localization equation can now be  solved except when $b = 1/2$ which we cannot treat in this manner. The solution to the localization equation is 
\be 
x_3^* = {\rm sgn} (b \tilde \theta) {|b \tilde \theta| }^{1\over 2b-1},
\ee
and the other relevant quantities take the values
\be 
{\pa \tilde \m (k)\over \pa x^3}  (x_*) = {1- 2b \over b} | b \tilde \theta |^{ 2(1-b)\over 1- 2 b }, \qquad  \det \tilde F  = {4( 1- 2b)^2 \over b^4}  | b \tilde \theta  |^{ 8(1-b)\over 1- 2 b} .
\ee
We see that the conditions \ref{cond1}-\ref{cond3} are obeyed for all $\tilde \theta \neq 0$.  The resulting expression for the index is
\be 
\boxed{ \tilde I[q] = {\rm sgn}\, \left(1- {1 \over 2b} \right) {q \over 1- q^2} \qquad {\rm for}\ {\G=0, b \neq {1\over 2}}.}
\ee
For $b > 1/2$, this agrees  with the brute force computation above while for $b < 1/2$ it differs by an overall sign. While such an overall sign could be absorbed in a redefinition of the parity  operator used in defining the index, the reason for its appearance   needs to be  understood better.

\paragraph{Relation to BPS ambiguities}
The index obtained via localization agrees with the brute force calculations provided we discard from the spectrum the extra normalizable states \eqref{eq:nonunitary-normalizable} for $b<-1/2$, which are all \quotes{negative} in the sense of Section \ref{sec:self-adjointntess}. As we remarked there, there exists a consistent set of boundary conditions at $R=0$ which realizes precisely this BPS spectrum for the self-adjoint supercharge, but this is a priori not the unique choice. Therefore the index is ambiguous in this regime of parameters.

One observation is that the localization method is consistent with the only self-adjoint realization which is continuous in $b$ and $\G$, that is whose BPS spectrum does not jump varying the parameters of the model. This is somewhat expected, since the localization formula expresses the index as a topological invariant, which should not depend on continuous deformations. In particular, we could compute the path integral for the index on a \quotes{resolved} target space where the conical singularity has been smoothened out (a route that has been taken explicitly in e.g. \cite{Raeymaekers:2024ics, Dorey:2019kaf}) and obtain the same result. In the examples with $\G\neq 0$ the fixed points were found away from the singularity, which makes this particularly apparent, while the deformation $\tilde \theta$ used for $\G=0$ follows in spirit the same idea. Clearly, without a singularity there cannot be negative states and self-adjointness issues, so the related ambiguities disappear and the index takes the same form as in the regime of parameters where the supercharges are unambiguously self-adjoint.

\subsection{Connecting Poincar\'{e} and superconformal BPS states  }\label{Secconnect}
An interesting question is whether, in $\caln =4$ supersymmetric models like (\ref{2centerA}) which possess a regime where the symmetry is enhanced  to a superconformal symmetry, said superconformal regime controls some of the BPS spectrum.   Though we don't have much to say about this  in general, we offer here some observations in the simple  models under consideration.

A first observation is that the Witten index of the system (\ref{2centerA}) receives contributions from a finite number of states while the superconformal index receives contributions from an infinite tower of states. Indeed,  for $\G $ nonzero and under the condition $\theta \G<0$, the system (\ref{2centerA}) has supersymmetric ground states forming  a spin-$(|\G|-1)/2$   multiplet under $su(2)$ and a singlet under $\widetilde{su(2)}$, which are to be interpreted as bound states of the two D-branes. The index is
\be 
I[q] = q^{ -|\G| + 1} +\ldots + {\color{red} q^{ |\G| - 1} }
\ee
where the term in red comes from the BPS state with lowest weight under $su(2)$. Choosing for definiteness the regime $\theta >0, \G <0$, the wavefunction of this state is, in our conventions,
\be 
\F_1 = (\m + r^{-3})^{-1}(r + x_3)^{- {\G\over 2}} e^{-\theta r}r^{-1} \left( 
|\uparrow \downarrow\rangle +  {r- x_3 \over \bar z_1}    |\downarrow \uparrow\rangle \right) .\label{lwstateeps1}
\ee 
This reduces to the wavefunction of \cite{Denef:2002ru,Avery:2007xf} upon neglecting the $r^{-3}$ term in the first factor.\footnote{To match conventions, take (VI.8) of \cite{Avery:2007xf} and substitute $\kappa=\G$, $j_3=-j=\frac{\G+1}{2}$ and $\ket{10}\equiv \ket{\uparrow\downarrow}$.} 
On the other hand, as we have seen in Section \ref{sec:generalized2center}, in the conformal limit ((\ref{2centerconfmetr},\ref{2centerconfA}) with $b = -1/2$) the superconformal index receives contributions from an infinite tower of primary states which are lowest weight states under $su(2)$. The superconformal index is
\be 
\tilde I [q] =  {\color{red}  q^{ |\G| + 1} + q^{ |\G| + 3 } + \ldots  } 
\ee
and the explicit wavefunctions of the contributing states are
\be 
| |\G| + m \rangle\!\rangle = \left( {\bar z_1\over r^2} \right)^m \F_0, \qquad m\geq 1\ee
where
\be 
\F_0 := | |\G| -1 \rangle\!\rangle = r^3 (r + x_3)^{- {\G\over 2}}  e^{-K} r^{\G-1} \left( 
|\uparrow \downarrow\rangle +  { x_3 \over \bar z_1}    |\downarrow \uparrow\rangle \right) .\label{lwstateeps0}
\ee
In other words, the tower of normalizable states is built by acting with the \quotes{ladder operator}  $\bar z_1 / r^2$ on the state $\F_0$ which is itself not normalizable. Note that $\F_0$ carries $J_3$-eigenvalue $(-|\G|+1)/2$ just like the BPS state $\F_1$ in the nonconformal model.
We will now show that there exists a one-parameter family of models which continuously connects $\F_0$ and $\F_1$ as solutions of its BPS equations.

For this we  consider the one-parameter family of models, labelled by a parameter $\e$, with supercharges
\bea
Q_\e &=& {i\over 2} e^K_\e g_\e^{-1} f_\e^{-2 \tilde J_3-1} \G^m\pa_m f_\e^{2 (1+\tilde J_3)} g_\e e^{-K_\e} , \nonu
\left(Q_\e\right)^\dagger &=& {i\over 2} e^{-K_\e} g_\e f_\e^{2 \tilde J_3-1} \G^{\bar m}\pa_{\bar m} f_\e^{2 (1-\tilde J_3)} g_\e^{-1} e^{K_\e} ,\label{Gsgaugedeps}
\eea
where we defined
\bea
f_\e &:=& \left(\e \m + {1 \over r^3} \right)^\half ,\\
g_\e &:=& (r + x_3)^{\G \over 2} e^{\e \theta x_3} ,\\
K_\e &:=& {2(1-\e) \over r} .
\eea
It's straightforward to see that $Q_0$ is the superconformal charge $G_{-1/2}^{-+}$ while $Q_1$ is a complex supercharge of the model (\ref{2centerA}), and that $\F_0$ and $\F_1$ obey the respective BPS equations. To find the interpolating  BPS solution, we make the ansatz
\be 
\F_\e = f_\e^{-2} (r+x_3)^{-{\G\over 2}} e^{- \e \theta r + {2(1-\e)\over r}} r^{-1} \left( \left( \e u_\e  - {u_\e' \over \theta}\right) |\uparrow \downarrow\rangle + {1 \over \bar z_1} \left(\e (r-x_3)  u_\e    + {x_3 \over \theta}  u_\e'  \right)|\downarrow \uparrow \rangle\right)
\ee
where $u_\e = u_\e (r)$ is a function of the radial coordinate only.
The BPS equations $Q_\e \F_\e = (Q_\e)^\dagger \F_\e =0$ reduce to a double-confluent Heun equation for $u_\e (r)$:
\be 
r^2 u_\e'' - (4(1-\e)+ r(\G + 2 \e \theta r)) u_\e'+ 4(1-\e) \e \theta u_\e =0 .
\ee
The general solution is 
\be
\begin{aligned}
	u_\e (r) =&\, a_\e {\rm HeunD}(-4 \e \theta (1-\e),0,-4(1-\e),-\G,-2\e \theta, r)\\
	& + b_\e e^{2 \e \theta (r-1) }{\rm HeunD}(4 \e \theta (1-\e),-2\e \theta \G ,-4(1-\e),-\G,2\e \theta, r),
\end{aligned} 
\ee
with $a_\e, b_\e$ integration constants and the HeunD function defined  \href{https://reference.wolfram.com/language/ref/HeunD.html}{here}. At $\e=0,1$, the solutions
\be
u_0 =  -4^{\G+ 1} \theta  \Upsilon \left(-1-\G, {4 \over r}\right), \qquad u_1=1,
\ee
where $\Upsilon (a,z)$ stands for the incomplete Gamma function, give rise to $\F_0$ and $\F_1$ given in (\ref{lwstateeps0},\ref{lwstateeps1}). One shows that an interpolating solution is obtained by setting
\be
a_\e =\e + (1-\e)\left(  -4^{\G+ 1} \theta  \Upsilon(-1-\G, 4) +{1 \over 2 \e e^4}\right), \qquad b_\e = - {1 -\e\over 2 \e e^4}.
\ee

\section{Outlook}\label{Secoutlook}
In this work we have studied quantum mechanical models with $D(2,1;\a )$ symmetry formulated in terms of (possibly gauged) sigma models on wHKT target spaces. We focused on the superconformal index which, under certain conditions which we have spelled out, can be computed from a simple fixed-point formula. We have provided several checks of this result, including simple models where the full short multiplet spectrum can be computed explicitly. We have also seen that, on certain singular target spaces, the index can become ambiguous if the relevant   supercharge allows for several inequivalent self-adjoint extensions.  In all cases, the fixed-point formula was found to agree with the brute-force expression for a consistent choice of boundary conditions.

Our work also raises some questions which need further study:
\begin{itemize}
	\item In the cases where the index is ambiguous, it would be interesting to understand if there exist modified localization prescriptions, perhaps related to different ways of smoothening out the target space,  which capture the different possible consistent boundary conditions. 
	\item It remains to be seen if the negative states leading  to an ambiguous index play a role in physical problems such as  BPS counting puzzles. 
	\item In the models considered in this work, the value of parameters realizing the algebra $D(2,1;0)$ with $\a=0$ lies precisely at the boundary of the regime in which the index is unambiguous ($b\geq -1/2$ for the models of Section~\ref{Secsimpleex} and $a\geq -1$ for the models of Appendix~\ref{Appungauged}). Given that $D(2,1;0)$ plays a special role in physical scaling black hole systems \cite{Michelson:1999dx,Maloney:1999dv,Anninos:2013nra,Mirfendereski:2020rrk}, it would be interesting to understand whether this happy coincidence has a deeper meaning.
	\item Some of the known physical examples with $D(2,1; \a )$ symmetry have not yet been analyzed with   the tools  developed  here, for example the multi-Reissner-Nordstr\"om moduli space mechanics of \cite{Michelson:1999dx,Britto-Pacumio:2000fnm}, and it would be interesting to do so.
\end{itemize}

\section*{Acknowledgements}
We would like to thank Dionysios Anninos and Tom\'a\v{s} Proch\'azka for useful discussions and correspondence. Use of AI (GPT Astra) in this work was limited to helping solve the differential equations in Section \ref{Secconnect}.   The research of A.D.M., J.R. and P.R. was  co-funded by the European Union and supported by the Czech Ministry of 
Education, Youth and Sports  (Project FORTE CZ.02.01.01/00/22\_008/0004632). 
P.R. was also supported by the Czech Science Foundation GACR through the grant “On and Off-shell Superspace Representations” (GA26-23375S).
M.M. and G.S. were supported by the Scientific and Technological Research Council of Turkey (TÜBİTAK) under the grant with number 123N952. This collaboration benefited from travel support under the mobility grant TÜBİTAK 24-14.

\begin{appendix}
	\section{Details on $D(2,1;\a )$ representation theory}\label{Apprep}

	The list of highest-weight states for the bosonic irreps appearing in a generic $D(2,1;\a)$ supermultiplet is shown in Table \ref{tab:highestweightstates}. Every state in the corresponding representation can be expressed as a linear combination of \quotes{descendants} of these highest-weight states obtained by acting with the bosonic creation operators $L_{-1},J_-,\tilde J_-$.
	Notice that the irrep $(j,\tj)_{h_0+1}$ is doubly degenerate. Moreover, some coefficients in the expressions for the highest-weight states blow up for $h_0=0,j=0$ or $\tj=0$. An appropriate alternative form of the states can be found in these cases and is reported in brackets in Table \ref{tab:highestweightstates} for the levels $(j,\tj-1)_{h_0+1}$ and $(j-1,\tj)_{h_0+1}$. We ignore the case $h_0=0$ here, since we will see below that it consists of the trivial representation. 
	
	\begingroup
	\small
	\renewcommand{\arraystretch}{1.4}
	\captionsetup[longtable]{font=normalsize,width=\textwidth}
	
	\begin{longtable}[c]{|c|c|}
		\hline 
		Bosonic rep. & Highest-weight state \\
		\hline \hline 
		\endhead
		$(j+\half,\tj+\half)_{h_0+\half}$ & $G_{-1/2}^{++}$\\
		\hline 
		$(j+\half,\tj-\half)_{h_0+\half}$ & $G_{-1/2}^{+-}-\frac{1}{2\tilde{j}+1}\tilde{J}_{-}G_{-1/2}^{++}$\\
		\hline 
		$(j-\half,\tj+\half)_{h_0+\half}$ & $G_{-1/2}^{-+}-\frac{1}{2j+1}J_{-}G_{-1/2}^{++}$\\
		\hline 
		$(j-\half,\tj-\half)_{h_0+\half}$ & $G_{-1/2}^{--}-\frac{1}{2j+1}J_{-}G_{-1/2}^{+-}-\frac{1}{2\tilde{j}+1}\tilde{J}_{-}G_{-1/2}^{-+}+\frac{1}{(2j+1)(2\tilde{j}+1)}J_{-}\tilde{J}_{-}G_{-1/2}^{++}$\\
		\hline 
		$(j+1,\tj)_{h_0+1}$ & $G_{-1/2}^{+-}G_{-1/2}^{++}$\\
		\hline 
		$(j,\tj+1)_{h_0+1}$ & $G_{-1/2}^{-+}G_{-1/2}^{++}$\\
		\hline 
		$(j,\tj)_{h_0+1}$ & $G_{-1/2}^{--}G_{-1/2}^{++}-\frac{1}{2(\tilde{j}+1)}\tilde{J}_{-}G_{-1/2}^{-+}G_{-1/2}^{++}-\frac{1}{2(j+1)}J_{-}G_{-1/2}^{+-}G_{-1/2}^{++}-\frac{h_0-(1-\gamma)j-\gamma\tilde{j}}{2h_0}L_{-1}$\\
		\hline 
		$(j,\tj)_{h_0+1}$ & $G_{-1/2}^{-+}G_{-1/2}^{+-}+\frac{1}{2(j+1)}J_{-}G_{-1/2}^{+-}G_{-1/2}^{++}-\frac{1}{2(\tilde{j}+1)}\tilde{J}_{-}G_{-1/2}^{-+}G_{-1/2}^{++}+\frac{h_0-(1-\gamma)j+\gamma\tilde{j}}{2h_0}L_{-1}$\\
		\hline 
		$(j,\tj-1)_{h_0+1}$ & $G_{-1/2}^{--}G_{-1/2}^{+-}-\frac{1}{2\tilde{j}}\tilde{J}_{-}(G_{-1/2}^{-+}G_{-1/2}^{+-}+G_{-1/2}^{--}G_{-1/2}^{++})+\frac{1}{2\tilde{j}(2\tilde{j}+1)}(\tilde{J}_{-})^{2}G_{-1/2}^{-+}G_{-1/2}^{++}$\\
		& (if $\tj=0:\qquad G_{-1/2}^{--}G_{-1/2}^{+-}-\tilde{J}_{-}G_{-1/2}^{-+}G_{-1/2}^{+-})$ \\ \hline
		$(j-1,\tj)_{h_0+1}$ & $G_{-1/2}^{--}G_{-1/2}^{-+}-\frac{1}{2j}J_{-}(G_{-1/2}^{+-}G_{-1/2}^{-+} + G_{-1/2}^{--}G_{-1/2}^{++})+\frac{1}{2j(2j+1)}(J_{-})^{2}G_{-1/2}^{+-}G_{-1/2}^{++}$\\
		&  (if $j=0:\qquad G^{--}_{-1/2} G^{-+}_{-1/2} + J_- G^{-+}_{-1/2}G^{+-}_{-1/2}$ )\\ \hline
		$(j+\half,\tj+\half)_{h_0+\frac{3}{2}}$ & $G_{-1/2}^{-+}G_{-1/2}^{+-}G_{-1/2}^{++}+\frac{h_0+1-(1-\gamma)(j+1)+\gamma\tilde{j}}{2h_0+1}L_{-1}G_{-1/2}^{++}$\\
		\hline 
		$(j+\half,\tj-\half)_{h_0+\frac{3}{2}}$ & \begin{tabular}{c} $G_{-1/2}^{--}G_{-1/2}^{+-}G_{-1/2}^{++}-\frac{1}{2\tilde{j}+1}\tilde{J}_{-}G_{-1/2}^{-+}G_{-1/2}^{+-}G_{-1/2}^{++}-$\\ $
			-\frac{h_0-(1-\gamma)j-\gamma\tilde{j}}{(2h_0+1)(2\tilde{j}+1)}\tilde{J}_{-}L_{-1}G_{-1/2}^{++}+\frac{h_0-(1-\gamma)j-\gamma\tilde{j}}{2h_0+1}L_{-1}G_{-1/2}^{+-}$
		\end{tabular} \\
		\hline 
		$(j-\half,\tj+\half)_{h_0+\frac{3}{2}}$ & \begin{tabular}{c} $G_{-1/2}^{--}G_{-1/2}^{-+}G_{-1/2}^{++}+\frac{1}{2j+1}J_{-}G_{-1/2}^{-+}G_{-1/2}^{+-}G_{-1/2}^{++}+ $\\ $
			+\frac{h_0+1+(1-\gamma)j+\gamma\tilde{j}}{(2h_0+1)(2j+1)}J_{-}L_{-1}G_{-1/2}^{++}+\frac{h_0-(1-\gamma)j-\gamma\tilde{j}}{2h_0+1}L_{-1}G_{-1/2}^{-+}$ 
		\end{tabular} \\
		\hline 
		$(j-\half,\tj-\half)_{h_0+\frac{3}{2}}$ & \begin{tabular}{c}$G_{-1/2}^{--}G_{-1/2}^{-+}G_{-1/2}^{+-}+\frac{1}{2j+1}J_{-}G_{-1/2}^{--}G_{-1/2}^{+-}G_{-1/2}^{++}-\frac{1}{2\tilde{j}+1}\tilde{J}_{-}G_{-1/2}^{--}G_{-1/2}^{-+}G_{-1/2}^{++}-$ \\
			$-\frac{1}{(2\tilde{j}+1)(2j+1)}J_{-}\tilde{J}_{-}G_{-1/2}^{-+}G_{-1/2}^{+-}G_{-1/2}^{++}+\frac{h_0-(1-\gamma)j+\gamma(\tilde{j}+1)}{2h_0+1}L_{-1}G_{-1/2}^{--}-$\\
			$-\frac{h_0-(1-\gamma)j+\gamma(\tilde{j}+1)}{(2h_0+1)(2\tilde{j}+1)}\tilde{J}_{-}L_{-1}G_{-1/2}^{-+}+\frac{h_0+1+(1-\gamma)j-\gamma(\tilde{j}+1)}{(2h_0+1)(2j+1)}J_{-}L_{-1}G_{-1/2}^{+-}$\\
			$-\frac{h_0+1+(1-\gamma)j-\gamma(\tilde{j}+1)}{(2h_0+1)(2j+1)(2\tilde{j}+1)}J_{-}\tilde{J}_{-}L_{-1}G_{-1/2}^{++}$
		\end{tabular} \\
		\hline 
		$(j,\tj)_{h_0+2}$ & \begin{tabular}{c} $G_{-1/2}^{--}G_{-1/2}^{-+}G_{-1/2}^{+-}G_{-1/2}^{++}-$\\ $
			-\frac{h_0-(1-\gamma)j-\gamma\tilde{j}}{2(h_0+1)}L_{-1}G_{-1/2}^{-+}G_{-1/2}^{+-}+\frac{h_0-(1-\gamma)j+\gamma(\tilde{j}+2)}{2(h_0+1)}L_{-1}G_{-1/2}^{--}G_{-1/2}^{++}$\\ $
			+\frac{1-\gamma}{2(h_0+1)}J_{-}L_{-1}G_{-1/2}^{+-}G_{-1/2}^{++}-\frac{\gamma}{2(h_0+1)}\tilde{J}_{-}L_{-1}G_{-1/2}^{-+}G_{-1/2}^{++}$\\$
			-\frac{\left(h_0-(1-\gamma)j+\gamma(\tilde{j}+1)\right)\left(h_0-(1-\gamma)j-\gamma\tilde{j}\right)}{(h_0+1)(4h_0+2)}(L_{-1})^{2} $
		\end{tabular} \\
		\hline 
		\caption{Highest-weight states for the bosonic subalgebra in the generic long $D(2,1;\a)$ multiplet. The combinations of operators on the right act on the \quotes{super-primary} state $\ket{h_0,j,\tj}$, which is omitted to avoid extra clutter. Two arbitrary independent highest-weight states were chosen for the doubly degenerate $(j,\tj)_{h_0+1}$, although any linear combination of those is equivalent. Some coefficients blow up in the lines $(j,\tj-1)_{h_0+1}$ and $(j-1,\tj)_{h_0+1}$ when $\tj=0$ or $j=0$, respectively. An alternative form of the associated highest-weight states is provided in brackets for these cases.}
		\label{tab:highestweightstates}\\
	\end{longtable} 
	\endgroup
	%

	As we noticed in the main text, for low values of $j,\tj<1$ some of the irreps appearing in the generic supermultiplet naively lead to negative weights for the $su(2)\times \widetilde{su(2)}$ factors. This would clearly be inconsistent with unitarity, but it is in fact avoided thanks to appropriate truncations taking place for low values of the weights $j,\tj$. Another type of shortening of the multiplet takes place when the $sl(2,\mathbb{R})$ weight $h_0$ hits the unitarity bound \eqref{BPSboundh0}, which we recall here:
	\begin{equation}
		h_0 \geq h_S(j,\tj;\g)\equiv |1-\g| j + |\g|\tj + \frac{|1-\g|+|\g|-1}{2}.
	\end{equation}

	All types of truncations can be understood, on general grounds, looking for null states appearing at special values of the parameters $h_0,j,\tj$. A null state $\ket{\psi}$ is defined to be in the kernel of all the annihilation operators
	\begin{equation}
		(L_{1},J_+, \tilde{J}_+, G_{1/2}^{\a \ta})\ket{\psi}=0.
	\end{equation}
	The null state $\ket{\psi}$ and its \quotes{descendants} generated by the action of the creation operators $L_{-1},J_-,\tilde{J}_-,G_{-1/2}^{\a\ta}$ are precisely those states which have zero norm in the inner product induced by \eqref{HermGs}. Setting them to zero defines the irreducible unitary $D(2,1;\a)$ multiplet at those values of $h_0,j,\tj$. 

	Thanks to the fact that (almost) all levels in the multiplet are non-degenerate and orthogonal, it is sufficient to compute the norms of all bosonic highest-weight states in Table \ref{tab:highestweightstates}. The only exception is the doubly degenerate irrep $(j,\tj)_{h_0+1}$, for which one should study the determinant of the Gram matrix
	\begin{equation}\label{eq:Gram-matrix-level1}
		\left( \begin{matrix}
			\braket{(j,\tj)_{h_0+1}^{(1)}}{(j,\tj)_{h_0+1}^{(1)}} & \braket{(j,\tj)_{h_0+1}^{(1)}}{(j,\tj)_{h_0+1}^{(2)}} \\
			\braket{(j,\tj)_{h_0+1}^{(2)}}{(j,\tj)_{h_0+1}^{(1)}} & \braket{(j,\tj)_{h_0+1}^{(2)}}{(j,\tj)_{h_0+1}^{(2)}}
		\end{matrix}\right)
	\end{equation}
	where $\ket{(j,\tj)_{h_0+1}^{(1,2)}}$ denote the two linearly independent states at that level. We list the norm of all the bosonic highest-weight states in Table \ref{tab:norms}, using the notation 
	\begin{equation}
		h^{\s\tilde{\s}}(j,\tj;\g)=\s(1-\g)j+\tilde{\s}\g\tj+\frac{\s(1-\g)+\tilde{\s}\g-1}{2},\qquad \s,\tilde{\s}\in\{\pm1\}.
	\end{equation}
	Notice that $h^{\s={\rm sgn}(1-\g),\tilde{ \s}={\rm sgn}(\g)}=h_S$  is the highest of the four values.
	When all the entries in Table \ref{tab:norms} are positive the multiplet is unitary and \quotes{long}. When some of the norms are zero, the corresponding bosonic irreps drop out and the multiplet shortens. When some of the norms are negative the multiplet is non-unitary.
	\begingroup
	\renewcommand{\arraystretch}{1.4}
	\begin{longtable}[c]{|c|c|}
		\hline
		Bosonic rep. & Norm squared \\
		\hline \hline 
		\endhead
		$(j,\tj)_{h_0}$ & $1$\\
		\hline
		$(j+\half,\tj+\half)_{h_0+\half}$ & $h_0-h^{++}$\\
		\hline
		$(j-\half,\tj+\half)_{h_0+\half}$ & $\frac{2j}{2j+1}(h_0-h^{-+})$\\
		\hline
		$(j+\half,\tj-\half)_{h_0+\half}$ & $\frac{2\tilde{j}}{2\tilde{j}+1}(h_0-h^{+-})$\\
		\hline
		$(j-\half,\tj-\half)_{h_0+\half}$ & $\frac{4j\tilde{j}}{(2j+1)(2\tilde{j}+1)}(h_0-h^{--})$\\
		\hline
		$(j+1,\tj)_{h_0+1}$ & $(h_0-h^{+-})(h_0-h^{++})$\\
		\hline
		$(j,\tj+1)_{h_0+1}$ & $(h_0-h^{-+})(h_0-h^{++})$\\
		\hline
		$((j,\tj)_{h_0+1})^{\oplus2}$ determinant & $8j\tilde{j}(h_0+1)(h_0-h^{--})(h_0-h^{-+})^{2}(h_0-h^{+-})^{2}(h_0-h^{++})^{3}$\\
		\hline
		$(j,\tj-1)_{h_0+1}$ & $\frac{2\tilde{j}-1}{2\tilde{j}+1}(h_0-h^{--})(h_0-h^{+-})$\\
		\hline
		$(j-1,\tj)_{h_0+1}$ & $\frac{2j-1}{2j+1}(h_0-h^{--})(h_0-h^{-+})$\\
		\hline
		$(j+\half,\tj+\half)_{h_0+\frac{3}{2}}$ & $\frac{2(h_0+1)}{2h_0+1}(h_0-h^{-+})(h_0-h^{+-})(h_0-h^{++})$\\
		\hline
		$(j+\half,\tj-\half)_{h_0+\frac{3}{2}}$ & $\frac{4\tilde{j}(h_0+1)}{(2\tilde{j}+1)(2h_0+1)}(h_0-h^{--})(h_0-h^{+-})(h_0-h^{++})$\\
		\hline
		$(j-\half,\tj+\half)_{h_0+\frac{3}{2}}$ & $\frac{4j(h_0+1)}{(2j+1)(2h_0+1)}(h_0-h^{--})(h_0-h^{-+})(h_0-h^{++})$\\
		\hline
		$(j-\half,\tj-\half)_{h_0+\frac{3}{2}}$ & $\frac{8j\tilde{j}(h_0+1)}{(2h_0+1)(2j+1)(2\tilde{j}+1)}(h_0-h^{--})(h_0-h^{-+})(h_0-h^{+-})$\\
		\hline
		$(j,\tj)_{h_0+2}$ & $\frac{2h_0+3}{2h_0+1}(h_0-h^{--})(h_0-h^{-+})(h_0-h^{+-})(h_0-h^{++})$\\
		\hline
		\caption{Norm squared of all bosonic highest-weight states in the generic multiplet. For the doubly degenerate irrep $(j,\tj)_{h_0+1}$, the full determinant of the Gram matrix is shown.}
		\label{tab:norms}
	\end{longtable}
	\endgroup

	For sufficiently large values $j,\tilde j\geq 1/2$, the strongest unitarity constraint comes from the states at level $1/2$. Requiring all norms to be non-negative leads to the unitarity constraint observed in the main text,
	\be
	h_0 \geq h_S(j,\tilde j;\g).
	\ee
	When the bound is saturated, some of the states have zero norm and thus drop out of the unitary representation, defining the short multiplets  (\ref{short0g1}, \ref{shortg0}, \ref{shortgl0}), which we summarize in Table \ref{tab:multipletslargejjtilde} for the reader's convenience.
	\begingroup
	\renewcommand{\arraystretch}{1.3}
	\begin{longtable}[c]{|c|c|}
		\hline
		$\gamma$ regime & $h_0=h_S$ short multiplet (for $j,\tilde j\geq 1$) \\
		\hline\hline
		\endhead
		$\gamma>1$  & \begin{tabular}{c} $(j,\tj)_{h_S}\oplus (j+\half,\tj+\half)_{h_S+\half}\oplus(j+\half,\tj-\half)_{h_S+\half}\oplus(j-\half,\tj-\half)_{h_S+\half}
			\oplus$ \\ $\oplus (j+1,\tj)_{h_S+1}\oplus(j,\tj)_{h_S+1}\oplus(j,\tj-1)_{h_S+1}\oplus(j+\half,\tj-\half)_{h_S+\frac{3}{2}}$ \end{tabular} \\
		\hline
		$\gamma=1$ & $(j,\tj)_{h_S}\oplus(j+\half,\tj-\half)_{h_S+\half} \oplus (j-\half,\tj-\half)_{h_S+\half}\oplus(j,\tj-1)_{h_S+1}$ \\
		\hline
		$0<\gamma<1$ & \begin{tabular}{c} $(j,\tj)_{h_S}\oplus (j-\half,\tj+\half)_{h_S+\half}\oplus(j+\half,\tj-\half)_{h_S+\half}\oplus(j-\half,\tj-\half)_{h_S+\half}
			\oplus$ \\ $\oplus (j,\tj)_{h_S+1}\oplus(j-1,\tj)_{h_S+1}\oplus(j,\tj-1)_{h_S+1}\oplus(j-\half,\tj-\half)_{h_S+\frac{3}{2}}$ \end{tabular}  \\
		\hline
		$\gamma=0$ & $(j,\tj)_{h_S}\oplus(j-\half,\tj+\half)_{h_S+\half} \oplus (j-\half,\tj-\half)_{h_S+\half}\oplus(j-1,\tj)_{h_S+1}$ \\
		\hline
		$\gamma<0$ & \begin{tabular}{c} $(j,\tj)_{h_S}\oplus (j+\half,\tj+\half)_{h_S+\half}\oplus(j-\half,\tj+\half)_{h_S+\half} \oplus(j-\half,\tj-\half)_{h_S+\half}
			\oplus$ \\ $\oplus (j,\tj+1)_{h_S+1}\oplus(j,\tj)_{h_S+1}\oplus(j-1,\tj)_{h_S+1}\oplus(j-\half,\tj+\half)_{h_S+\frac{3}{2}}$ \end{tabular} \\
		\hline
		\caption{Bosonic content in the short multiplets for sufficiently large values of $j,\tilde j$}
		\label{tab:multipletslargejjtilde}
	\end{longtable}
	\endgroup
	
	When $j$ or $\tilde j$ equal $1/2$, we observe the norms associated to $(j-1,\tj)_{h_0+1}$ or $(j,\tj-1)_{h_0+1}$ are zero, which leads to these irreps being truncated from the multiplet (for any $h_0$).
	
	When $j$ or $\tilde j$ equal $0$, some of the states at level $1/2$ have zero norm regardless of the value of $h_0$. This case is subtler because:
	\begin{itemize}
		\item The determinant of \eqref{eq:Gram-matrix-level1} is zero. Hence one needs to further study if one or two of the irreps $(j,\tj)_{h_0+1}$ contain a null state. It turns out that only one of them drops out from the long multiplet, while at the unitarity bound $h_0=h_S$ the analysis is slightly more involved and it depends on the regime of $\g$. 
		\item Truncations at level 1/2 interact with the generic unitarity bound $h_0 \geq h_S$ which was obtained precisely at this level. If the \quotes{accidental} zero-norm state in question is the same that would lead to the strongest unitarity bound (in the given regime of $\g$), then the bound can be weakened and a further extra-short unitary multiplet exists at $h_0=h_{ES}(j,\tilde j)\leq h_S(j,\tilde j)$. This effect is non-trivial only in the regimes $\g<0$ and $\g>1$ and leads to the classification introduced around \eqref{extrashortg0}.
	\end{itemize}
	The content of all short and extra-short multiplets is summarized in Table \ref{tab:multipletslowjtildej}. Let us remark that $h_S=0$ is compatible with unitarity only if all the norms in the table are zero but the one at level 0. The resulting multiplet is the singlet representation, which coincides with the short multiplet in the regime $0\leq\g\leq1$ and with the extra-short multiplets of the regimes $\g<0$ and $\g>1$.
	\begingroup
	\renewcommand{\arraystretch}{1.4}
	\begin{center}
	\begin{tabular}{|c|c|c|}\hline
		$\g$ regime & \multicolumn{2}{|c|}{$j=0,\tilde j>0$ multiplet} \\
		\hline\hline
		\multirow{2}{*}{$\g>1$} & Short $h_0=(\g-1)+\g \tilde j$ & \begin{tabular}{c} $(j,\tj)_{h_0}\oplus (j+\half,\tj+\half)_{h_0+\half}\oplus (j+\half,\tj-\half)_{h_0+\half} \oplus $ \\ $\oplus(j+1,\tj)_{h_0+1}\oplus (j,\tj)_{h_0+1}\oplus (j,\tj-1)_{h_0+1}\oplus$ \\ $\oplus (j+\half,\tj-\half)_{h_0+\frac{3}{2}}$\end{tabular}  \\ \cline{2-3}
		& Extra-short $h_0=\g \tilde j$ & $(j,\tj)_{h_0}\oplus (j+\half,\tj-\half)_{h_0+\half}\oplus (j,\tj-1)_{h_0+1}$ \\
		\hline
		$0<\g\leq 1$ & Short $h_0=\g \tilde j$ &  $(j,\tj)_{h_0}\oplus (j+\half,\tj-\half)_{h_0+\half}\oplus (j,\tj-1)_{h_0+1}$  \\
		\hline
		$\g=0$ & Short $h_0=0$ & $(j,\tj)_{h_0}$ \\
		\hline
		$\g<0$ & Short $h_0=-\g (\tilde j+1) $ & $(j,\tj)_{h_0}\oplus (j+\half,\tj+\half)_{h_0+\half}\oplus (j,\tj+1)_{h_0+1}$  \\
		\hline
	\end{tabular}
	\end{center}%
	\vspace{-0.5cm}
	\begin{longtable}[c]{|c|c|c|}\hline
		$\g$ regime & \multicolumn{2}{|c|}{$j=\tilde j=0$ multiplet}  \\
		\hline\hline
		\multirow{2}{*}{$\g>1$} & Short $h_0=\gamma-1$ & $(j,\tj)_{h_0}\oplus (j+\half,\tj+\half)_{h_0+\half}\oplus (j+1,\tj)_{h_0+1}$ \\
		\cline{2-3}
		& Extra-short $h_0=0$  & $(j,\tj)_{h_0}$ \\
		\hline
		$0\leq \g\leq1$  & Short $h_0=0$ & $(j,\tj)_{h_0}$ \\
		\hline
		\multirow{2}{*}{$\g<0$} & Extra-short $h_0=0$ & $(j,\tj)_{h_0}$  \\
		\cline{2-3}
		& Short $h_0=-\gamma$ & $(j,\tj)_{h_0}\oplus (j+\half,\tj+\half)_{h_0+\half}\oplus (j,\tj+1)_{h_0+1}$  \\
		\hline
		\caption{Structure of short and extra-short multiplets for $j=0$ or $\tilde j=0 $ or both. The case $j>0,\tj=0$ can be obtained by exchanging the two $su(2)$ labels and $\g \leftrightarrow 1-\g$. 
			If $j=1/2$ (resp. $\tilde j=1/2$), remove the irrep $(j-1,\tj)_{h_0+1}$ (resp. $(j,\tj-1)_{h_0+1}$) where needed.}
		\label{tab:multipletslowjtildej}
	\end{longtable}
	\endgroup

	Next, we comment on the difference between null states and BPS states. Apart from the extra truncations happening for low values of $j,\tj$, from the table of norms one can infer that the null state at the unitarity bound $h_0=h_S$ is the bosonic highest-weight state associated to the  following irreps:
	\begin{equation}
		\begin{tabular}[c]{|c|c|}
			\hline
			$\g$ regime & Null states \\
			\hline\hline
			$\g>1$   & $(j-\half,\tj+\half)_{h_S+\half}$ \\ \hline
			$\g=1$   & $(j+\half,\tj+\half)_{h_S+\half},(j-\half,\tj+\half)_{h_S+\half},(j,\tj+1)_{h_S+1}$ \\ \hline
			$0<\g<1$ & $(j+\half,\tj+\half)_{h_S+\half}$ \\ \hline
			$\g=0$   & $(j+\half,\tj+\half)_{h_S+\half},(j+\half,\tj-\half)_{h_S+\half},(j+1,\tj)_{h_S+1}$ \\ \hline
			$\g<0$   & $(j+\half,\tj-\half)_{h_S+\half}$ \\ \hline
		\end{tabular}
	\end{equation}
	The multiple null states at the values $\g=0,1$ reflect the non-simple algebra structure and the extra shortening  there. 
	In the regime $0< \g< 1$ the null state condition coincides with the BPS equation 
	\be
	G^{++}_{-1/2} |h_S,j,\tilde j\rangle = 0 . 
	\ee
	Instead, in the range $\g<0$ (resp. $\g>1$) the null state condition is the relation
	\be
	(G^{+-}_{-1/2} - \frac{1}{2\tilde j +1}\tilde J_- G^{++}_{-1/2})|h_S,j,\tilde j\rangle=0 \quad
	\Bigg(\text{resp. } (G^{-+}_{-1/2} - \frac{1}{2 j +1} J_- G^{++}_{-1/2})|h_S,j,\tilde j\rangle=0 \Bigg).
	\ee
	This is not directly a BPS equation but it implies the states in \eqref{BPScondstableab} are BPS, as it can be easily verified.

	Lastly, we complete the discussion in Sections \ref{subsec:shortmult} and \ref{subsec:extrashortmult} by summarizing how the long multiplet splits into short or extra-short multiplets when $h_0\to h_S$: 
	\begin{center}
	\renewcommand{\arraystretch}{1.3}
	\begin{tabular}{|c|c|}\hline
		\multicolumn{2}{|c|}{Splitting of $(h_0;j,\tj)$ as $h_0\to h_S$ (for $j,\tj>0$)} \\ \hline\hline
		$\g>1$ & $(h_S;j,\tj)\oplus (h_S;j-\half,\tj+\half)$ \\ \hline
		$\g=1$ & $(h_S;j,\tj)\oplus (h_S;j+\half,\tj+\half)\oplus (h_S;j-\half,\tj+\half)\oplus (h_S;j,\tj+1)$ \\ \hline
		$0<\g<1$ & $(h_S;j,\tj)\oplus (h_S;j+\half,\tj+\half)$ \\ \hline
		$\g=0$ & $(h_S;j,\tj)\oplus (h_S;j+\half,\tj+\half)\oplus (h_S;j+\half,\tj-\half)\oplus (h_S;j+1,\tj)$  \\ \hline
		$\g<0$ &  $(h_S;j,\tj)\oplus (h_S;j+\half,\tj-\half)$\\ \hline
	\end{tabular}
	\par\medskip
	\begin{tabular}{|c|c|}\hline
		\multicolumn{2}{|c|}{Splitting of $(h_0;0,\tj)$ as $h_0\to h_S$ (for $\tj>0)$} \\ \hline\hline
		$\g>1$ & $(h_S;0,\tj)\oplus (h_{ES};0,\tj+1)$ \\ \hline
		$\g=1$ & $(h_S;0,\tj)\oplus (h_S;\half,\tj+\half)\oplus (h_S;0,\tj+1)$ \\ \hline
		$0<\g<1$ & $(h_S;0,\tj)\oplus (h_S;\half,\tj+\half)$ \\ \hline
		$\g=0$ & $(h_S;0,\tj)\oplus (h_S;\half,\tj+\half)\oplus (h_S;\half,\tj-\half)\oplus (h_S;1,\tj)$  \\ \hline
		$\g<0$ &  $(h_S;0,\tj)\oplus (h_S;\half,\tj-\half)$\\ \hline
	\end{tabular}
	\par\medskip
	\begin{tabular}{|c|c|}\hline
		\multicolumn{2}{|c|}{Splitting of $(h_0;0,0)$ as $h_0\to h_S$} \\ \hline\hline
		$\g>1$ & $(h_S;0,0)\oplus (h_{ES};0,1)$ \\ \hline
		$\g=1$ & $(h_S;0,0)\oplus (h_S;\half,\half)\oplus (h_S;0,1)$ \\ \hline
		$0<\g<1$ & $(h_S;0,0)\oplus (h_S;\half,\half)$ \\ \hline
		$\g=0$ & $(h_S;0,0)\oplus (h_S;\half,\half)\oplus (h_S;1,0)$  \\ \hline
		$\g<0$ &  $(h_S;0,0)\oplus (h_{ES};1,0)$\\ \hline
	\end{tabular}
	\end{center}
	\noindent
	As usual, the table for $j>0,\tj=0$ can be obtained from the one for $j=0,\tj>0$ by exchanging the $su(2)$ labels as well as $\g\leftrightarrow1-\g$.
	Notice that $(h_{ES};0,\tj)$ and $(h_{ES};j,0)$ for $j,\tj<1$ never appear in recombination rules,  therefore they are the only \quotes{absolutely protected} multiplets. 
	
	These tables can be obtained straightforwardly by grouping the bosonic content of the long multiplet into short or extra-short ones, with one extra subtlety. For example, take $j=0$ and $\g=0$ (the analogue happens for $\g=1$ and $\tj=0$, and for $0\leq\g \leq 1$ and $j=0=\tj$). In each of the components $(h_S;\half,\tj+\half)\oplus(h_S;\half,\tj-\half)$
	there is a bosonic irrep $(0,\tj)_{h_S+1}$, which is at  level 1 with respect to the original primary. But for $j=0$, there is only one such bosonic irrep in the
	long multiplet as we remarked above. The other bosonic highest-weight state  is supplied in the BPS limit $h_0\to h_S=0$ by the \emph{descendant}\footnote{This is just the splitting of the $sl(2,\mathbb{R})$ multiplet
		\[
		{\bf h}\xrightarrow{h\to0}{\bf 0}\oplus{\bf 1},\qquad\begin{cases}
			{\bf 0}={\rm span}\{|0\rangle\}\\
			{\bf 1}={\rm span}\{|1\rangle,|2\rangle,|3\rangle,\cdots\}
		\end{cases}
		\]
		where the second term is the infinite-dimensional unitary irrep generated by the null state. }
	\begin{equation}
		\phi=\frac{1}{\sqrt{2h_0}}L_{-1}|h_0,0,\tilde{j}\rangle.
	\end{equation}
	Since $||\phi||^2 =1$ for every $h_0$, this state never drops out of the irreducible quotient, and it satisfies 
	\begin{equation}
		J_{+}\phi=0=\tilde{J}_{+}\phi,\qquad 	L_{1}\phi=\sqrt{2h_0}\ket{h_0,0,\tj}\xrightarrow{h_0\to 0}0.
	\end{equation}
	Hence it becomes a decoupled bosonic highest-weight state in the limit, generating the missing bosonic irrep for the consistent splitting of the multiplet.

						\section{Simple ungauged toy models}\label{Appungauged}
						In this Appendix we discuss a class of simple toy models with $D(2,1;\alpha)$ symmetry which do not involve gauging of  isometries. 
						They are a special case of the class of models discussed  in \cite{Raeymaekers:2024ics}, Sect. 5, where the discussion was restricted to the range $\g >1$.
						The models are defined on $D=4$-dimensional target space with the following geometric data:
						\bea
						ds^2 &=& r^{2(a-1)} dx^\m dx^\m, \qquad r^2 = x^\m x^\m, \qquad \m = 1, \ldots, 4\\
						C_{\m\n\r} &=& \epsilon_{\m\n\r}^{\ \ \ \ \l}\; \partial_{\l } r^{2(a-1)}  \, \\
						A_\m &=&0, \qquad 
						(\calj_i)_{\ \n}^{\m} =  (j^i_+)_{\m\n}
						\eea 
						The conformal Killing vector $\x$, special conformal generator $K$  and rotational Killing vectors $\o_i$ defined by (\ref{defaux}) are given by 
						\be	
						\x = -{1 \over 2 a} x^\m \pa_\m, \qquad K={ r^{2 a}\over 2 a^2}, \qquad 
						\o_i = {1 \over 2 a} \left(\e_{ijk}x^j\pa_k + x^i \pa_4 - x^4 \pa_i \right).
						\ee
						The parameter $a$ is related to $\a$ and $\g$ as
						\be 
						\a = -(1+a), \qquad  \g = {1+a\over a}.
						\ee
						We exclude in what follows the case  $a=0$ (the four-cylinder $\RR \times S^3$ in conformally flat coordinates) which does not lead to a well-behaved conformal model.  
						One checks that the $D(2,1;\a)$ requirements (\ref{D21alphaconds}) hold, for example that 
						\be
						\,\call_{\o_i} (\calj_j)_{ \ \n}^{ \m} = (1-\g ) \e_{ijk} (\calj_k)_{ \ \n}^{ \m},\qquad
						[\o_i, \o_j ] = (1-\g) \e_{ijk}\o_k . \ee
						The target space metrics of the models with $a$ and $-a$ are related  by the coordinate
					 transformation $r \to r^{-1}$. However, this transformation does not map their complex structures  into each other, and therefore the models with values $a$ and $-a$ are not equivalent. For example, at $a=1$ we have flat $\RR^4$ with the standard hyperKähler complex  structures and vanishing torsion, while  $a=-1$, which  realizes $D(2,1;0)$, also corresponds to  flat $\RR^4$ but  with  nonstandard complex structures and nonvanishing torsion.
						
						Let us discuss the target space geometry in more detail. We can bring the metric in canonical conical form (\ref{concoordgen}) 
						by the change of coordinates
						\be 
						r  = (|a| R)^{1\over a}
						\ee
						to obtain 
						\be 
						ds^2= dR^2 + {a^2 R^2} d\O_3^2, \qquad \x = -\half R \pa_R,
						\ee
						with $d\O_3^2$ the round metric on the three-sphere.
						From the form of the   Ricci  scalar
						\be 
						\calr = 6 \left(a^{-2}-1 \right) R^{- 2},
						\ee
						we see that the target space has a curvature singularity at $R=0$ except in the cases $a = \pm 1$.

						In these simple models we can actually compute the exact spectrum with brute force. The relevant supercharges were worked out in  \cite{Raeymaekers:2024ics}. Choosing the vierbein
						\be
						e^{\underline m} = f dz^m,\qquad e^{\underline{\bar m}} = f d\bar z^{\bar m}, \qquad f \equiv r^{a-1},
						\ee
						one finds the spin connection coefficients 
						\be 
						\o_{m \underline{n}\underline{\bar p}} = - \half \d_{mp}\pa_n \ln f,
						\ee
						and working out (\ref{GitoQ},\ref{Qexpl}) one finds for the relevant superconformal charges
						\bea
						G^{-+}_{-\half} &=& {i\over 2} e^K f^{-2 \tilde J_3-1} \G^m\pa_m f^{2 (1+\tilde J_3)} e^{-K}, 
						\nonu
						\left(G^{-+}_{-\half}\right)^\dagger &=& {i\over 2} e^{-K} f^{2 \tilde J_3-1} \G^{\bar m}\pa_{\bar m} f^{2 (1-\tilde J_3)} e^{K} .\label{Gsung}
						\eea
						In writing the generators  in this form we have used that the (anti-)holomorphic Dirac matrices $\G^m$ ($\G^{\bar m}$)  carry $\tilde J_3$ charge $1/2$ ($-1/2$).
						Let us work out from  (\ref{Ji}) how $J_3$ is realized; one finds that all the terms with Dirac matrices cancel and that
						\be 
						J_3 = i L_{(1-\g)^{-1} \o_3} - \tilde J_3 = \half\sum_m \left(z^m\pa_m - \bar z^{\bar m} \pa_{\bar m}\right)
						\ee
						(where $ L_\r = \r^A \nabla_A +{1\over 4 } \nabla_A \r_B \G^A \G^B$ is the spinorial Lie derivative along a Killing direction $\r$).
						The remaining $su(2)$ generators are similarly realized simply as
						\be 
						J_+ = z^2 \pa_{\bar 1} -  z^1 \pa_{\bar 2} , \qquad J_- = \bar z^1 \pa_2 - \bar z^2 \pa_1.
						\ee

						Now let us discuss the spectrum of
						superconformal primaries. To solve the BPS equations 
						\be G^{-+}_{-\half}  \Psi = (G^{-+}_{-\half})^\dagger\Psi=0
						\label{ungexBPSeqs}\ee we parametrize our general state $\Psi$  as
						\be 
						\Psi = H   f^{-1} e^{-K} |\uparrow \uparrow\rangle +\Phi +  \tilde H   f^{-1} e^{K} |\downarrow \downarrow\rangle
						\ee
						where $\F$ is the singlet part under  $\widetilde{su(2)}$:
						\be 
						\F =  \Phi_1 f^{-2}  |\uparrow \downarrow\rangle +  \Phi_2 f^{-2}  |\downarrow \uparrow\rangle .
						\ee
						The BPS equations require $H$ to be holomorphic and $\tilde H$ to be antiholomorphic, 
						\be 
						H = H(z_1, z_2), \qquad \tilde H = \tilde H(\bar z_1,\bar  z_2).
						\ee
						Since the factor $e^K$ diverges exponentially either for large $R$ (for $a>0$) or for small $R$ (for $a<0$) the last component should vanish, $\tilde H =0$, in normalizable states. 
						
						From the general $D(2,1;\a )$ representation theory  established in Section \ref{SecD21a}  we will look for solutions to (\ref{ungexBPSeqs}) which  are also highest or lowest weight states with respect to the R-symmetries depending on the value of $\g$ (or $a$),  according to the table (\ref{BPScondstableab}) which we reproduce here:
						\be
						\begin{array} {|c|c|c|c|}\hline
							\multicolumn{2}{|c|}{{\rm regime} } & su(2) & \widetilde{su(2)}\\ \hline
							\g >1 & a >0 & J_+ \Psi =0  & \tilde J_+\Psi =0\\ \hline
							0<	\g <1 & a <-1 & J_-\Psi =0  & \tilde J_+\Psi =0\\\hline
							\g =0 & a =-1& J_- \Psi=0  & {\rm no\ restriction} \\\hline
							\g <0& -1<a <0 & J_-\Psi =0  & \tilde J_- \Psi=0\\
							\hline
						\end{array}\label{Rconstrexung}
						\ee

						The components of $\F$ should satisfy the coupled equations
						\be 
						\left( \begin{array}{cc} \tilde D_2  & \tilde D_1\\\tilde  D_{\bar 1} & - \tilde  D_{\bar 2}\end{array}\right) \left( \begin{array}{c} \Phi_1 \\ \Phi_2\end{array}\right)=0 
						\label{Phiequng}
						\ee
						with $\tilde D_\m \equiv \pa_\m - i\tilde  A_\m, \tilde A = -i (\pa - \bar \pa )K$.

						The  $\widetilde{su(2)}$ conditions do not restrict $\F$, which is a singlet under $\widetilde{su(2)}$.
						For lowest $su(2)$ weight solutions, $J_- \F =0$, we can integrate the  equation in the first row of (\ref{Phiequng}) to
						\be \label{eq:simplengauged_lowestsu2}
						\bar z_2 \F_1 + \bar z_1 \F_2 = k( \bar z_1, \bar z_2) e^K
						\ee
						for an arbitrary antiholomorphic function $ k( \bar z_1, \bar z_2)$. Normalizable solutions have 
						\be 
						k ( \bar z_1, \bar z_2)=0,
						\ee
						and we can integrate the   equation in the second row of (\ref{Phiequng}) to find
						\be 
						\F= G\left( {\bar z_1 \over r^2} , {\bar z_2 \over r^2}  \right){ f^{-2} e^{-K} r^{-4}} \left( \bar z_1   |\uparrow \downarrow\rangle -  \bar z_2 |\downarrow \uparrow\rangle \right),
						\ee
						where the function $G (x,y)$ is  arbitrary.
						It is interesting that the solution contains this arbitrary dependence on the antiholomorphic  coordinates after performing an  inversion (which, as we saw, relates the metrics with $a$ and $-a$).

						Similarly, one finds highest  $su(2)$ weight solutions, $J_+ \F =0$, of the form\footnote{The analog of \eqref{eq:simplengauged_lowestsu2} for highest $su(2)$ weight solutions reads $z^1 \Phi_1-z^2 \Phi_2 = {\tilde k}(z^1,z^2)e^{-K}$ for an arbitrary holomorphic function ${\tilde k}(z^1,z^2)$. Looking at the sign of the exponential, it might seem there are normalizable solutions for ${\tilde k}\neq 0$. However, due to the highest weight constraint which restricts the functional dependence of $\Phi_{1,2}(r,\frac{z^1}{r},\frac{z^2}{r})$, one finds out that there are no solutions for ${\tilde k}\neq 0$. Thus the form of highest weight solutions is entirely analogous to the one of lowest weight solutions.}
						\be 
						\F= \tilde G\left( { z_1 \over  r^2}  , {z_2 \over r^2}   \right) {f^{-2} e^{K}r^{-4} } \left(  z_2   |\uparrow \downarrow\rangle +   z_1  |\downarrow \uparrow\rangle \right).
						\ee
						These solutions are not normalizable near $R\to \infty$ and can be discarded.

						To diagonalize $J_3$, we take $H(x,y)$ and  $G (x,y)$ to be monomials  $\sim x^{m} y^{n}$ for integers $m,n$ and  end up with the following candidate chiral primaries
						\bea 
						|m,n\rangle &=&  (z^1)^m (z^2)^n f^{-1} e^{-K} |\uparrow \uparrow \rangle ,\\
						|m,n\rangle\!\rangle &=& (\bar z^1)^m (\bar z^2)^n R^{-2 (m+n+2)}  f^{-2} e^{-K} \left( \bar z_1   |\uparrow \downarrow\rangle -  \bar z_2  |\downarrow \uparrow\rangle \right) ,
						\label{BPSung}
						\eea
						which satisfy
						\begin{align}
							J_+ |m,n\rangle &=0, & J_3 |m,n\rangle &= {m+n\over 2} |m,n\rangle, & \tilde J_+ |m,n\rangle &=0, & \tilde J_3 |m,n\rangle &=\half  |m,n\rangle ,\nonu
							J_- |m,n\rangle\!\rangle &=0, & J_3 |m,n\rangle\!\rangle &=- {m+n+1\over 2} |m,n\rangle\!\rangle, & \tilde J_\pm |m,n\rangle\!\rangle &=0, & \tilde J_3 |m,n\rangle\!\rangle &=0.
						\end{align}

					The $L^2$-norm of these candidate states can still  diverge from  integration regions other than $R \to \infty$. 
						To compute their norm, it's useful to 
						introduce new variables
						\be 
						z_1 = (a^2 y)^{1\over 2 a} x e^{i \f_1}, \qquad z_2 = (a^2 y)^{1\over 2 a} \sqrt{1-x^2}  e^{i \f_2} ,
						\ee 
						with $0\leq y <\infty$, $0 \leq x \leq 1$, $0 \leq \f_{1,2} <2 \p$. The $L^2$-norms become
						\bea 
						|| |m,n\rangle ||^2  &\sim & \int_0^1 d x x^{2m+1} (1-x^2)^n \int_0^\infty d y e^{-y} y^{ m+n+1\over a} ,\\
						|| |m,n\rangle\!\rangle ||^2  &\sim & \int_0^1 d x x^{2m+1} (1-x^2)^n \int_0^\infty d y e^{-y} y^{-{ m+n+1\over a}-1} .
						\eea
						Hence the states $ |m,n\rangle $ are normalizable for $m,n \in \NN$ for $a>0$. The state  $ |0,0\rangle $, which is an $su(2)$ singlet, is also normalizable for $a<-1$.
						For $a<-1$, the  states with $m+n < |a|-1, (m,n) \neq (0,0)$ are also normalizable, but since they are not lowest $su(2)$ weights the multiplet built on them contains states with negative eigenvalues under $\calh_{-+}$ which is not compatible with unitarity. We therefore discard these states, as they presumably would not belong to the self-adjoint domain of all the generators in the algebra.
						The states $ |m,n\rangle\!\rangle  $ are normalizable for $m,n \in \NN$ and only for $a<0$.  
						
						Having determined the conformal BPS states and their  $J_3,{\tilde J}_3$ charges, and from the form of the BPS state in the $D(2,1;\a)$ multiplets \eqref{BPScondstableab} and \eqref{eBPScondstableab}, it is also possible to compare with the notation introduced in Section \ref{SecD21a}. 
						The result is summarized in the following table, which also lists their contribution to the superconformal index 
						$$
						\begin{array}{|c|c|c|c|c|}\hline
							{\rm range} & {\rm BPS\   states} & J_3 & \tilde J_3 &  \tilde I [q] \\ \hline
							\g>1\	(a>0)& |0 ,0\rangle = |h_{ES}, 0,\frac{1}{2}\rangle  & 0 & \half & \left[ - {q \over (1- q)^{2}} \right]_-\\
							& |m ,n\rangle = G_{-}^{++}|h_S, \frac{m+n-1}{2},0\rangle , m,n \in \NN_{>0} & {m+n\over 2} & \half & \\ \hline
							\g \leq 0\	(-1\leq a<0) & |m ,n\rangle\!\rangle =  |h_{ES}, -\frac{m+n+1}{2},0\rangle , m,n \in \NN & -{m+n+1\over 2} & 0 & \left[  {q \over (1- q)^{2}} \right]_+\\ \hline
							0<\g<1\	(a< - 1)  &  |m ,n\rangle\!\rangle =  |h_S,-\frac{m+n+1}{2},0\rangle_{S}, m,n \in \NN & -{m+n+1\over 2}  & 0 & \left[  {q \over (1- q)^{2}} \right]_+\\ 
							&   |0 ,0\rangle = |h_S,0,\frac{1}{2}\rangle  & 0 & \half &- q^{-1}\\\hline
						\end{array}
						$$
						We note first of all that extra-short multiplets are present in the spectrum in various ranges  of the parameter $a$.  Secondly, it is possible to show along similar lines as Section \ref{Secsimpleex} that the state $|0,0\rangle$ for $a<-1$ is a `negative' state which can be omitted from the spectrum without spoiling self-adjointness of the supercharge $\calg$. Doing so one obtains a `regular' index which is invariant under small changes of $a$:
						\be 
						\tilde I [ q]_{\rm reg} = \left[- {\rm sgn (a)}{ q  \over (1- q)^2  } \right]_{- {\rm sgn} (a)}. \label{Iregung}
						\ee
						The dependence on the sign of $a$ is not inconsistent since the model  for $a=0$ is singular from the point of view of  conformal symmetry. For $a< -1$ we can consider more singular boundary conditions at $R=0$ which allow the state $ |0 ,0\rangle = |h_S,0,\frac{1}{2}\rangle $; the index then has an extra term
						\be 
						\tilde I [ q]_{\rm sing} = \left[ { q  \over (1- q)^2  } \right]_{+} - q^{-1}, \qquad {\rm for \ } a< - 1. \label{Isingung}
						\ee

						We also observe that
						at $a=-1$, where the state $|0,0\rangle$ becomes non-normalizable, there is an interesting algebraic relation linking it with the tower 
						of normalizable states $|m,n\rangle\!\rangle$:  
						\be 
						|0,0\rangle\!\rangle \sim G^{--}_{-\half}  |0,0\rangle.
						\ee
						This relation is only possible thanks to 
						$|0,0\rangle$ not being normalizable at $a=-1$: if it were, it would necessarily have to be annihilated by $ G^{--}_{-1/2}$ as well. 

						Let us now compare these brute-force results with a localization computation for the index. This is somewhat subtle, since the localization equation (\ref{Ifixedformula2})	becomes $\o_3 (x^*) =0 $, which lies precisely at the metric singularity $R=0$ where also the relevant localization condition \ref{cond3} is not satisfied. 
						To remedy this, one could regularize the field strength $\tilde F$, but here we will instead follow \cite{Raeymaekers:2024ics} where a different localization scheme was used in  which this example can be treated by regularizing the metric. In doing so, it was found in \cite{Raeymaekers:2024ics} that for $a>0$ the $\caln=2$ indices (\ref{Nis2index}) are given by
						\be
						\cali_\pm [q] = \left[ {q^{1\over a}\over (1- q^{1\over a})^2 }\right]_\pm .
						\ee
						Using the relation  (\ref{N4N2indices}) between $\caln=2$ and $\caln=4$ indices and with either choice of the sign on the RHS we find
						\be 
						\tilde I_{a>0} [q] = \left[- { q  \over (1- q)^2  } \right]_{-} 
						\ee
						in agreement with (\ref{Iregung}).
						
						To extend the localization computation to the case $a<0$, we follow the procedure of \cite{Raeymaekers:2024usy} and regulate the singularity at $R=0$ in an $SO(4)$-invariant way. The result is expressed in terms of the charges of the $U(1)$ action generated by the vector $(1+\a)^{-1} \o_3$ on the tangent space at the fixed point at $R = 0$. A change of coordinates shows that these are the same as the weights  for the $a>0$ case and one finds for the index
						\be 
						\tilde I[q]_{a<0} = {q \over (1-q)^2}.
						\ee
						In the range  $-1<a<0 $ (as for $a >0$), the analyticity properties of the index dictate which Laurent expansion to take, and we find agreement with the regular index (\ref{Iregung}) 
						 in the brute force calculation, while for the range
						$ a\leq -1 $ one could argue that invariance under small deformations of $a$ selects the correct   Laurent series. 
						
						
						As in the models considered in Section \ref{Secsimpleex}, it turns out that, for $a<-1$,  the extra state $\ket{0,0}$ causing discrepancy between the brute force calculation and the localization method is once again responsible for an ambiguity in the BPS spectrum due to the singular target geometry. In fact, after absorbing the $L^2$ measure $\sqrt{G}$ and extracting the dependence on the conical radial coordinate, we have that close to $R=0$
						\begin{equation}
							|G|^{1/4} \ket{0,0} \approx R^{\frac{2+a}{2a}} \ket{\Phi(\Omega_3)},
						\end{equation}
						where $\ket{\Phi(\Omega_3)}$ is an $R$-independent spinor. Applying the criterion \eqref{eq:negstate-crit}  we see that when
						\begin{equation}
							a<-1
						\end{equation}
						the BPS state $\ket{0,0}$ is \emph{negative} and globally normalizable in the sense discussed in Section \ref{sec:self-adjointntess}. Moreover, one similarly sees that precisely in this range, all the normalizable states
						\begin{equation}
							\ket{m,n},\kket{m,n} \qquad\text{for} \qquad 0\leq m+n < |a|-1
						\end{equation}
						are negative, naively obstructing self-adjointness of the relevant supercharge. The first kind were previously discarded on the basis of a unitarity requirement, while the second kind are part of the expected BPS spectrum. As explained in Section \ref{sec:self-adjointntess}, one can pick a suitable boundary condition that makes the supercharge self-adjoint and consistently removes any subset of these states. Since the choice of boundary conditions is not unique, in the range $a<-1$ the BPS spectrum and therefore the index suffer from a genuine ambiguity. As for the gauged models of Section \ref{sec:generalized2center}, we notice that the localization method agrees with the particular self-adjoint realization whose BPS spectrum continues smoothly to the unambiguous range $a\geq -1$. 
						
						The analysis of the last paragraph rested on the assumption that the real supercharge, related to the generalized Dirac operator via \eqref{eq:superch-as-Dirac}, has an expression in radial coordinates of the same form as \eqref{eq:Dirac-radial} in the current toy models as well. This is in fact true, as shown explicitly in Appendix \ref{app:radial-coords}. The criterion for negative states \eqref{eq:negstate-crit} then applies verbatim to these examples.

						
						\section{Real supercharge in radial coordinates}\label{app:radial-coords}
						
						Consider the generalized Dirac operator \eqref{eq:superch-as-Dirac} coupled to the background torsion and electromagnetic field,
						\begin{equation}\label{eq:app-Dirac-op-general}
							\cancel{D}^{\rm tors}_A = i\G^A \left(\nabla_{U_A} -i A_A - \frac{1}{24}C_{ABC} \G^B \G^C\right) ,
						\end{equation}
						where $U_A$ is an orthonormal frame, $\nabla$ is the Levi-Civita connection, $\G^A$ are constant gamma matrices with conventions $\{\G^A,\G^B\}=2\delta^{AB}\id$ and $(\G^A)^\dagger = \G^A$, and the components $A_A,C_{ABC}$ are taken with respect to the frame $U_A$. We will denote with $u^A$ the dual co-frame to $U_A$.
						In the conformal models, the real supercharge is related to $\cancel{D}^{\rm tors}_A$ via the substitution  $A\mapsto \tilde{A}=A+2\omega_3^\flat$.
						
						\subsection{Generalized 2-center systems}
						We recall that, in the 4-dimensional models of Section \ref{Secsimpleex} the target geometry is characterized by a conformally flat metric
						\begin{equation}
							G = f^2 G^{\rm flat},\qquad G^{\rm flat}= \delta_{\mu\nu} dx^\mu dx^\nu,\qquad f = r^{b-1},
						\end{equation}
						where $r^2=\sum_{i=1}^3(x^i)^2$ is the 3-dimensional radius. 
						The target space has a compatible quaternionic structure, but here we will make use only of the complex structure $J\equiv \calj_3 $ which acts as $J(\pa_{1,3})=\pa_{2,4}$. The corresponding fundamental 2-form is
						\begin{equation}
							\Omega = G(J-,-)= f^2 \Omega^{\rm flat},\qquad \Omega^{\rm flat}= dx^1\wedge dx^2 + dx^3 \wedge dx^4.
						\end{equation}
						
						The Bismut torsion 3-form \eqref{CJbism} can be written as $C = - d\Omega \circ J$. By going to the 3-dimensional radial coordinates $(r,\theta,\phi,x^4)$ one can directly simplify this to 
						\begin{equation}
							C= 2(b-1)r^{2b-1} \sin\theta d\theta\wedge d\phi \wedge dx^4 = \frac{2(b-1)}{|b|R} u^\theta \wedge u^\phi \wedge u^4. 
						\end{equation}
						In the second equality, we employed the radial frame \eqref{eq:radframe-gauged-models} and the conical radial coordinate $R=r^b/|b|$.
						
						The target background gauge potential \eqref{2centerconfA} can also be rewritten, going to radial coordinates and then to the adapted frame \eqref{eq:radframe-gauged-models}, as
						\begin{equation}
							A = \frac{\G/2}{|b|R} \underbrace{\Bigg( \frac{n^1 \sin\phi- n^2\cos\phi}{\varphi\cdot n -1}  u^\theta  + \frac{\cos\theta(n^1 \cos\phi + n^2 \sin\phi)- n^3 \sin\theta}{\varphi\cdot n -1}  u^\phi - u^4 \Bigg)}_{=: a^{(0)}}
						\end{equation}
						where we denoted $x^i = r\varphi^i(\theta,\phi)$ and 
						\begin{equation}
							\varphi\cdot n =\sum_i \varphi^i n^i = n^1 \sin\theta\cos\phi + n^2 \sin\theta\sin\phi + n^3 \cos\theta .
						\end{equation}
						The shifting 1-form $\omega_3^\flat$ can be computed from  \eqref{defaux},\eqref{eq:examples-metric-radial}. Using that 
						\begin{equation}
							J(r\pa_r)= x^iJ(\pa_i)= \pa_\phi + r \cos\theta \pa_4,
						\end{equation}
						we get
						\begin{equation}
							2\omega_3^\flat = {\rm sign}(b)R  ( \sin\theta u^\phi + \cos\theta  u^4).
						\end{equation}
						
						Lastly, we need the spin connection components in the radial frame \eqref{eq:radframe-gauged-models}. With the conventions $\nabla_X U_A = \omega^B_A(X)U_B$, the independent components are
						\begin{equation}
							\omega^\theta_R=\frac{1}{R} u^\theta,\qquad \omega^\phi_R = \frac{1}{R} u^\phi ,\qquad \omega^4_R = \frac{b-1}{bR}u^4,\qquad \omega^\phi_\theta = \frac{\cot\theta}{|b|R}u^\phi.
						\end{equation}
						Others are fixed by $\omega^A_B=-\omega^B_A$ and the remaining  ones vanish. Therefore the Levi-Civita covariant derivative acts on spinors as
						\begin{equation}
							\nabla_X = X - \frac{1}{4}\omega^B_A(X)\G^A \G^B
						\end{equation}
						\begin{equation}\begin{aligned}
								&\nabla_{U_R} = \pa_R ,\qquad \nabla_{U_\theta} = \frac{1}{|b|R} \pa_\theta - \frac{1}{2R} \G^R \G^\theta,  \\
								&\nabla_{U_\phi} = \frac{1}{|b|R\sin\theta}\pa_\phi -\frac{1}{2R}\G^R \G^\phi - \frac{\cot\theta}{2|b|R} \G^\theta\G^\phi,\qquad \nabla_{U_4} = (|b|R)^{\frac{1-b}{b}} \pa_4 - \frac{b-1}{2bR} \G^R \G^4.
						\end{aligned}\end{equation}
						
						We notice that none of the background fields $A,C,\omega_3^\flat$ has legs in the $u^R$ directions. The components of $A,C$ scale as $R^{-1}$, while $\omega_3^\flat$ scales linearly with $R$ and is responsible for the harmonic potential term proportional to $K=R^2/2$ in the effective Hamiltonian. Putting the pieces together, we obtain
						\begin{equation}
							\cancel{D}^{\rm tors}_{\tilde A} = i\G^R \left(\pa_R + \frac{3b-1}{2bR}\right) + \frac{1}{|b|R} \hat{\cal B} + R \hat{\cal W} + i (|b|R)^{\frac{1-b}{b}} \G^4 \pa_4,
						\end{equation}
						where
						\begin{equation}\begin{aligned}
								\hat{\cal B} &= \hat{\cal B}_0 -\frac{\G}{2}ia^{(0)}|_{u^a \mapsto i\G^a} - i \frac{b-1}{8}\G^\theta \G^\phi \G^4 ,\\
								\hat{\cal B}_0 &= i\G^\theta\left(\pa_\theta + \frac{1}{2\tan\theta}\right) + i\G^\phi \frac{1}{\sin\theta}\pa_\phi, \\
								\hat{\cal W} &= {\rm sign}(b) \left(\G^\phi \sin\theta + \G^4 \cos\theta \right).
						\end{aligned}\end{equation}
						After a unitary transformation which absorbs the radial measure $\sqrt{G}\sim R^{\frac{3b-1}{b}}$ into the states, the second term proportional to $\G^R$ disappears and the operator takes the form
						\begin{equation}
							R^{\frac{3b-1}{2b}}\cancel{D}^{\rm tors}_{\tilde A} R^{\frac{1-3b}{2b}} = i\G^R \pa_R + \frac{1}{|b|R} \hat{\cal B} + R \hat{\cal W} + (|b|R)^{\frac{1-b}{b}} i\G^4 \pa_4.
						\end{equation}
						When acting on physical states, the last term proportional to $\pa_4$ drops due to the gauge constraint \eqref{eq:gaugeconst-examples}.
						
						\subsection{Ungauged toy models}
						
						In the ungauged toy models of Appendix \ref{Appungauged},\footnote{The notation $a_{\rm there}=b_{\rm here}$ is used here for the cone parameter.} we have a conformally flat metric
						\begin{equation}
							G = f^2 G^{\rm flat},\qquad G^{\rm flat} =\delta_{\mu\nu}dx^\mu dx^\nu ,\qquad f=r^{b-1} = (|b|R)^{\frac{b-1}{b}},
						\end{equation}
						where $r^2=\sum_\mu (x^\mu)^2$ is the flat radius and  $R=r^b/|b|$ is the canonical cone radius. The adapted radial frame is denoted $(U_R=\pa_R, U_a=(|b|R)^{-1}\mr{U}_a)$, where $\mr{U}_a$ is an $R$-independent frame for the base of the cone. The spin connection coefficients in the radial frame are of the form
						\begin{equation}
							\omega_R^a = \frac{1}{R}u^a \equiv |b|\mr{u}^a, \qquad (\omega_a)_b^c = \frac{1}{|b|R}(\mr{\omega}_a)_b^c,\qquad (\omega_R)_a^b=0.
						\end{equation}
						Again and always in the following, the $\mr{}$ accent is for objects that are $R$-independent and tangential to the base of the cone. The following derivation applies to any target dimension $D$ multiple of 4, which we keep generic.

						We employ the compatible complex structure $J\equiv \calj_3$, defined by $J(\pa_{2m-1})=\pa_{2m}$ for $m=1,\cdots ,D/2$. 
							The associated fundamental 2-form is $\Omega=G(J-,-)=f^2 \Omega^{\rm flat}$.
							Let us define the vector
							\begin{equation}
								U_\omega := J(\pa_R). 
							\end{equation}
							We notice that $U_\omega \perp \pa_R$ and $G(U_\omega,U_\omega)=1$, so $U_\omega$ is part of an orthonormal frame. Its dual co-frame element is $u^\omega = -dR\circ J$. Let $H={\rm span}\{\pa_R,U_\omega\}^\perp$ be the \quotes{horizontal} complement. It is immediate to check that $J(H)=H$ is preserved by the complex structure, so the orthonormal frame can be completed to $(\pa_R,U_\omega, U^H_\alpha )$. Notice that the components $U_a = (U_\omega, U^H_\alpha)$ are tangential to the base of the cone, so they scale as $(|b|R)^{-1}$.
							
							In this adapted frame
							\begin{equation}
								G= dR^2 + (u^\omega)^2 + G_H,\qquad \Omega = dR\wedge u^\omega + \Omega_H=|b|RdR\wedge \mr{u}^\omega + (b R)^2 \mr{\Omega}_H,
							\end{equation}
							where $G_H$ and $\Omega_H$ denote the components along $H$.
							Therefore
							\begin{equation}
								d\Omega = -|b|RdR\wedge d\mr{u}^\omega + 2b^2RdR \wedge \mr{\Omega}_H+ (bR)^2 d\mr{\Omega}_H.
							\end{equation}
							On the other hand,
							\begin{equation}
								d\Omega = d(f^2 \Omega^{\rm flat})=2d\log f \wedge \Omega.
							\end{equation}
							Equating the last two results and using $d\log f=(1-b^{-1}) R^{-1}dR$, we get
							\begin{equation}
								d\mr{\Omega}_H = 0,\qquad d\mr{u}^\omega = 2{\rm sign}(b) \mr{\Omega}_H.
							\end{equation}
							Inserting these, we obtain an expression for the Bismut torsion 3-form:
							\begin{equation}
								d\Omega = 2b(b-1) R dR\wedge \mr{\Omega}_H,\qquad
								C= -d\Omega \circ J =
								2{\rm sign}(b)b^2(b-1) R^2 \mr{u}^\omega \wedge \mr{\Omega}_H,
							\end{equation}
							where we used that $\Omega_H$ (as $\Omega$) is $J$-invariant. Hence $C$ has no legs in the radial direction, and its components on the angular directions scale as
							\begin{equation}
								C_{abc}= (|b|R)^{-3} C(\mr{U}_a, \mr{U}_b , \mr{U}_c)= \frac{2(b-1)}{bR} \underbrace{(\mr{u}^\omega \wedge \mr{\Omega}_H)(\mr{U}_a, \mr{U}_b , \mr{U}_c)}_{=:\mr{C}_{abc}}
							\end{equation}
							Since the contraction on the right is $R$-independent, this gives a $1/R$-term to the potential in the Dirac operator.
							
							In the conformal models, $A\mapsto \tilde{A}=A + 2\omega_3^\flat$.
							Explicitly,
							\begin{equation}
								\xi= -\frac{1}{2}R\pa_R,\qquad \omega_3 = -J(\xi)=\frac{R}{2}U_\omega \qquad\Rightarrow\qquad  \tilde{A} = A + R u^\omega.
							\end{equation}
							The generic background $A$ must be analyzed case by case. A safe set of  assumptions is:
							\begin{enumerate}
								\item $A_R=0$. Under suitably regular behavior at $R=0,\infty$, this can be arranged for in radial gauge.
								\item In the tangential directions $A(U_a)\sim O(R^{-1})$. Then no terms more singular than $R^{-1}$ appear in the angular potential.
							\end{enumerate}
							
							With all the ingredients above, one can see that in these models \eqref{eq:app-Dirac-op-general} reduces to 
							\begin{equation}\begin{aligned}
									\cancel{D}^{\rm tors}_{\tilde{A}} &= i\G^R \left(\pa_{R} + \frac{D-1}{2R} \right) + \frac{1}{R}\hat{\cal B} +R\G^\omega,\\ 
									\text{where } &\hat{\cal B} :=i\G^a \left(\mr{\nabla}_a - i A(\mr{U}_a) -\frac{b-1}{12 b}\mr{C}_{abc} \G^b \G^c\right).
							\end{aligned}\end{equation}
							Normalization of the radial measure $\sqrt{G}\sim R^{D-1}$ absorbs the second term proportional to $\G^R$, bringing the operator to the standard form
							\begin{equation}
								R^{\frac{D-1}{2}}  \cancel{D}^{\rm tors}_{\tilde{A}} R^{\frac{1-D}{2}} = i\G^R \pa_{R} + \frac{1}{R}\hat{\cal B} + R \hat{\cal W}.
							\end{equation}
							Importantly, $\hat{\cal B}$ and $\hat{\cal W}$ are self-adjoint $R$-independent operators which anticommute with $\G^R$ and the chirality matrix $\G^{D+1}$.

						\end{appendix}                                                                                                                                                                       
						\bibliographystyle{ytphys}
						\bibliography{referencesD21aJR}
					\end{document}